\documentclass[journal=jctcce,manuscript=article]{achemso}
\setkeys{acs}{articletitle=true}
\SectionNumbersOn
\usepackage{graphicx}%
\usepackage{multirow}%
\usepackage{amsmath,amssymb,amsfonts}%
\usepackage{amsthm}%
\usepackage{mathrsfs}%
\usepackage[title]{appendix}%
\usepackage{xcolor}%
\usepackage{textcomp}%
\usepackage{manyfoot}%
\usepackage{booktabs}%
\usepackage{algorithm}%
\usepackage{algorithmicx}%
\usepackage{longtable}%
\usepackage{algpseudocode}%
\usepackage{listings}%
\usepackage{eucal}
\usepackage{float}
\usepackage[utf8]{inputenc}
\usepackage{siunitx}  %
\usepackage{caption}  %
\usepackage{physics}
\AtBeginDocument{\RenewCommandCopy\qty\SI} %
\usepackage{tikz}
\usepackage{pgfplots}
\pgfplotsset{compat=1.18}
\usepackage{mathptmx} 
\usepackage{bm}
\usepackage{breqn}
\usepackage{subcaption}
\usepackage{xspace}
\usetikzlibrary{quantikz2}
\usetikzlibrary{patterns}
\usepackage{xr-hyper}
\makeatletter

\newcommand*{\addFileDependency}[1]{%
\typeout{(#1)}%
\@addtofilelist{#1}
\IfFileExists{#1}{}{\typeout{No file #1.}}
}\makeatother

\usepackage{array}
\newcommand{\ndiaN}{280}
\newcommand{\ndiaLexact}{96}
\newcommand{\ndiaLfull}{89}
\newcommand{\ndiaDexact}{100}
\newcommand{\ndiaDfull}{96}
\newcommand{\ndiaCeilExact}{85}
\newcommand{\ndiaOpenN}{208}
\newcommand{\ndiaOpenMiss}{42}
\newcommand{\ndiaMissLo}{1}
\newcommand{\ndiaMissHi}{73}
\newcommand{\ndiaMolecules}{35}
\newcommand{\BBtripletE}{-48.5125}
\newcommand{\BBquintetE}{-48.5176}

\newcommand{\BBquintetSsq}{6}
\newcommand{\Hzsixblo}{98}
\newcommand{\Hzsixbhi}{99}
\newcommand{\Hzsixdlo}{98}
\newcommand{\Hzsixdhi}{99}
\newcommand{\Hthreefourblo}{38}
\newcommand{\Hthreefourbhi}{52}
\newcommand{\Hthreefourdlo}{80}
\newcommand{\Hthreefourdhi}{87}
\newcommand{\Hthreefourmblo}{83}
\newcommand{\Hthreefourmbhi}{87}
\newcommand{\Hthreefourmdlo}{66}
\newcommand{\Hthreefourmdhi}{77}
\newcommand{\Hfourtwoblo}{0.7}
\newcommand{\Hfourtwobhi}{2.4}
\newcommand{\Hfourtwodlo}{2}
\newcommand{\Hfourtwodhi}{6}
\newcommand{\Hfourtwomblo}{9}
\newcommand{\Hfourtwombhi}{16}
\newcommand{\Hfourtwomdlo}{1.1}
\newcommand{\Hfourtwomdhi}{4.3}
\newcommand{\Hfiftybhi}{0.1}
\newcommand{\Hfiftydhi}{0.4}
\newcommand{\Hfiftymbhi}{0.6}
\newcommand{\Hfiftymdhi}{0.1}
\newcommand{\undecb}{0.1}
\newcommand{\undecd}{1.6}
\newcommand{\undecmb}{1.9}
\newcommand{\undecmd}{0.5}
\newcommand{\dodecb}{0.0}
\newcommand{\dodecd}{0.5}
\newcommand{\dodecmb}{2.8}
\newcommand{\dodecmd}{0.2}
\newcommand{\nbatchstdmax}{4.8}
\newcommand{\nbatchgapmax}{6.6}
\newcommand{\nbatchruns}{226}
\newcommand{\ndimeffHoneeightlo}{1,308,753}
\newcommand{\ndimeffHoneeighthi}{2,895,318}
\newcommand{\ndimeffHthreefourlo}{271,292}
\newcommand{\ndimeffHthreefourhi}{8,512,056}
\newcommand{\ndimeffHfourtwolo}{475}
\newcommand{\ndimeffHfourtwohi}{96,787}
\newcommand{\ndimeffHfiftylo}{1}
\newcommand{\ndimeffHfiftyhi}{408}
\newcommand{\nspb}{20,000}
\newcommand{\nsingHzsixL}{8}
\newcommand{\nsingNHzsix}{169}
\newcommand{\nsingPctHzsixL}{4.7}
\newcommand{\nsingHzsixD}{87}
\newcommand{\nsingPctHzsixD}{51.5}
\newcommand{\nsingHthreefourD}{6}
\newcommand{\nsingNHthreefour}{289}
\newcommand{\nsingHfourtwoL}{0}
\newcommand{\nsingNHfourtwo}{441}
\newcommand{\nvalidHfourtwoL}{1.47}
\newcommand{\nvalidRHfourtwo}{1.50}
\newcommand{\ndblHfourtwoL}{0}
\newcommand{\ndblNHfourtwo}{44,100}
\newcommand{\nsingHfourtwoD}{0}
\newcommand{\nvalidHfourtwoD}{1.78}
\newcommand{\ndblHfourtwoD}{0}
\newcommand{\etwoqQuebeclo}{1.7}
\newcommand{\etwoqQuebechi}{2.0}
\newcommand{\etwoqMilLlo}{1.6}
\newcommand{\etwoqMilLhi}{1.8}
\newcommand{\etwoqBaselo}{1.0}
\newcommand{\etwoqBasehi}{1.5}
\newcommand{\etwoqMillo}{1.4}
\newcommand{\etwoqMilhi}{1.8}
\newcommand{\eroLo}{2.2}
\newcommand{\eroHi}{5.7}
\newcommand{\eoneqHi}{2.5}
\newcommand{\nczHthreefourL}{3,714}
\newcommand{\nczHthreefourD}{3,207}
\newcommand{\dczHthreefourL}{222}
\newcommand{\dczHthreefourD}{265}
\newcommand{\nczHfourtwoL}{5,640}
\newcommand{\nczHfourtwoD}{4,957}
\newcommand{\dczHfourtwoL}{250}
\newcommand{\dczHfourtwoD}{329}
\newcommand{\dczHfiftyL}{877}
\newcommand{\dczHfiftyD}{393}
\newcommand{\ptelChainLo}{0.986}
\newcommand{\ptelChainHi}{0.995}

\newcommand{\espHthreefourL}{\ensuremath{1.3\times10^{-4}}}
\newcommand{\espHthreefourD}{\ensuremath{5.9\times10^{-4}}}
\newcommand{\espHfourtwoL}{\ensuremath{9.2\times10^{-7}}}
\newcommand{\espHfourtwoD}{\ensuremath{6.9\times10^{-6}}}

\newcommand{\negstrHthreefourLo}{48}
\newcommand{\negstrHthreefourHi}{49}
\newcommand{\negabsHthreefour}{8.3}
\newcommand{\negabsChainLo}{5.9}
\newcommand{\negabsChainHi}{8.3}
\newcommand{\negabsAceneLo}{18}
\newcommand{\negabsAceneHi}{33}
\newcommand{\numgcoef}{2.79}
\newcommand{\numgfitresid}{3}
\newcommand{\numqpuhthirtyfour}{74}
\newcommand{\numgfifty}{7,098}
\newcommand{\numuccfiftycx}{1.0\times10^{8}}
\newcommand{\numuccfiftyamps}{3.9\times10^{5}}
\newcommand{\numupccgsdfiftycx}{1.8\times10^{5}}
\newcommand{\numspagsfiftycx}{1.7\times10^{5}}
\newcommand{\numupccdfiftycx}{2.6\times10^{3}}
\newcommand{\ndiaMaxDiff}{0.24}
\newcommand{\maeDiaSto}{2.0\times10^{-4}}
\newcommand{\maeDiaStoLone}{3.7\times10^{-4}}
\newcommand{\maeDiaStoLthree}{2.3\times10^{-5}}
\newcommand{\maeDiaDz}{3.9\times10^{-4}}
\newcommand{\maeDiaDzLone}{7.7\times10^{-4}}
\newcommand{\maeDiaTz}{2.8\times10^{-3}}
\newcommand{\maeDiaTzLone}{5.5\times10^{-3}}
\newcommand{\maeDiaQz}{6.9\times10^{-3}}
\newcommand{\maeDiaQzLone}{7.1\times10^{-3}}
\newcommand{\maeDiaQzLthree}{6.7\times10^{-3}}
\newcommand{\nCalcChemAcc}{578}
\newcommand{\nChainsSmallQubitsMax}{36}
\newcommand{\fracSmallMin}{99.8}
\newcommand{\fracSmallMinL}{99.8}
\newcommand{\fracSmallMinD}{99.8}
\newcommand{\dRefSmallLucjMax}{0.3}
\newcommand{\dDmrgSmallLucjMax}{0.2}
\newcommand{\dSmallSameDevMax}{0.05}
\newcommand{\hciBelowDmrgHzsixMax}{1.1}
\newcommand{\hciAboveDmrgUndec}{7.0}
\newcommand{\hciAboveDmrgDodec}{11.6}
\newcommand{\hciAboveDmrgHenic}{43}
\newcommand{\hciBelowDmrgIcos}{41}
\newcommand{\dRefHzsixStoL}{5.9}
\newcommand{\dRefHzsixStoD}{5.8}
\newcommand{\dRefHzsixDzL}{2.5}
\newcommand{\dRefHzsixDzD}{1.9}
\newcommand{\dRefHzsixTzL}{1.2}
\newcommand{\dDmrgHzsixTzL}{1.1}
\newcommand{\dRefHzsixTzD}{0.8}
\newcommand{\dDmrgHzsixTzD}{0.8}
\newcommand{\HthreefourAllNbLlo}{31}
\newcommand{\HthreefourAllNbLhi}{52}
\newcommand{\HthreefourAllNbDlo}{77}
\newcommand{\HthreefourAllNbDhi}{87}
\newcommand{\HthreefourQuebecTzten}{45.7}
\newcommand{\HthreefourQuebecTzfifteen}{35.1}
\newcommand{\HthreefourQuebecTztwenty}{43.4}

\newcommand{\HthreefourPblo}{49}
\newcommand{\HthreefourPbhi}{61}
\newcommand{\HthreefourPalllo}{46}
\newcommand{\HthreefourPallhi}{61}
\newcommand{\HthreefourPStolo}{47}
\newcommand{\HthreefourPStohi}{49}
\newcommand{\HthreefourPSto}{49}

\newcommand{\HthreefourPQDzMax}{3}
\newcommand{\HthreefourPQlo}{9}
\newcommand{\HthreefourPQhi}{20}
\newcommand{\HthreefourDPlo}{25}
\newcommand{\HthreefourDPhi}{39}
\newcommand{\repTenLo}{1.3}
\newcommand{\repTenHi}{7.1}

\newcommand{\repFifA}{13}
\newcommand{\repFifB}{20}
\newcommand{\repFifPpA}{4}
\newcommand{\repFifPpB}{12}
\newcommand{\repMaxPp}{12}
\newcommand{\HthreefourStoLbase}{38}
\newcommand{\HthreefourStoLmil}{86}
\newcommand{\HthreefourStoDbase}{80}
\newcommand{\HthreefourStoDmil}{66}
\newcommand{\fracBeyondHfourtwoMax}{2.8}
\newcommand{\fracUndecDodecMax}{2.8}
\newcommand{\HfourtwoKsweepten}{418.5}
\newcommand{\HfourtwoKsweepfifteen}{407.8}
\newcommand{\HfourtwoKsweeptwenty}{394.5}
\newcommand{\HfourtwoKsweeptwentyfive}{389.9}
\newcommand{\HfourtwoKsweepthirty}{375.9}
\newcommand{\HfourtwoKsweepGain}{43}
\newcommand{\HfourtwoDimLo}{1.3\times10^{4}}
\newcommand{\HfourtwoDimHi}{9.7\times10^{4}}
\newcommand{\HfourtwoLastStepLo}{5}
\newcommand{\HfourtwoLastStepHi}{11}
\newcommand{\HfourtwoDimDmax}{1,592}
\newcommand{\HfourtwoDspread}{3}
\newcommand{\uniHthreefourLo}{25}
\newcommand{\uniHthreefourHi}{28}
\newcommand{\uniHthreefourHwLo}{31}
\newcommand{\uniHthreefourHwHi}{38}
\newcommand{\uniHfourtwoten}{1.3}
\newcommand{\uniHfourtwoHwten}{5.8}
\newcommand{\uniHfourtwofifteen}{2.2}
\newcommand{\uniHfourtwoHwfifteen}{8.2}
\newcommand{\uniHfourtwotwenty}{2.7}
\newcommand{\uniHfourtwoHwtwenty}{11.2}
\newcommand{\uniDimRatioLo}{6.1}
\newcommand{\uniDimRatioHi}{7.3}
\newcommand{\randHzsixMax}{0.70}
\newcommand{\randHthreefourMax}{0.008}
\newcommand{\mexcHfourtwoL}{10.48}
\newcommand{\mexcHfourtwoR}{10.50}
\newcommand{\mexcHfourtwoLmil}{10.14}
\newcommand{\mexcHthreefourLmil}{8.17}
\newcommand{\mexcHthreefourR}{8.50}
\newcommand{\mexcShiftSE}{30}
\newcommand{\nsingHthreefourDmil}{2}
\newcommand{\ndblHthreefourDmil}{6}
\newcommand{\nsingHthreefourLmil}{0}
\newcommand{\ndblHthreefourLmil}{1}
\newcommand{\secExcDlo}{7.8}
\newcommand{\secExcDhi}{8.0}
\newcommand{\secValidDlo}{13.8}
\newcommand{\secValidDhi}{14.3}
\newcommand{\secExcLlo}{8.3}
\newcommand{\secExcLhi}{8.4}
\newcommand{\secValidLlo}{12.7}
\newcommand{\secValidLhi}{13.8}
\newcommand{\secExcR}{8.5}
\newcommand{\czConeHthreefour}{2{,}567}
\newcommand{\czTotHthreefourP}{3{,}728}
\newcommand{\espSecHthreefourA}{4.7\times10^{-3}}
\newcommand{\espSecHthreefourB}{4.4\times10^{-3}}
\newcommand{\espHalfHthreefourP}{4.5\times10^{-3}}
\newcommand{\kappaDiaLo}{1.00}
\newcommand{\kappaDiaHi}{3.09}
\newcommand{\kappaChainLo}{1.07}
\newcommand{\kappaChainHi}{1.44}
\newcommand{\kappaAceneLo}{2.52}
\newcommand{\kappaAceneHi}{8.85}
\newcommand{\kappaHfiftyApprox}{1.4}
\newcommand{\gHenicApprox}{2\times10^{4}}

\newcommand{\gcoefAll}{2.87}
\newcommand{\gfitresidAll}{5}
\newcommand{\ndiaDeeper}{254}
\newcommand{\ndiaMoreGates}{7}
\newcommand{\ndiaCircuits}{280}
\newcommand{\upccdCutsFifty}{2500}
\newcommand{\upccdCutsFiftyc}{2,500}
\newcommand{\upccdGatesFifty}{2,550}
\newcommand{\upccdPairsFifty}{625}
\newcommand{\spagsCutsFifty}{7451}
\newcommand{\upccgsdCutsFifty}{9950}
\newcommand{\uccsdCutsEighteen}{167490}
\newcommand{\SIname}{Supporting Information}
\newcommand{\SuppTable}{Table}
\newcommand{\SuppTables}{Tables}
\newcommand{\SuppSection}{Section}

\newcommand{\SuppFig}{Figure}

\newcommand{\Fig}{Figure}

\newcommand{\MethodsRef}{Section~\ref{section:compdetails}}

\title{Distributed Quantum-Centric Supercomputing for Electronic Structure}

\author{Grier M. Jones}
\email{grier.jones@utoronto.ca}
\affiliation[ECE, University of Toronto]{The Edward S. Rogers Sr. Department of Electrical and Computer Engineering, University of Toronto, 10 King's College Road, Toronto, Ontario M5S 3G4, Canada}
\alsoaffiliation[CPS, University of Toronto Mississauga]{Department of Chemical and Physical Sciences, University of Toronto Mississauga, 3359 Mississauga Road, Mississauga, Ontario L5L 1C6, Canada}
\author{Aditya K. Rao}
\affiliation[ECE, University of Toronto]{The Edward S. Rogers Sr. Department of Electrical and Computer Engineering, University of Toronto, 10 King's College Road, Toronto, Ontario M5S 3G4, Canada}
\author{Jenny R. Moore}
\affiliation[ECE, University of Toronto]{The Edward S. Rogers Sr. Department of Electrical and Computer Engineering, University of Toronto, 10 King's College Road, Toronto, Ontario M5S 3G4, Canada}
\author{Sean J. Wagner}
\affiliation[IBM Canada]{IBM Canada, Markham, Ontario, Canada}
\author{Ibrahim Shehzad}
\affiliation[IBM Quantum]{IBM Quantum, Thomas J. Watson Research Center, Yorktown Heights, New York, USA}
\author{Hans-Arno Jacobsen}
\email{jacobsen@eecg.toronto.edu}
\affiliation[ECE, University of Toronto]{The Edward S. Rogers Sr. Department of Electrical and Computer Engineering, University of Toronto, 10 King's College Road, Toronto, Ontario M5S 3G4, Canada}
\alsoaffiliation[Computer Science, University of Toronto]{Department of Computer Science, University of Toronto, 40 St. George Street, Toronto, Ontario M5S 2E4, Canada}


\begin{document}

\begin{tocentry}
\centering
\includegraphics[width=3.25in,height=1.75in,keepaspectratio]{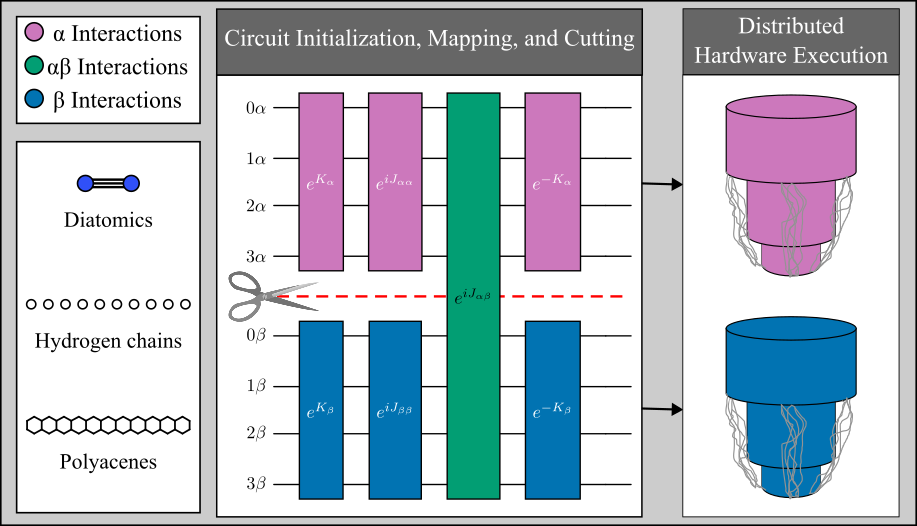}
\end{tocentry}

\begin{abstract}
Sample-based quantum diagonalization (SQD) samples electronic configurations on a quantum processor and diagonalizes the Hamiltonian in the sampled subspace classically, but its circuits are bounded by the qubits of one processor and by noise.
We distribute one circuit over two processors by cutting the local unitary cluster Jastrow (LUCJ) ansatz between its $\alpha$- and $\beta$-spin orbitals and recombining the samples of the two spin-sector subcircuits with a quasi-probability decomposition, which gives the distributed LUCJ (dLUCJ) ansatz.
On 156-qubit IBM Heron processors, all \nCalcChemAcc\ LUCJ and dLUCJ calculations on \ndiaMolecules\ diatomic molecules and H$_{2}$--H$_{18}$ (up to \nChainsSmallQubitsMax\ qubits) reach chemical accuracy, and dLUCJ agrees with LUCJ to within \ndiaMaxDiff\,m$E_{\mathrm{h}}$, although for the diatomics uniformly random bitstrings recover nearly the full configuration space as well, so they test the pipeline rather than the samples.
For H$_{34}$ (68 qubits) with $8\times10^{4}$ evaluations, dLUCJ recovers \Hthreefourdlo--\Hthreefourdhi\% of the correlation energy against \Hthreefourblo--\Hthreefourbhi\% for LUCJ, taking the best value over the number of batches in each basis set, and repeated post-processing moved single values by up to \repMaxPp\ percentage points.
LUCJ rerun on the dLUCJ processor gives \HthreefourPblo--\HthreefourPbhi\%, which reproduces the qualitative LUCJ result on the same device.
With $10^{6}$ evaluations on different processors, the order reverses (LUCJ \Hthreefourmblo--\Hthreefourmbhi\%, dLUCJ \Hthreefourmdlo--\Hthreefourmdhi\%).
From 84 qubits on, the samples contain no single excitations of the HF determinant and recovery falls to at most \Hfourtwombhi\%.
From H$_{34}$ on, the hardware energies lie outside chemical accuracy of the classical references, so no quantum advantage is reached.
We map where noise, the sampling overhead of the cut and the classical post-processing end the regime in which dLUCJ reproduces the monolithic circuit, and give the Bell-pair success probability above which gate teleportation would outpace cutting.
\end{abstract}

\section{Introduction}\label{sec1}
In quantum chemistry, a common starting point for electronic structure calculations is to find the ground-state energy using the Schr\"{o}dinger equation with a nonrelativistic Hamiltonian in the absence of an external field, invoking the Born--Oppenheimer approximation.
However, in practice, due to the exponential scaling of the full configuration interaction (FCI) expansion, such calculations become computationally intractable for large active spaces, where the active space denotes the electrons and orbitals correlated in a calculation, and the largest exact calculations to date treat 22 electrons in 22 orbitals~\cite{vogiatzis_pushing_2017} and, more recently, 26 electrons in 23 orbitals~\cite{gao_distributed_2024}.
Approximate methods such as the density matrix renormalization group (DMRG)~\cite{schollwock2005density,baiardi2020density}, variational two-electron reduced density matrix methods~\cite{eugene2024variational},  quantum Monte Carlo~\cite{austin2012quantum}, and selected configuration interaction~\cite{holmes_heat-bath_2016} extend this reach, but many strongly correlated systems remain difficult~\cite{cao_quantum_2019}.

Alternatively, quantum computers offer a complementary route to solving the electronic structure problem~\cite{reiher2017elucidating,mcardle_quantum_2020}.
Within quantum algorithms, the two dominant approaches are quantum phase estimation (QPE)~\cite{aspuru-guzik_simulated_2005,abrams_simulation_1997,abrams_quantum_1999,lanyon_towards_2010,whitfield_simulation_2011,aspuru-guzik_photonic_2012} and the variational quantum eigensolver (VQE)~\cite{peruzzo_variational_2014,cerezo_variational_2021,mcclean_theory_2016,bharti_noisy_2022}. 
Although QPE is expected to give an exponential speedup over classical methods, it needs deep, error-corrected circuits that are out of reach of near-term hardware, and although VQE pairs a quantum device with a classical optimizer in a way that tolerates noise, its measurement cost grows prohibitive for larger systems~\cite{gonthier2022measurements}, so both remain limited by the number and quality of the qubits available today. 
More recently, quantum analogues of selected configuration interaction (SCI)~\cite{smith2017cheap,levine2021cas,park2021near}, referred to as quantum-selected configuration interaction (QSCI)~\cite{kanno_quantum-selected_2023,nakagawa2024adapt}, measure a circuit in the computational basis, sample electronic configurations to define a subspace, and diagonalize the Hamiltonian in that subspace on classical hardware.
In 2025, Robledo-Moreno \textit{et al.}~\cite{robledo-moreno_chemistry_2025} proposed an analogous alternative, referred to as sample-based quantum diagonalization (SQD), that combines quantum hardware with classical high-performance computing into a quantum-centric supercomputing (QCSC) framework~\cite{alexeev_quantum-centric_2024}.
Using the local unitary cluster Jastrow (LUCJ) ansatz~\cite{motta_bridging_2023}, Robledo-Moreno \textit{et al.} demonstrated a practical and hardware-efficient approach to the molecular electronic structure problem on near-term quantum devices.
However, the active space accessible within this framework remains bounded by the number of qubits available when mapping LUCJ onto a single quantum processing unit (QPU), limiting its applicability to chemically relevant systems that demand larger active spaces.
Whether such sampling can outperform classical methods is still an open question, and in a numerical analysis of the nitrogen molecule and the [2Fe-2S] cluster, Reinholdt \textit{et al.}~\cite{reinholdt2025critical} found that QSCI struggles to find new determinants because sampling repeatedly selects configurations already seen, especially when targeting high accuracy or sampling from an approximate ansatz, and that where this sampling problem is absent, the resulting configuration interaction expansions are less compact than those generated by classical selected configuration interaction heuristics.

One approach to increasing the active space on current QPUs is entanglement forging, a classical post-processing method that doubles the system size simulable on a fixed number of qubits~\cite{eddins_doubling_2022}.
Localized sample-based quantum diagonalization, the quantum counterpart of the classical fragment solver LASSCF, splits the active space into fragments that are each sampled on a QPU~\cite{wang2026localized}.
Quantum multi-programming instead executes several LUCJ circuits concurrently on a single QPU for parallel SQD calculations~\cite{bazayeva2026quantum}.
Herrmann \textit{et al.} ran fragment-molecular-orbital calculations with a sample-based selected-CI solver in parallel on three QPUs, either pooling the shots of shared circuits or assigning fragments to different processors~\cite{herrmann2026demonstration}.
\citet{mcfarthing2026noiseresilient} instead halved the qubits of SQD by remapping the opposite-spin Jastrow terms of LUCJ onto same-spin terms, so that only one spin register is run and the spin correlation is recovered in the product subspace, and treated [4Fe-4S] with 36 qubits.
Distributed quantum computing (DQC) offers a scalable, modular path beyond these single-processor limits by partitioning a single circuit across multiple QPUs~\cite{caleffi2024distributed,barral_review_2024,denchev_distributed_2008}. 
When quantum links are available, entanglement can be used to implement non-local gates between QPUs, referred to as gate teleportation~\cite{yimsiriwattana_distributed_2004,haner_distributed_2021,wu_entanglement-efficient_2023}.
When quantum links are unavailable, circuit cutting~\cite{piveteau_circuit_2024,mitarai_constructing_2021,tang_cutqc_2021,peng_simulating_2020} uses a quasi-probability decomposition of non-local gates into local operations that can be reconstructed classically at a sampling cost that grows with the number of cuts. 
These primitives have begun to reach quantum chemistry directly, for example in proposed distributed VQE approaches~\cite{khait2023variational,lee2026distributed} and the distributed unitary selective coupled-cluster (dUSCC) algorithm of Xue \textit{et al.}~\cite{xue_efficient_2025} that combines pseudo-commutativity with inter-module gate scheduling.
Similarly, Sriluckshmy \textit{et al.}~\cite{sriluckshmy_quantum_2025} distributed the LUCJ ansatz via wire cutting within the QCSC framework, using QSCI as an impurity solver in a ghost Gutzwiller embedding. 
In our own prior work~\cite{jones_analyzing_2025}, we systematically compared the suitability of several chemistry ans\"{a}tze for distribution, including unitary coupled-cluster singles and doubles (UCCSD)~\cite{kutzelnigg1991error,bartlett1989alternative,hoffmann1988unitary,bartlett1988expectation}, unitary paired coupled-cluster doubles (UpCCD), unitary paired coupled-cluster with generalized singles and doubles (UpCCGSD)~\cite{lee2018generalized}, the separable pair approximation with generalized singles (SPA+GS)~\cite{kottmann2022optimized}, and LUCJ~\cite{motta_bridging_2023}.
Overall, we found that LUCJ offers the most favorable properties for distribution via gate cutting, owing to its low sampling overhead and shot-budget requirements.

Unlike the fragment and multi-programming approaches above, we distribute a single LUCJ circuit across multiple QPUs.
We introduce distributed quantum-centric supercomputing (DQCSC), extending the QCSC framework~\cite{robledo-moreno_chemistry_2025,alexeev_quantum-centric_2024} by distributing the LUCJ ansatz across two QPUs via gate cuts at the boundary between the $\alpha$- and $\beta$-spin sectors, where the only coupling is a set of small-angle controlled-phase gates. 
In contrast to the wire-cutting approach of Sriluckshmy \textit{et al.}~\cite{sriluckshmy_quantum_2025}, our spin-sector gate cut preserves the chemical structure of the LUCJ ansatz and the full SQD post-processing pipeline.
Unlike the half-qubit SQD of \citet{mcfarthing2026noiseresilient}, which changes the ansatz so that one spin register suffices, our cut keeps the opposite-spin gates of LUCJ, whose effect the quasi-probability recombination restores.
In the current implementation, both spin-sector subcircuits run sequentially on the same device but are designed for parallel, multi-QPU execution as coupled hardware becomes available. 
Such hardware is beginning to appear, as processors joined by a real-time classical link have already executed cut circuits spanning two QPUs~\cite{carrera_vazquez_combining_2024}, and Sundaresan \textit{et al.}~\cite{sundaresan2026meter} recently connected two 120-qubit IBM Nighthawk processors with meter-scale L-couplers that perform controlled-Z gates between the processors with a mean fidelity of 94.75\%.
Because this fidelity is still well below that of on-chip two-qubit gates, cutting the few inter-sector gates remains the practical route for now, while the same spin-sector partition would allow these gates to be executed over such links once their fidelity improves. 
We benchmark distributed LUCJ (dLUCJ) against its monolithic counterpart on 156-qubit IBM Heron r2 and r3 processors across \ndiaMolecules\ diatomic molecules, hydrogen chains up to H$_{50}$ (100 qubits), and four polyacenes: undecacene, dodecacene, icosacene, and henicosacene, using SQD as the test case for the distribution method.
In this study, we show that dLUCJ reproduces the monolithic energies where the hardware samples carry signal and execute circuits whose monolithic form exceeds a single processor.
We then map where hardware noise, the sampling overhead $\kappa^{2}$ of the cut, and the classical post-processing end this regime, and give the runtime break-even of gate teleportation against cutting.
At these sizes the accuracy is limited by hardware noise, and from H$_{34}$ on the hardware energies still lie outside chemical accuracy of the classical reference energies, so a quantum advantage is not yet in reach, but the measured overheads and noise limits show which hardware and algorithmic improvements would move DQCSC toward it.
Because the cut acts on the ansatz and leaves the post-processing unchanged, it applies to other ans\"{a}tze whose $\alpha$ and $\beta$ spin sectors are coupled by controlled-phase gates, with a sampling overhead set by their angles, and its recombined quasi-probabilities can serve other methods that use the measured bitstrings.

\section{Theoretical Aspects}\label{section:theory}
\subsection{Electronic structure problem}
A central goal of molecular electronic structure theory is to find ground-state energies using a nonrelativistic Born--Oppenheimer Hamiltonian in the absence of an external field, defined as
\begin{equation}
    \Hat{H} = \sum_{\substack{pr \\ \sigma}} h_{pr} \Hat{a}^{\dagger}_{p\sigma}\Hat{a}_{r\sigma} + \frac{1}{2} \sum_{\substack{prqs \\ \sigma\tau}} (pr\vert qs) \Hat{a}^{\dagger}_{p\sigma}\Hat{a}^{\dagger}_{q\tau}\Hat{a}_{s\tau}\Hat{a}_{r\sigma},
    \label{eq:spinfreeHamiltonian}
\end{equation}
where $p,q,r,s$ denote general spatial orbitals, $\sigma,\tau$ denote spin functions, $h_{pr}$ and $(pr\vert qs)$ are one- and two-electron integrals, and $\Hat{a}^{\dagger}_{p\sigma}$ and $\Hat{a}_{p\sigma}$ denote fermionic creation and annihilation operators acting on spin-orbital $p\sigma$.
In second quantization, Slater determinants are represented by an occupation-number (ON) vector defined as
\begin{equation}
    \ket{\mathbf{x}} = \prod_{p\sigma} (\Hat{a}^{\dagger}_{p\sigma})^{x_{p\sigma}} \ket{\emptyset},
    \label{eq:ONVector}
\end{equation}
where $\ket{\emptyset}$ is the vacuum state, i.e., a wave function containing zero electrons, and $x_{p\sigma} \in \{0,1\}$.
As an example, consider the following restricted Hartree--Fock wave function, denoted as
\begin{equation}
    \ket{\mathbf{x}_{\mathrm{HF}}} = \ket{\underbrace{0\ldots0}_{N_{\mathrm{MO}}-N_{\beta}} \underbrace{1\ldots1}_{N_{\beta}} \underbrace{0\ldots0}_{N_{\mathrm{MO}}-N_{\alpha}} \underbrace{1\ldots1}_{N_{\alpha}}}.
    \label{eq:RHFExample}
\end{equation}
In this notation, the spin-orbitals belonging to the $\alpha$ spin sector, i.e., spin-orbitals where the spin component has a spin magnetic quantum number ($m_s$) of $+\frac{1}{2}$, belong to the right side of the ON vector, and the $\beta$ spin sector, i.e., spin-orbitals where $m_s=-\frac{1}{2}$, belong to the left side of the ON vector.
The ON vector is then mapped onto an element of the computational basis using the JW transformation, where $2N_{\mathrm{MO}}$ spin-orbitals are mapped to $2N_{\mathrm{MO}}$ qubits~\cite{jordan1928paulische}.
The occupation number is an important property of these bitstrings since it is required for the configuration recovery process of the SQD algorithm.
For a given electronic configuration $\mathbf{x}$, the number of spin-$\sigma$ electrons is defined as $N_{\mathbf{x}\sigma} = \sum_{p} x_{p\sigma}$ and the total number of electrons is defined as $N_{\mathbf{x}}=\sum_{\sigma}N_{\mathbf{x}\sigma}$.
In computer science parlance, $N_{\mathbf{x}}$ is the \textit{Hamming weight} of the bitstring $\mathbf{x}$.

In this study, we use the local unitary cluster Jastrow (LUCJ) ansatz, which provides a hardware-efficient and physically intuitive wave function for solving chemically relevant problems~\cite{motta_bridging_2023}.
The LUCJ ansatz is defined by applying generic one-body operators ($\Hat{K}_{\mu} = \sum_{pr,\sigma} K^{\mu}_{pr}\Hat{a}^{\dagger}_{p\sigma}\Hat{a}_{r\sigma}$) and density--density operators ($\Hat{J}_{\mu}=  \sum_{pr,\sigma\tau} J^{\mu}_{p\sigma,r\tau} \Hat{n}_{p\sigma}\Hat{n}_{r\tau}$) onto a restricted or unrestricted Hartree--Fock (HF) state in the JW mapping ($\ket{\mathbf{x}_{\mathrm{HF}}}$), defined as 
\begin{equation} 
    \ket{\Psi} = \prod_{\mu=1}^{L} e^{\Hat{K}_\mu} e^{i\Hat{J}_\mu}e^{-\Hat{K}_\mu} \ket{\mathbf{x}_{\mathrm{HF}}}.
    \label{eqn:lucj}
\end{equation}
\noindent A key benefit of the LUCJ ansatz is the ability to map it easily to different hardware topologies, such as heavy-hex qubit layouts found on IBM Heron processors, or square layouts found on the IBM Nighthawk processors. 
This ansatz has moderate circuit depths, owing to the local approximation invoked by the density--density operator between different spin sectors.
It is also related to both unitary coupled-cluster theory and adiabatic state preparation~\cite{motta_bridging_2023,matsuzawa_jastrow-type_2020,evangelista2019exact}.
The one-body orbital rotations compile to circuits of linear depth with a quadratic number of two-qubit gates, while the locality approximation lets the density--density terms compile to constant depth with a linear number of ZZ rotations.
We initialize the LUCJ ansatz parameters from the amplitudes of a classical coupled-cluster singles and doubles (CCSD) calculation.
In our previous work~\cite{jones2026analyzinginitializationstrategieslocal}, we showed that the resulting SQD energies are largely insensitive to the choice of initial amplitudes, with most initializations, including random amplitudes, recovering energies within chemical accuracy of the CCSD-initialized energies.
This is because the final energy is determined by configuration recovery and the Davidson diagonalization within SQD rather than by the initial amplitudes, and therefore the convergence of the CCSD amplitudes has a negligible effect on the energies reported here.

\subsection{Distributed quantum-centric supercomputing}
One of the central bottlenecks in quantum chemistry on current hardware is the size of the active space, that is, the number of correlated electrons and orbitals.
Building on the favorable properties of the LUCJ ansatz identified in our previous work~\cite{jones_analyzing_2025}, we exploit the natural partition between its two spin sectors to construct the dLUCJ ansatz, which distributes the circuit over two QPUs.

\begin{figure}[H]
    \centering
        \begin{subfigure}[b]{\textwidth}
        \centering
        \includegraphics[width=0.75\textwidth]{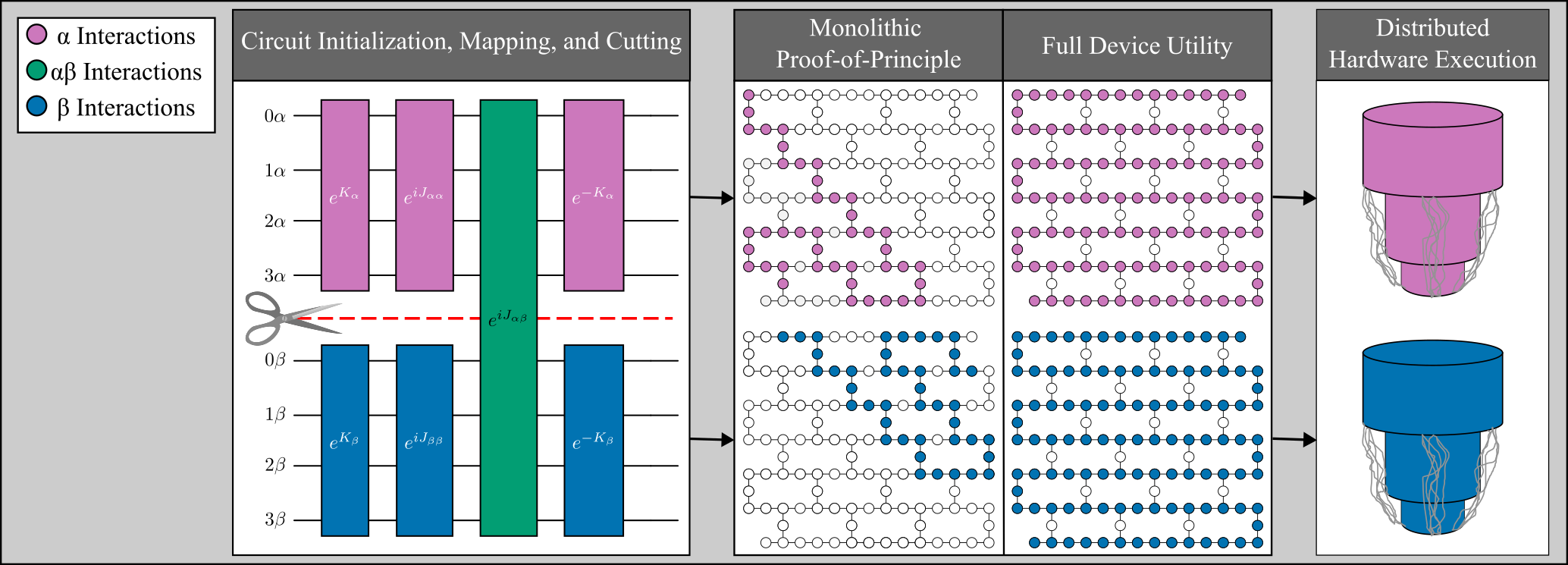}
        \caption{}
        \label{fig:overview2}
        \end{subfigure}
        \hfill
        \begin{subfigure}[b]{0.35\textwidth}
        \centering
        \includegraphics[width=\textwidth]{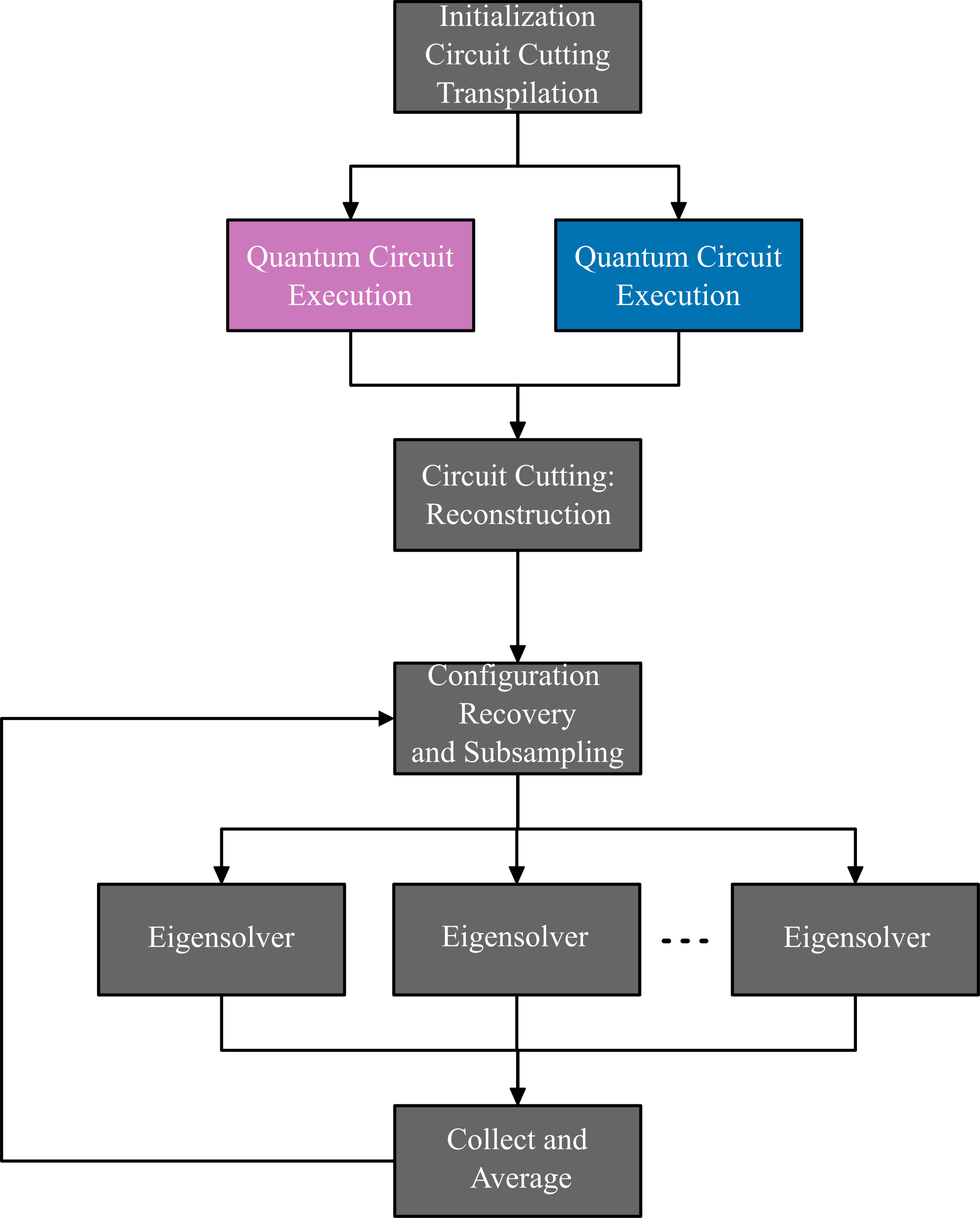}
        \caption{}
        \label{fig:overview_SQD}
        \end{subfigure}
\caption{\textbf{Distributed Quantum-Centric Supercomputing Overview.}
(a) Following the circuit initialization and mapping, we perform circuit cutting to distribute the $\alpha$ spin-orbitals (pink) and $\beta$ spin-orbitals (blue) to separate QPUs for distributed hardware execution (executed sequentially on one QPU in this work).
Additionally, in the case of the monolithic proof-of-principle circuits that can be mapped to a single heavy-hex QPU, the ancilla qubits required to incorporate the $\alpha$--$\beta$ interactions are shown in green.
(b) Overview of the distributed quantum-centric supercomputing (DQCSC) framework.}
\label{fig:overview}
        \end{figure}

The structure of the LUCJ ansatz (Eq.~\ref{eqn:lucj}) offers a physically motivated partitioning scheme, because most of its operations remain local to one spin sector.
As shown in \Fig~\ref{fig:overview}a, the $\alpha$- and $\beta$-spin orbitals evolve independently under the one-body orbital rotations and the same-spin density--density terms, and the two sectors interact only through the opposite-spin part of $\hat J_{\mu}$, $\hat J_{\mu}^{\alpha\beta}=\sum_{p\in\mathcal{I}}J^{\mu}_{p\alpha,p\beta}\hat n_{p\alpha}\hat n_{p\beta}$, which is implemented with controlled-phase gates $\mathrm{CP}(\theta)$.
The index set $\mathcal{I}$ depends on the hardware.
On heavy-hex device topologies, such as the 156-qubit IBM Heron processors used throughout this study, the monolithic circuit uses the standard mapping $\mathcal{I}=\{4j,\ j=0,\ldots,\lfloor(N_{\mathrm{MO}}-1)/4\rfloor\}$, in which ancilla qubits mediate the opposite-spin couplings and only every fourth $\alpha\beta$ pair is coupled.
The distributed circuit instead uses a square mapping~\cite{motta_bridging_2023}, $\mathcal{I}=\{0,\ldots,N_{\mathrm{MO}}-1\}$, in which every $\alpha$ orbital couples to its $\beta$ partner, so the distributed ansatz has four times as many opposite-spin couplings as the monolithic one and the two are not identical circuits.
This maximizes the inter-sector correlation captured by the ansatz and identifies the $N_{\mathrm{MO}}L$ controlled-phase gates, for $N_{\mathrm{MO}}$ spatial orbitals and $L$ layers, as the natural and minimal cut.
Each spin-sector circuit needs $N_{\mathrm{MO}}$ rather than $2N_{\mathrm{MO}}$ qubits, so the largest accessible active space is set by the longest connected qubit chain of a single device instead of its total number of qubits.

To distribute the LUCJ ansatz (Eq.~\ref{eqn:lucj}) we use circuit cutting~\cite{piveteau_circuit_2024,mitarai_constructing_2021} with the Qiskit circuit-cutting add-on~\cite{qiskit-addon-cutting,shehzad_automated_2024}, which implements virtual two-qubit gates with single-qubit operations sampled from a quasi-probability decomposition (QPD) using local operations, so no classical communication between devices is needed.
We follow the notation of Piveteau and Sutter~\cite{piveteau_circuit_2024}, where a nonlocal gate corresponding to the unitary channel $\mathcal{U}$ is simulated with a QPD
\begin{equation}
    \mathcal{U}=\sum_{i}a_{i}\mathcal{F}_{i},
    \label{eqn:qpd}
\end{equation}
where the $\mathcal{F}_{i}$ are local operations that the hardware can realize and the real coefficients $a_{i}$ may be negative.
The sampling overhead of the decomposition is $\kappa^{2}$, where $\kappa=\sum_{i}|a_{i}|$ is the one-norm of its coefficients, and the smallest $\kappa$ achievable with local operations is the $\gamma$-factor $\gamma_{\mathrm{LO}}(U)$~\cite{piveteau_circuit_2024}.
When each of the $n_{\mathrm{cut}}$ cut gates $U_{1},\ldots,U_{n_{\mathrm{cut}}}$ is decomposed optimally and independently, the circuit is simulated by the product of their decompositions, whose sampling overhead is~\cite{piveteau_circuit_2024}
\begin{equation}
    \kappa^{2}=\prod_{j=1}^{n_{\mathrm{cut}}}\gamma_{\mathrm{LO}}(U_{j})^{2}.
    \label{eq:totalsamplingoverhead}
\end{equation}
The circuit-cutting add-on executes this product decomposition as $Q$ subexperiments with coefficients $a_{1},\ldots,a_{Q}$, whose one-norm is $\kappa$.
We generate the subexperiments with \texttt{generate\_\allowbreak cutting\_\allowbreak experiments} at \texttt{num\_samples}$\,=10^{3}$, so every term of the product decomposition whose probability $|a_{i}|/\kappa$ is at least $10^{-3}$ is kept with its exact coefficient, and the remaining terms are sampled in proportion to $|a_{i}|$, which yields at most $10^{3}$ distinct subexperiments.
For a controlled rotation, $\gamma_{\mathrm{LO}}(\mathrm{CR}_{Z}(\theta))=1+2|\sin(\theta/2)|$~\cite{piveteau_circuit_2024}.
A controlled-phase gate $\mathrm{CP}(\theta)$ differs from $\mathrm{CR}_{Z}(\theta)$ only by a phase gate on the control qubit, and local unitaries leave the $\gamma$-factor unchanged~\cite{piveteau_circuit_2024}, so $\gamma_{\mathrm{LO}}(\mathrm{CP}(\theta))=1+2|\sin(\theta/2)|$ as well.
With square connectivity $n_{\mathrm{cut}}=N_{\mathrm{MO}}L$, so that
\begin{equation}
    \kappa^{2}=\prod_{j=1}^{N_{\mathrm{MO}}L}\left(1+2\left|\sin\frac{\theta_{j}}{2}\right|\right)^{2}.
    \label{eq:cpoverhead}
\end{equation}
An expectation value of the uncut circuit is recovered as the sum of the subexperiment expectation values weighted by their coefficients $a_{i}$, and estimating it to a fixed accuracy requires $\kappa^{2}$ times as many shots as running the uncut circuit~\cite{piveteau_circuit_2024,temme_error_2017,mitarai_overhead_2021}.
Matching the precision of the uncut circuit with $|\chi|$ evaluations therefore needs $|\chi|\kappa^{2}$ shots in total, which we divide equally over the $Q$ subexperiments,
\begin{equation}
    |\chi|_{\mathrm{QPD}}=|\chi|\,\frac{\kappa^{2}}{Q}\quad\text{shots per subexperiment.}
    \label{eqn:shot-scaling}
\end{equation}

The sampling overhead $\kappa^{2}$ of the dLUCJ cut is far smaller than for other ans\"{a}tze for two reasons.
First, the cut gates are $\mathrm{CP}(\theta)$ gates (Eq.~\ref{eq:cpoverhead}) rather than the CZ or CX gates of UCCSD, UpCCD, UpCCGSD and SPA+GS~\cite{jones_analyzing_2025}, for which $\gamma_{\mathrm{LO}}(\mathrm{CX})=\gamma_{\mathrm{LO}}(\mathrm{CZ})=3$, a sampling overhead of 9 per gate~\cite{piveteau_circuit_2024}.
Second, the angles $\theta_j$ are small because the ansatz is initialized from CCSD amplitudes, although the overhead still grows with the number of cut gates and with their angles.
We analyze two classes of circuits (\Fig~\ref{fig:overview}a): proof-of-principle circuits small enough to run monolithically on one QPU, for which LUCJ and dLUCJ can be compared directly, and circuits whose monolithic form exceeds a single processor and which can be executed only as dLUCJ.

Following hardware execution, the bitstrings of the two subcircuits are recombined into a quasi-probability distribution whose expectation is the bitstring distribution of the monolithic circuit.
Each joint bitstring is weighted by the coefficient of its subexperiment and by the sign $(-1)^{p}$, where $p$ is the parity of the mid-circuit QPD measurement outcomes of both subcircuits in that shot, which is the per-shot factor that the circuit-cutting add-on applies when it reconstructs expectation values~\cite{qiskit-addon-cutting}.
Because some of these signed weights are negative, the recombined weight of a bitstring can itself be negative, and SQD samples in proportion to the absolute weights (Section~\ref{section:postprocessing}).
As illustrated in \Fig~\ref{fig:overview}b, the recombined distribution then enters SQD configuration recovery and subspace diagonalization as the output of a monolithic LUCJ circuit would, so the classical post-processing is otherwise unchanged.
The LUCJ and dLUCJ workflows therefore differ only in how the samples are generated, and any difference in the resulting energies reflects the distribution step, its sampling overhead, and the different noise experienced by the shorter spin-sector circuits.
We refer to the combined workflow as DQCSC, a modular extension of the QCSC framework~\cite{robledo-moreno_chemistry_2025} that inherits its properties.

\subsection{Sample-based quantum diagonalization}
Following the mapping of the quantum circuit to hardware, the next steps involve hardware execution and sample-based quantum diagonalization (SQD). 
Due to the nature of pre-fault-tolerant quantum computers, the wave function $\ket{\Psi}$ (Eq. \ref{eqn:lucj}) is prepared multiple times and measured in the computational basis to form a set of noisy measurement configurations, defined as
\begin{equation}
    \Tilde{\chi} = \{ \mathbf{x} \vert \mathbf{x} \sim \Tilde{P}_{\Psi}(\mathbf{x}) \},
    \label{eq:NoisyDistribution}
\end{equation}
\noindent where the bitstrings represent electronic configurations denoted as $\mathbf{x}\in \{0,1\}^{2N_{\mathrm{MO}}}$ and $\Tilde{P}_{\Psi}(\mathbf{x})=\mel{\mathbf{x}}{\Tilde{\rho}}{\mathbf{x}}$, where $\Tilde{\rho}$ is the noisy density matrix prepared on the hardware.
Similarly, a set of noiseless configurations is defined as 
\begin{equation}
    \chi = \{ \mathbf{x} \vert \mathbf{x} \sim P_{\Psi}(\mathbf{x}) \},
    \label{eq:NoiselessDistribution}
\end{equation}
\noindent where $P_{\Psi}(\mathbf{x}) = \vert \braket{\mathbf{x}}{\Psi} \vert^{2}$.
Because the hardware is noisy, the measured distribution $\Tilde{P}_{\Psi}$ also contains ``deadwood'' configurations, which do not contribute to the target low-energy states~\cite{ivanic2001identification}.
To this end, the self-consistent configuration recovery process has been introduced~\cite{robledo-moreno_chemistry_2025} to perform a partial probabilistic recovery of noiseless configurations from $\Tilde{\chi}$.
The goal of configuration recovery is to target configurations $\mathbf{x}$ that contain the wrong particle number, i.e., $N_{\mathbf{x}}$ does not match the desired particle number specified by the charge and spin state of the system, and correct them through an iterative process.
This process generates a set of recovered configurations $\chi_{\mathrm{R}}$ used in the following subspace diagonalization step.

From the recovered set $\chi_{\mathrm{R}}$, we then draw $n_{\mathrm{b}}$ batches $\mathcal{S}^{(1)},\ldots,\mathcal{S}^{(n_{\mathrm{b}})}$ of $d$ configurations each, with each $\mathbf{x}$ chosen with a probability proportional to how often it occurs in $\chi_{\mathrm{R}}$.
For dLUCJ, these frequencies are the absolute values of the recombined quasi-probabilities, renormalized (see above), on the \textsc{Fulqrum} path used for the chains and polyacenes, whereas the PySCF path used for the diatomics receives the distinct measured strings without weights.
The next step draws inspiration from classical~\cite{evangelista2014adaptive,holmes_heat-bath_2016,holmes2016efficient,tubman2016deterministic,schriber2016communication,schriber2017adaptive,sharma_semistochastic_2017} and quantum (QSCI)~\cite{kanno_quantum-selected_2023,nakagawa2024adapt} selected configuration interaction approaches, where the Hamiltonian is projected and diagonalized over each $\mathcal{S}^{(k)}: k=1,\ldots,n_{\mathrm{b}}$, where the projected many-body Hamiltonian is defined as
\begin{equation}
    \Hat{H}_{\mathcal{S}^{(k)}} = \Hat{P}_{\mathcal{S}^{(k)}} \Hat{H} \Hat{P}_{\mathcal{S}^{(k)}},
    \label{ed:projectedHamiltonian}
\end{equation}
with the projection operator defined as $\Hat{P}_{\mathcal{S}^{(k)}}=\sum_{\mathbf{x}\in \mathcal{S}^{(k)}} \ket{\mathbf{x}}\bra{\mathbf{x}}$.
The corresponding energies and wave functions of each batch are then labeled $E^{(k)}$ and $\ket{\Psi^{(k)}}$, respectively, and obtained with the Davidson algorithm~\cite{davidsorq1975theiterative}.
Additionally, at each step of the self-consistent configuration recovery process, the orbital occupancies for each spin-orbital ($p\sigma$) are obtained by averaging over the $n_{\mathrm{b}}$ batches, defined as
\begin{equation}
    n_{p\sigma} = \frac{1}{n_{\mathrm{b}}}\sum_{1\le k\le n_{\mathrm{b}}} \mel{\Psi^{(k)}}{\Hat{n}_{p\sigma}}{\Psi^{(k)}}.
\end{equation}
Lastly, we note that the initial set of orbital occupations, denoted as $\mathbf{n}$ for the full set of orbitals, is obtained by post-selecting the raw quantum samples on Hamming weight, that is, by keeping only the samples with the correct numbers of $\alpha$ and $\beta$ electrons.

We note that, in this study, the overall SQD workflow remains the same for both the LUCJ and dLUCJ ans\"{a}tze and that the primary difference between the LUCJ and dLUCJ ans\"{a}tze is how the bitstrings are generated using real hardware and reconstructed before post-processing. 
Because we run two sets of executions for the dLUCJ ansatz, we recover two sets of noisy configurations: one for the $\alpha$ spin sector and one for the $\beta$ spin sector.
After evaluating on real hardware, we pair the $\alpha$ and $\beta$ half-strings shot by shot within each QPD subexperiment and concatenate them as $\beta|\alpha$, so that the $\alpha$ spin orbitals occupy the low-order bits as they do in the monolithic circuit.
The two subcircuits run as separate jobs of one batch, and the $\alpha$ half is identified by the job that executed the $\alpha$ subcircuit, not by the order in which the results are returned.
Each joint string is then weighted by the coefficient of its subexperiment times $(-1)^{p}$, where $p$ is the parity of the QPD measurement register of both halves in that shot, which yields the signed quasi-probability distribution described above.
In noiseless simulations of the circuits run on hardware, this signed recombination reproduces the distribution of the uncut circuit, whereas dropping the parity sign reproduces the circuit with the cut gates deleted (\SuppSection~\ref{section:noiselesscheck}).
All dLUCJ energies were recomputed from the signed counts, except for three of the 20-iteration runs of H$_{34}$ with $10^{6}$ evaluations (cc-pVDZ with $n_{\mathrm{b}}=25$ and cc-pVTZ with $n_{\mathrm{b}}=20$ and 25), whose reruns could not be completed with the available computational resources and for which \SuppTable~\ref{tab:chain_energies_20iter} lists and marks the earlier values obtained without the sign.

\section{Computational Details}\label{section:compdetails}
\subsection{Hardware runs}
Circuits were built with \textsc{ffsim} 0.0.60~\cite{sung2026ffsim}, transpiled at optimization level 3 with Qiskit 2.2.1~\cite{qiskit2024}, and executed through Qiskit Runtime on 156-qubit IBM Heron processors, monolithic LUCJ as single jobs and dLUCJ in batch mode.
Besides CZ, $\sqrt{X}$, $X$ and $R_{Z}$, the basis gates of these processors include the fractional gates $R_{X}(\theta)$ and $R_{ZZ}(\theta)$, which the transpiler uses only when fractional gates are enabled.
We did not enable them, so the transpiled circuits contain only CZ, $\sqrt{X}$, $X$ and $R_{Z}$ gates, and every two-qubit gate in the executed circuits, and in the gate counts we report, is a CZ gate.
The diatomics used $|\chi|=10^{4}$ evaluations, with LUCJ on \texttt{ibm\_quebec} and dLUCJ on \texttt{ibm\_aachen}.
The hydrogen chains and polyacenes were run in two campaigns.
In the first, with $|\chi|=8\times10^{4}$, LUCJ ran on \texttt{ibm\_quebec}, except for H$_{2}$, H$_{10}$, H$_{18}$ and undecacene, which ran on \texttt{ibm\_pittsburgh}, and dLUCJ ran on \texttt{ibm\_pittsburgh}.
In the second, with $|\chi|=10^{6}$ (H$_{34}$, H$_{42}$, H$_{50}$ and the four polyacenes), LUCJ ran on \texttt{ibm\_pittsburgh}, and dLUCJ ran on \texttt{ibm\_aachen} for H$_{34}$, H$_{42}$, H$_{50}$ and icosacene and on \texttt{ibm\_pittsburgh} for undecacene, dodecacene and henicosacene.
Icosacene and henicosacene have no monolithic LUCJ circuit, because their 164 and 172 qubits exceed the 156 qubits of one processor.
To test whether the \texttt{ibm\_quebec} LUCJ results depend on the device, we also reran the H$_{34}$ LUCJ circuits with $8\times10^{4}$ evaluations on \texttt{ibm\_pittsburgh} in all three basis sets.
LUCJ and dLUCJ therefore share a device for H$_{2}$, H$_{10}$, H$_{18}$, H$_{34}$ and undecacene at $8\times10^{4}$ evaluations and for undecacene and dodecacene at $10^{6}$.
All runs used the default settings of the Qiskit Runtime Sampler, with no error suppression (dynamical decoupling, gate twirling and measurement twirling disabled), except the $10^{6}$-evaluation henicosacene run, which enabled measurement twirling.
For dLUCJ, each of the $Q$ QPD subexperiments is run for $|\chi|\kappa^{2}/Q$ shots per subexperiment (Eq.~\ref{eqn:shot-scaling}) ($Q=10$--$265$ for the chains and polyacenes with $8\times10^{4}$ evaluations and up to 274 with $10^{6}$, depending on the system and basis set; \SuppTables~\ref{tab:diatomic_circuits} and~\ref{tab:chain_circuits}), and the two spin-sector circuits of a run were executed sequentially in one batch.

\subsection{Post-processing}\label{section:postprocessing}
Counts were post-processed with \textsc{qiskit-addon-sqd} 0.12.0~\cite{qiskit-addon-sqd}.
For the diatomics, we post-processed the counts of every LUCJ and dLUCJ run with three configuration interaction solvers: the PySCF solver in \textsc{qiskit-addon-sqd}, \textsc{Dice}~\cite{holmes_heat-bath_2016,sharma_semistochastic_2017} through the \textsc{qiskit-addon-dice-solver}~\cite{qiskit-addon-dice-solver}, and \textsc{Fulqrum}~\cite{nation2026generalized}, each with $10^{4}$ samples per batch, 10 configuration-recovery iterations, and 15 batches.
For the PySCF solver, the total spin was targeted from the multiplicity, with an energy tolerance of $10^{-8}\,E_{\mathrm{h}}$, an occupancy tolerance of $10^{-5}$, and a carry-over threshold of $10^{-4}$, identically for LUCJ and dLUCJ.
All three solvers give identical energies for the closed-shell diatomics.
For the open-shell diatomics, however, only the PySCF solver never falls below the exact target-spin energy, whereas \textsc{Dice} converges to states of a different spin in some runs and \textsc{Fulqrum} lies 150--1{,}530\,m$E_{\mathrm{h}}$ above it, because our \textsc{Fulqrum} driver uses a single list of half-strings for both spins, which is valid only for closed-shell systems.
All diatomic results reported in this work therefore use the PySCF solver (\SuppFig~\ref{fig:diatomic_solvers}).
For the hydrogen chains and polyacenes, the subspace was diagonalized with \textsc{Fulqrum}~\cite{nation2026generalized}, with $d=\nspb$ samples per batch, 10 configuration-recovery iterations (the 20-iteration runs of LUCJ for H$_{42}$ and dLUCJ for H$_{34}$ with $10^{6}$ evaluations are listed separately in \SuppTable~\ref{tab:chain_energies_20iter} and are not used for any number in the main text), $n_{\mathrm{b}}=10$, 15 or 20 batches (also 25 and 30 for H$_{34}$ and larger), a carry-over threshold of $10^{-4}$ and a Davidson tolerance of $10^{-10}$, which gives a residual norm of $10^{-5}$, matching the PySCF solver.
H$_{2}$ and H$_{10}$ used $10^{4}$ samples per batch and 15 batches.
The PySCF-solver runs of the diatomics use a fixed random seed and stop early once the energy and occupancy tolerances are met.
The \textsc{Fulqrum} runs, by contrast, are not seeded and always complete the set number of iterations.
Twelve unseeded run sets were post-processed twice.
The lowest energy changed by \repTenLo--\repTenHi\,m$E_{\mathrm{h}}$ for the six H$_{34}$ run sets with $8\times10^{4}$ evaluations and $n_{\mathrm{b}}=10$, by \repFifA\ and \repFifB\,m$E_{\mathrm{h}}$ for the two H$_{34}$ LUCJ run sets with $n_{\mathrm{b}}=15$ (\texttt{ibm\_quebec}, STO-3G and cc-pVDZ, or \repFifPpA\ and \repFifPpB\ percentage points of the correlation energy), and by at most 0.8\,m$E_{\mathrm{h}}$ for the four H$_{42}$ and H$_{50}$ run sets with $10^{6}$ evaluations.
Where a run set was repeated, we report the lower of the two energies, and both results are kept in the data repository.
Future runs should be seeded.
\textsc{Fulqrum} does not diagonalize the full product of the $d$ sampled $\alpha$ and $\beta$ strings ($d^{2}=4\times10^{8}$ determinants, the nominal subspace dimension) but a subset selected by its RAMPS procedure~\cite{nation2026generalized}.
Across the runs of each system, the lowest-energy batch of the final iteration diagonalized between \ndimeffHoneeightlo\ and \ndimeffHoneeighthi\ determinants for H$_{18}$, between \ndimeffHthreefourlo\ and \ndimeffHthreefourhi\ for H$_{34}$, between \ndimeffHfourtwolo\ and \ndimeffHfourtwohi\ for H$_{42}$ and between \ndimeffHfiftylo\ and \ndimeffHfiftyhi\ for H$_{50}$, as read from the job logs.
A count of one means that the reported energy of that run is the energy of a single determinant.

The recombined dLUCJ distribution can contain negative weights, whereas the configuration recovery and batch sampling of SQD require a probability distribution.
We therefore sample in proportion to the absolute weights, which is what \textsc{qiskit-addon-sqd} does when it receives signed weights~\cite{qiskit-addon-sqd}, and compare this choice with setting the negative weights to zero and with the nearest probability distribution~\cite{smolin_efficient_2012} in \SuppSection~\ref{section:negativeweights}.
From H$_{26}$ on and for the polyacenes, every shot yields a distinct string, so each string carries the sign of its subexperiment coefficient times its QPD parity, and the share of the total absolute weight that falls on negative strings stays within 0.5 percentage points of the share carried by the negative QPD coefficients.
For H$_{34}$ in the STO-3G basis, the strings with negative weight make up \negstrHthreefourLo--\negstrHthreefourHi\% of the distinct strings but carry only \negabsHthreefour\% of the total absolute weight.
This share is \negabsChainLo--\negabsChainHi\% for the hydrogen chains from H$_{26}$ to H$_{50}$ but \negabsAceneLo--\negabsAceneHi\% for the polyacenes, whose decompositions contain more subexperiments and a larger sampling overhead, so the sign of the weights matters considerably more there.
Because SQD diagonalizes the Hamiltonian exactly within the sampled subspace, every reported energy remains a variational upper bound, and the choice of sampling distribution affects only which configurations enter that subspace.
This treatment applies to the hydrogen chains and polyacenes, which were post-processed with \textsc{Fulqrum}, whereas the diatomics were post-processed with the PySCF solver, which receives the measured strings without their weights (\SuppSection~\ref{section:diatomiccontrol}).

Each batch yields a variational energy $E^{(k)}$, and we aggregate the $n_{\mathrm{b}}$ batch energies of the final iteration in two ways, identically for LUCJ, dLUCJ and the random-sample control.
The reported energy is the minimum over batches, $E=\min_{k}E^{(k)}$, which is the tightest variational bound obtained, and for each run we also report the mean and standard deviation over batches (\SuppTable~\ref{tab:chain_energies}).
Across the \nbatchruns\ chain and polyacene runs with job logs (the entries of \SuppTable~\ref{tab:chain_energies} without a mean and standard deviation are the runs whose job logs are not available), the standard deviation over batches is at most \nbatchstdmax\,m$E_{\mathrm{h}}$ and the mean lies at most \nbatchgapmax\,m$E_{\mathrm{h}}$ above the minimum, far less than the differences between systems, methods and shot budgets discussed in the text, so none of the conclusions depends on the choice of aggregate.
Over the batch counts $n_{\mathrm{b}}$ of a run set, the lowest energy is reported.
An earlier version of the \textsc{Fulqrum} driver kept only the last batch of each iteration rather than the best.
All chain and polyacene energies reported here were recomputed after this was fixed.
The diatomics are not affected, because they were processed with the PySCF solver of \textsc{qiskit-addon-sqd}, which aggregates the batches internally.

\subsection{Reference energies}
All reference CASCI calculations were performed using \textsc{PySCF} version 2.10.0~\cite{sun_pyscf_2018,sun2020recent}, while reference DMRG~\cite{schollwock2005density,baiardi2020density} calculations were performed using \textsc{block2}~\cite{zhai_block2_2023} through the \textsc{PySCF} DMRG interface with a bond dimension of 1,000 and a convergence tolerance of $10^{-10}\,E_{\mathrm{h}}$.
For undecacene and dodecacene, we also ran DMRG with bond dimensions up to $M=4{,}000$ and use the variational energy at $M=4{,}000$, which lies 62 and 66\,m$E_{\mathrm{h}}$ below the energy at $M=1{,}000$.
Extrapolating the energies of a reverse sweep from $M=4{,}000$ to $M=1{,}000$ to zero discarded weight gives $-1736.230\pm0.012$ and $-1887.052\pm0.018\,E_{\mathrm{h}}$, a further 62 and 88\,m$E_{\mathrm{h}}$ lower, but these extrapolated energies are estimates rather than variational bounds, so we do not use them as references.
For H$_{34}$, we repeated DMRG in all three basis sets with a reverse sweep from $M=2{,}000$ to $M=500$ and use the variational energy at $M=2{,}000$, which lies 6.5, 0.67 and 0.39\,m$E_{\mathrm{h}}$ below the energy at $M=1{,}000$ in STO-3G, cc-pVDZ and cc-pVTZ.
Extrapolating these sweeps to zero discarded weight lowers the energies by a further 8.6, 0.02 and 0.23\,m$E_{\mathrm{h}}$, which is small compared with the smallest deviation of any H$_{34}$ hardware energy from $E_{\mathrm{ref}}$ in each basis set (53.8, 21.8 and 15.1\,m$E_{\mathrm{h}}$).
The other hydrogen chains use the energy at $M=1{,}000$.
Reference HCI calculations were performed using \textsc{Dice}~\cite{holmes_heat-bath_2016,sharma_semistochastic_2017} through the \textsc{qiskit-addon-dice-solver}~\cite{qiskit-addon-dice-solver} without the perturbative correction, which keeps the HCI energies variational.
We ran HCI at the default selection threshold of the solver ($5\times10^{-4}$) for every system and at $10^{-5}$ and $10^{-6}$ for the systems where these calculations completed, and we use the lowest HCI energy of each system (thresholds in \SuppTable~\ref{tab:chain_energies}).
We compare every hardware energy with three classical references: the HCI energy, the DMRG energy and the best classical energy, $E_{\mathrm{ref}}$, which is the lowest of the CASCI, HCI and DMRG energies available.
All three are variational and therefore lie at or above the exact energy.
For the diatomics, $E_{\mathrm{ref}}$ is the exact FCI energy of the target spin state, computed from the active-space Hamiltonian of each hardware run, which writes an FCIDUMP file for reproducibility.
Spin-adapted DMRG reproduces these energies to within $10^{-6}$\,$E_{\mathrm{h}}$.
For the hydrogen chains, the best classical energy is CASCI for H$_{2}$ and H$_{10}$, where exact diagonalization within the active space remains computationally tractable, HCI for H$_{18}$ in STO-3G and for H$_{26}$ in STO-3G and cc-pVTZ, and DMRG for the other chains.
For the polyacenes, it is DMRG for undecacene, dodecacene and henicosacene and HCI for icosacene.
Where both are available (H$_{2}$ and H$_{10}$), DMRG agrees with CASCI to within $10^{-9}\,E_{\mathrm{h}}$.
At the default threshold, HCI lies 0.26--0.48\,m$E_{\mathrm{h}}$ above CASCI for H$_{10}$, 1.9--7.7\,m$E_{\mathrm{h}}$ above DMRG for H$_{18}$ and 31--71\,m$E_{\mathrm{h}}$ above DMRG for H$_{50}$.
The tighter thresholds remove most of this gap.
The lowest HCI energy agrees with CASCI to within $10^{-8}\,E_{\mathrm{h}}$ for H$_{10}$, lies between 1.1\,m$E_{\mathrm{h}}$ below and 0.5\,m$E_{\mathrm{h}}$ above DMRG for H$_{18}$ and H$_{26}$, 0.04--3.1\,m$E_{\mathrm{h}}$ above DMRG for H$_{34}$ and H$_{42}$ in cc-pVDZ and cc-pVTZ, 4.5\,m$E_{\mathrm{h}}$ above DMRG for H$_{50}$ in cc-pVDZ, and 7.0 and 11.6\,m$E_{\mathrm{h}}$ above DMRG for undecacene and dodecacene.
Where only the default threshold completed (H$_{34}$ and H$_{42}$ in STO-3G, H$_{50}$ in STO-3G and cc-pVTZ, icosacene and henicosacene), HCI lies 31--71\,m$E_{\mathrm{h}}$ above DMRG, except for icosacene, where it lies 41\,m$E_{\mathrm{h}}$ below.
Throughout this work, we report the recovered fraction of the correlation energy, $(E_{\mathrm{HF}}-E)/(E_{\mathrm{HF}}-E_{\mathrm{ref}})$.
Since every reference is variational, and therefore lies at or above the exact energy, this fraction is an upper bound on the fraction of the exact correlation energy.

\subsection{Diatomic control and solver ceiling}
For each of the 280 diatomic calculations, we computed three quantities from the active-space Hamiltonian that the hardware run writes to an FCIDUMP file.
First, the exact ground-state energy of the target spin state, computed with PySCF.
Second, the solver ceiling, which is the energy the SQD PySCF solver returns when it is given every possible $\alpha$ and $\beta$ string, and is therefore the best result any sampler can achieve with this solver.
Third, a random-sample control, in which we replaced the hardware bitstrings with as many uniformly random $2N_{\mathrm{MO}}$-bit strings as the LUCJ run has unique strings and ran the identical SQD calculation.
For two cases (F$_2$/STO-3G with $L=1$ and Li$_2$/cc-pVDZ with $L=3$), none of these random strings had the correct numbers of $\alpha$ and $\beta$ electrons, so we enlarged the random sample in tenfold steps until it contained at least one valid string.
Each random sample uses a fixed seed derived from the molecule, basis set, and number of layers, so the control is reproducible.
Finally, we compare every sampler with the solver ceiling rather than with the exact energy, which separates the quality of the samples from the limitations of the solver.

\subsection{Raw-count diagnostics}
Each sampled bitstring has one half for each spin sector, and each half has one bit for each of the $N_{\mathrm{MO}}$ spatial orbitals.
Since $N_{\alpha}=N_{\beta}$, we call a bitstring valid when both halves contain exactly $N_{\alpha}$ occupied orbitals.
A uniformly random half-string has this property with probability $\binom{N_{\mathrm{MO}}}{N_{\alpha}}/2^{N_{\mathrm{MO}}}$, so a uniformly random bitstring is valid with probability $[\binom{N_{\mathrm{MO}}}{N_{\alpha}}/2^{N_{\mathrm{MO}}}]^{2}$.
As a diagnostic of the raw samples, we use the excitation level $\ell$ of each valid half-string, defined as the number of electrons in that spin sector that occupy orbitals outside the HF occupied set~\cite{helgaker2013molecular}, and we compare its mean with the value expected for uniformly random strings.
If the $N_{\alpha}$ occupied orbitals were drawn uniformly at random, each would lie outside the HF set with probability $(N_{\mathrm{MO}}-N_{\alpha})/N_{\mathrm{MO}}$, which gives an expected excitation level of $N_{\alpha}(N_{\mathrm{MO}}-N_{\alpha})/N_{\mathrm{MO}}$.
A half-string with $\ell=1$ is a single excitation of the HF determinant and one with $\ell=2$ is a same-spin double excitation.
Each spin sector has $N_{\alpha}(N_{\mathrm{MO}}-N_{\alpha})$ single excitations, one for every pair of an occupied and a virtual orbital, and $\binom{N_{\alpha}}{2}\binom{N_{\mathrm{MO}}-N_{\alpha}}{2}$ same-spin double excitations, one for every choice of two occupied and two virtual orbitals~\cite{helgaker2013molecular}.
We report how many of these appear among the valid half-strings, with the two spin sectors pooled.
The dLUCJ counts are quasi-probabilities, because the counts of each subexperiment are multiplied by its QPD coefficient and some of these coefficients are negative~\cite{mitarai_constructing_2021,piveteau_circuit_2024}.
For H$_{34}$ in the STO-3G basis, \negstrHthreefourLo--\negstrHthreefourHi\% of the distinct strings carry a negative weight, so these diagnostics record only whether a string appears and not its weight.

\subsection{Gate counts of alternative ans\"{a}tze}
Following the setup of \citet{jones_analyzing_2025}, we compare against alternative ans\"{a}tze for the STO-3G hydrogen chains with all orbitals active.
We build UCCSD, UpCCGSD, UpCCD and SPA+GS with Tequila~\cite{kottmann2021tequila} and compile them to Qiskit circuits with the Jordan--Wigner mapping.
The SPA+GS ansatz pairs the spatial orbitals $2i$ and $2i+1$ for $i=0,\ldots,N_{\mathrm{MO}}/2-1$, which gives one electron pair for each of the $N_{\mathrm{MO}}/2$ pairs of orbitals.
We counted the two-qubit gates of the compiled circuit and the variational parameters of the Tequila circuit, which are $n_{o}n_{v}+(n_{o}n_{v})^{2}$ for UCCSD, $2\binom{N_{\mathrm{MO}}}{2}$ for UpCCGSD with one layer, $N_{\mathrm{MO}}^{2}/2$ for SPA+GS and $n_{o}n_{v}$ for UpCCD, with $n_{o}=n_{v}=N_{\mathrm{MO}}/2$.
UCCSD is built as a single product of excitation gates, one per parameter.
The counts include neither routing to the device connectivity, which would add gates, nor transpiler gate cancellation, which would remove some.
UCCSD was compiled up to $N_{\mathrm{MO}}=18$, and beyond that its gate count is extrapolated as the number of parameters times $c_{0}+c_{1}N_{\mathrm{MO}}$, a Pauli-string length that grows linearly with $N_{\mathrm{MO}}$, fitted to $N_{\mathrm{MO}}=10$ and $18$ (starred in \SuppTable~\ref{tab:ansatz}).
Two points determine the two coefficients exactly, so the fit has no validation point and these counts are order-of-magnitude estimates.
The cut counts are the numbers of two-qubit gates that cross the middle of the qubit register in circuits with the same construction, taken from \citet{jones_analyzing_2025}, that is, of a naive cut into two halves that need not separate the spin sectors.
Due to computational constraints, no cut count is available for UCCSD beyond $N_{\mathrm{MO}}=18$.

\subsection{Software}
Reference calculations used \textsc{PySCF} 2.10.0~\cite{sun_pyscf_2018,sun2020recent} and \textsc{block2}~\cite{zhai_block2_2023}.
Circuits used \textsc{ffsim} 0.0.60~\cite{sung2026ffsim} and \textsc{Qiskit} 2.2.1~\cite{qiskit2024} with Qiskit Runtime 0.42.0, and the circuit cutting used \textsc{qiskit-addon-cutting} 0.10.0~\cite{qiskit-addon-cutting} with automated cut finding~\cite{shehzad_automated_2024}.
Post-processing used \textsc{qiskit-addon-sqd} 0.12.0~\cite{qiskit-addon-sqd}, \textsc{qiskit-addon-dice-solver} 0.3.0~\cite{qiskit-addon-dice-solver} and \textsc{Fulqrum} 0.5.0~\cite{nation2026generalized}.
The gate counts of the alternative ans\"{a}tze used Tequila~\cite{kottmann2021tequila}.
The basis sets are STO-3G~\cite{hehre_self-consistent_1969}, cc-pVDZ, cc-pVTZ and cc-pVQZ~\cite{dunning1989a,prascher2011a}.
Diatomic geometries were generated from Cordero covalent radii~\cite{cordero2008covalent} and optimized at the unrestricted B3LYP/6-31G* level~\cite{becke1993density,lee1988development,stephens1994abinitio} with Psi4~\cite{smith2020psi4}.
The hydrogen chains use evenly spaced atoms at 0.74\,\AA.
The undecacene and dodecacene geometries are from \citet{fosso-tande_large-scale_2016}, and the icosacene and henicosacene geometries were optimized with B3LYP/6-31G* in PySCF with the geomeTRIC optimizer~\cite{wang2016geometry}.

\section{Results and Discussion}\label{section:results}

\subsection{Benchmark calculations}
We assess dLUCJ within the DQCSC framework on three sets of molecules that range from 4 to 172 qubits.
The first set, 35 neutral diatomic molecules, tests the method across diverse spin states, basis sets, and ansatz repetitions in active spaces small enough to be solved exactly.
The second set, linear hydrogen chains H$_{2n}$ with $n=1,5,9,13,17,21,25$, probes how the method scales with active-space size.
The third set, the polyacenes (undecacene, dodecacene, icosacene and henicosacene), provides chemically realistic systems with doubly occupied orbitals outside the active space, two of which are too large to run as monolithic circuits on a 156-qubit processor.
Throughout, we compare dLUCJ primarily with monolithic LUCJ, which serves as the direct quantum reference, and with the Hartree--Fock (HF) energy. Additionally, we compare with three classical reference methods (\MethodsRef): 1) heat-bath configuration interaction (HCI)~\cite{holmes_heat-bath_2016}, a selected configuration interaction method that, like SQD, diagonalizes the Hamiltonian in a subspace of determinants but selects them classically, 2) DMRG, and 3) complete active space configuration interaction (CASCI) for molecules where exact diagonalization within the active space is tractable.
Our HCI calculations use no extrapolation or perturbative correction, so they remain variational, and for each system we take the lowest HCI energy over the selection thresholds that completed.

Starting with the diatomic dataset, we selected all unique homonuclear and heteronuclear diatomics composed of H, Li, Be, B, C, N, O, and F, excluding H$_2$, which belongs to the hydrogen-chain dataset, for a total of \ndiaMolecules\ molecules spanning singlet ($2S+1=1$), doublet ($2S+1=2$), and triplet ($2S+1=3$) spin multiplicities.
For each molecule, we use four basis sets, STO-3G~\cite{hehre_self-consistent_1969} and cc-pVDZ, cc-pVTZ, and cc-pVQZ~\cite{dunning1989a,prascher2011a}, with $L=1$ and $L=3$ repetitions of the ansatz to explore the effect of extending the circuit.
Active spaces range from $(2e,5o)$ for LiH, correlating the 1s orbital of H and the 2s2p orbitals of Li, to $(14e,8o)$ for F$_2$, where the 1s cores are frozen, and the 2s2p orbitals are correlated (see \SIname{}).
For each of the \ndiaN\ combinations, we ran LUCJ on \texttt{ibm\_quebec} and dLUCJ on \texttt{ibm\_aachen} with $|\chi|=10^{4}$ evaluations, the dLUCJ shots being scaled through Eq.~\ref{eqn:shot-scaling}, and processed all counts with the same SQD settings and the PySCF solver of \textsc{qiskit-addon-sqd}.

\begin{figure}[H]
\centering
\includegraphics[width=\textwidth]{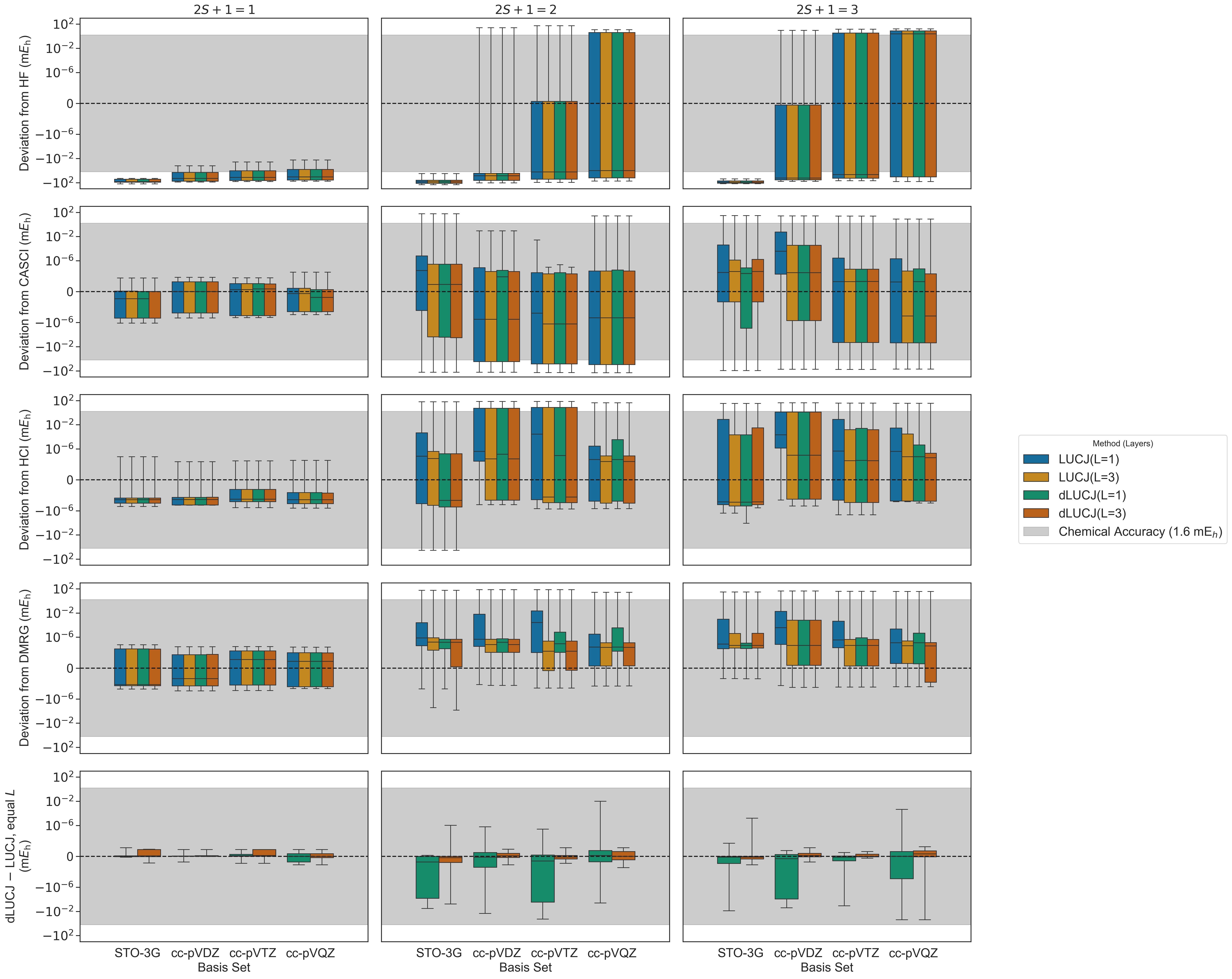}
\caption{\textbf{Diatomic Comparison with Analogous Methods.}
Deviation of LUCJ/dLUCJ ($L=1,3$) relative to four classical references (first to fourth rows): Hartree--Fock (HF), complete active-space configuration interaction (CASCI, exact within the active space), heat-bath configuration interaction (HCI, an approximate selected-CI method), and the density matrix renormalization group (DMRG), for the singlet, doublet, and triplet systems (left to right).
The bottom row instead shows the deviation between LUCJ and dLUCJ directly, at equal $L$, isolating the effect of circuit cutting from agreement with any classical reference.
The gray areas denote chemical accuracy ($\pm1.6\,$m$E_{\mathrm{h}}$) relative to each reference.}
\label{fig:diatomics_parity}
\end{figure}

Because the active spaces for this dataset are classically tractable, we can compute two classical benchmarks from the Hamiltonian of each circuit: the exact ground-state energy of the target spin state and the solver ceiling, which is the best energy the SQD solver can reach when its subspace is the complete FCI space.
LUCJ and dLUCJ reach the solver ceiling to within chemical accuracy (1.6\,m$E_{\mathrm{h}}$) in all cases for both, and to within 1\,\textmu$E_{\mathrm{h}}$ in \ndiaLexact\% and \ndiaDexact\% of the cases, respectively (\Fig~\ref{fig:diatomics_parity} and \SuppTable~\ref{tab:diatomic_control}).
The mean absolute error (MAE) between the LUCJ and dLUCJ energies is $\maeDiaSto$, $\maeDiaDz$, $\maeDiaTz$ and $\maeDiaQz$\,m$E_{\mathrm{h}}$ for the STO-3G, cc-pVDZ, cc-pVTZ and cc-pVQZ basis sets, respectively.
Separated by depth, it is $\maeDiaStoLone$, $\maeDiaDzLone$, $\maeDiaTzLone$ and $\maeDiaQzLone$\,m$E_{\mathrm{h}}$ for $L=1$, and $\maeDiaStoLthree$\,m$E_{\mathrm{h}}$ for STO-3G, below $10^{-10}$\,m$E_{\mathrm{h}}$ for cc-pVDZ and cc-pVTZ and $\maeDiaQzLthree$\,m$E_{\mathrm{h}}$ for cc-pVQZ at $L=3$ (\SuppFig~\ref{fig:diatomics_parity_si}).
The largest difference in any of the \ndiaN\ pairs is \ndiaMaxDiff\,m$E_{\mathrm{h}}$.
Therefore, distributing the ansatz with QPD introduces no measurable error relative to the monolithic ansatz for any of the spin states, basis sets, or ansatz depths we explored.

However, a control experiment shows that this agreement alone says little about the quality of the samples.
When we replace the hardware bitstrings with as many uniformly random $2N_{\mathrm{MO}}$-bit strings as the LUCJ run has unique strings and run the identical SQD calculation, the result also reaches the solver ceiling to within chemical accuracy in all but one of the \ndiaN\ cases.
Moreover, the subspace built from the random bitstrings spans at least 99.9\% of the FCI space in all but one case, compared with \ndiaLfull\% for LUCJ and \ndiaDfull\% for dLUCJ (\SuppTable~\ref{tab:diatomic_control}).
For active spaces this small, configuration recovery and subsampling turn any set of samples into nearly the full FCI space, so the diatomic benchmark verifies that the DQCSC pipeline works but cannot distinguish a good sampler from noise, consistent with the insensitivity of SQD energies to LUCJ circuit initialization reported for small active spaces~\cite{jones2026analyzinginitializationstrategieslocal}.

Another interesting trend that the diatomics reveal is how the classical solver behaves for open-shell systems.
The solver ceiling equals the exact energy in \ndiaCeilExact\% of the cases, including all singlets.
In \ndiaOpenMiss\ of the \ndiaOpenN\ open-shell cases, however, the solver converges to a higher-lying state of the target spin and misses the exact energy by \ndiaMissLo--\ndiaMissHi\,m$E_{\mathrm{h}}$, regardless of the sampler (\SuppFig~\ref{fig:diatomic_solvers}).
Conversely, solvers that do not enforce spin symmetry can return the lowest state with the given $M_{S}$, which may have a different total spin: for B$_2$ in the STO-3G basis, the \textsc{Dice} solver~\cite{holmes_heat-bath_2016,sharma_semistochastic_2017} converges to a quintet ($\langle S^{2}\rangle=\BBquintetSsq$, $\BBquintetE$\,$E_{\mathrm{h}}$) that lies below the lowest triplet ($\BBtripletE$\,$E_{\mathrm{h}}$; \SuppFig~\ref{fig:diatomic_solvers}).
Therefore, open-shell SQD energies that fall below a spin-adapted reference reflect convergence to a different spin state rather than an error of either ansatz.

Next, we examined how the method behaves as the active space grows linearly, using the hydrogen chains H$_{2n}$ with a spacing of 0.74\,\AA, whose $(2ne,2no)$ active spaces correlate the 1s orbitals of every H atom, in the STO-3G, cc-pVDZ and cc-pVTZ basis sets.
H$_{50}$ corresponds to a $(50e,50o)$ active space, or 100 qubits.
We report the fraction of the correlation energy recovered relative to the best classical energy (\MethodsRef).
For the chains, this is CASCI for H$_{2}$ and H$_{10}$, HCI for H$_{18}$ in STO-3G and for H$_{26}$ in STO-3G and cc-pVTZ, where HCI at the tightest threshold lies up to \hciBelowDmrgHzsixMax\,m$E_{\mathrm{h}}$ below DMRG, and DMRG otherwise.

\begin{figure}[H]
\centering
\includegraphics[width=0.92\textwidth]{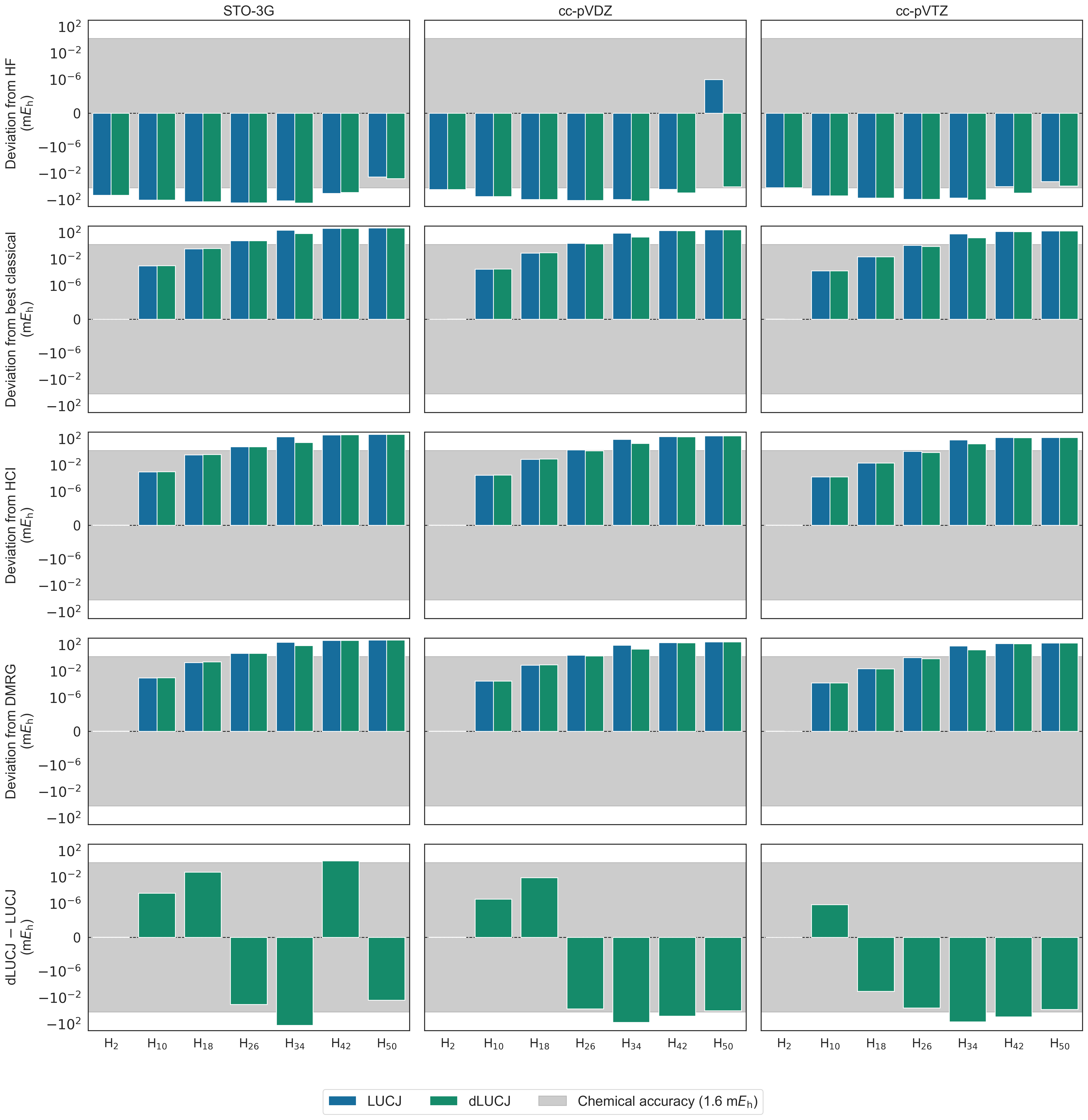}
\caption{\textbf{Hydrogen Chain Comparison with Analogous Methods.}
Deviation of LUCJ and dLUCJ ($L=1$, $8\times10^{4}$ evaluations) from Hartree--Fock (HF, first row) and from the three classical references (second to fourth rows): the best classical energy (the lowest of CASCI, HCI and DMRG), HCI (the lowest energy over the selection thresholds) and DMRG, for the STO-3G, cc-pVDZ and cc-pVTZ basis sets (left to right).
The bottom row instead shows the deviation between dLUCJ and LUCJ directly, isolating the effect of circuit cutting from agreement with any classical reference.
Every SQD energy lies above HCI, and up to H$_{26}$ the deviations from HCI and from DMRG differ by at most 1.1\,m$E_{\mathrm{h}}$ (\MethodsRef).
LUCJ for H$_{50}$ in cc-pVDZ with $8\times10^{4}$ evaluations lies $9.5\times10^{-7}$\,m$E_{\mathrm{h}}$ above HF, which is numerical noise, so this SQD energy equals the HF energy to within the convergence of the eigensolver.
Deviations below $10^{-10}$\,m$E_{\mathrm{h}}$ (H$_{2}$) are not visible on this scale.
The gray areas denote chemical accuracy ($\pm1.6$\,m$E_{\mathrm{h}}$) relative to each reference.
The parity plot of dLUCJ against LUCJ is \SuppFig~\ref{fig:chains_parity_si}, and the energies and the deviations from each reference are in \SuppTables~\ref{tab:chain_energies} and~\ref{tab:chain_refgaps}.}
\label{fig:chains_parity}
\end{figure}

With $8\times10^{4}$ evaluations, LUCJ recovers \fracSmallMinL--100\% of the correlation energy up to H$_{18}$ (up to \dRefSmallLucjMax\,m$E_{\mathrm{h}}$ above the best classical energy and up to \dDmrgSmallLucjMax\,m$E_{\mathrm{h}}$ above DMRG), \Hzsixblo--\Hzsixbhi\% at H$_{26}$, \Hthreefourblo--\Hthreefourbhi\% at H$_{34}$ and \Hfourtwoblo--\Hfourtwobhi\% at H$_{42}$, but nothing at H$_{50}$ (\Fig~\ref{fig:chains_parity} and \SuppTable~\ref{tab:chain_energies}).
At H$_{42}$ and H$_{50}$, the LUCJ files contain $8\times10^{4}$ unique bitstrings, one per shot, as expected for noise-dominated samples.
dLUCJ on \texttt{ibm\_pittsburgh} with $8\times10^{4}$ evaluations recovers \fracSmallMinD--100\% of the correlation energy up to H$_{18}$ and \Hzsixdlo--\Hzsixdhi\% at H$_{26}$, matching LUCJ with the same budget.
At H$_{26}$, chemical accuracy is reached only in cc-pVTZ, where LUCJ lies \dRefHzsixTzL\ and dLUCJ \dRefHzsixTzD\,m$E_{\mathrm{h}}$ above the best classical energy (HCI) and \dDmrgHzsixTzL\ and \dDmrgHzsixTzD\,m$E_{\mathrm{h}}$ above DMRG.
In STO-3G and cc-pVDZ, by contrast, LUCJ lies \dRefHzsixStoL\ and \dRefHzsixDzL\,m$E_{\mathrm{h}}$ and dLUCJ \dRefHzsixStoD\ and \dRefHzsixDzD\,m$E_{\mathrm{h}}$ above the best classical energy (\SuppTables~\ref{tab:chain_energies} and~\ref{tab:chain_refgaps}).
At H$_{34}$, however, dLUCJ on \texttt{ibm\_pittsburgh} recovers \Hthreefourdlo--\Hthreefourdhi\% of the correlation energy, against \Hthreefourblo--\Hthreefourbhi\% for LUCJ on \texttt{ibm\_quebec}.
These and all other H$_{34}$ ranges quoted in this paper take the best value over $n_{\mathrm{b}}$ in each basis set, and over all $n_{\mathrm{b}}$ the two methods span \HthreefourAllNbDlo--\HthreefourAllNbDhi\% and \HthreefourAllNbLlo--\HthreefourAllNbLhi\%, respectively (\SuppTable~\ref{tab:h34_samedevice}).
Repeating the post-processing of a run set changed single LUCJ values by up to \repMaxPp\ percentage points (\MethodsRef), which is smaller than the gap between the two methods but of the same order as the differences between basis sets and $n_{\mathrm{b}}$.
The dLUCJ advantage is consistent with the larger fraction of strings with occupation numbers close to the HF reference retained by the distributed circuits (see below), whereas at H$_{42}$ it recovers at most \Hfourtwodhi\%.
To test whether this difference comes from the device, we reran the H$_{34}$ LUCJ circuits with $8\times10^{4}$ evaluations on \texttt{ibm\_pittsburgh}, the processor of the dLUCJ runs.
These reruns recover \HthreefourPblo--\HthreefourPbhi\% of the correlation energy (\HthreefourPalllo--\HthreefourPallhi\% over all $n_{\mathrm{b}}$), which is within \HthreefourPQDzMax\ percentage points of the \texttt{ibm\_quebec} runs in cc-pVDZ and \HthreefourPQlo--\HthreefourPQhi\ points above them in STO-3G and cc-pVTZ, but still \HthreefourDPlo--\HthreefourDPhi\ points below dLUCJ at the same $n_{\mathrm{b}}$ (\SuppTable~\ref{tab:h34_samedevice}).
The \texttt{ibm\_quebec} values are also not monotonic in $n_{\mathrm{b}}$ (\HthreefourQuebecTzten, \HthreefourQuebecTzfifteen\ and \HthreefourQuebecTztwenty\% for cc-pVTZ at $n_{\mathrm{b}}=10$, 15 and 20).
The rerun therefore reproduces the qualitative LUCJ result on the dLUCJ device, but not the individual \texttt{ibm\_quebec} values, and the advantage of the distributed circuits at H$_{34}$ with $8\times10^{4}$ evaluations is not a device effect, although the order reverses with $10^{6}$ evaluations (see below).
At H$_{50}$, both methods effectively return the HF energy (at most \Hfiftybhi\% of the correlation energy for LUCJ and \Hfiftydhi\% for dLUCJ), because the sampled configurations of both have converged to uniform noise: none lies within a double excitation of the HF determinant (see below).

Following the hydrogen chains, the last systems we explore are the polyacenes undecacene, dodecacene, icosacene and henicosacene.
These offer active spaces that scale similarly to those of the hydrogen chains, but in realistic chemical systems that include inactive orbitals not correlated in the LUCJ and dLUCJ calculations.
We use the active spaces of \citet{fosso-tande_large-scale_2016}, in which $n_{\mathrm{r}}$ fused six-membered rings correspond to $4n_{\mathrm{r}}+2$ $\pi$ electrons in $4n_{\mathrm{r}}+2$ orbitals, that is, $2n_{\mathrm{r}}+1$ $\pi$-bonding and $2n_{\mathrm{r}}+1$ $\pi^{*}$-antibonding orbitals, giving $(46e,46o)$ for undecacene, $(50e,50o)$ for dodecacene, $(82e,82o)$ for icosacene and $(86e,86o)$ for henicosacene.
Owing to their size, we limit these calculations to the STO-3G basis set.
All four need more qubits (92--172) than H$_{42}$ (84 qubits), beyond which the chains recover little or no correlation energy, so we include them to test whether that limit carries over to realistic $\pi$ systems, without expecting them to recover much correlation energy.
HCI lies \hciAboveDmrgUndec, \hciAboveDmrgDodec\ and \hciAboveDmrgHenic\,m$E_{\mathrm{h}}$ above DMRG for undecacene, dodecacene and henicosacene but \hciBelowDmrgIcos\,m$E_{\mathrm{h}}$ below it for icosacene, so icosacene is the only polyacene for which HCI is the best classical energy.
The polyacenes recover little or no correlation energy (\SuppTable~\ref{tab:chain_energies}): with $8\times10^{4}$ evaluations, dLUCJ recovers \undecd\% for undecacene and \dodecd\% for dodecacene (LUCJ \undecb\% and \dodecb\%), and none for icosacene and henicosacene, which need 164 and 172 qubits as monolithic circuits and could be executed on 156-qubit hardware only as distributed spin-sector circuits.
Random bitstrings with the correct electron numbers, processed identically, return the HF energy for both undecacene and dodecacene (\SuppTable~\ref{tab:random_chains}).
The polyacene runs that return the HF energy (LUCJ for dodecacene, dLUCJ for icosacene and henicosacene) have sampled configurations that have converged to uniform noise: none contains a string within a double excitation of the HF determinant, and for icosacene and henicosacene the closest valid sampled determinant lies 31 and 32 excitations ($\alpha$ plus $\beta$), respectively, from the HF determinant with $8\times10^{4}$ evaluations ($\ell_{\min}$ in \SuppTable~\ref{tab:diag}).
The same holds for LUCJ undecacene and dLUCJ dodecacene, whose closest determinants lie 16 and 15 excitations away, respectively.
The dLUCJ undecacene samples come closest, at 12 excitations.

To check whether a larger shot budget recovers more correlation energy, we reran LUCJ and dLUCJ for H$_{34}$, H$_{42}$, H$_{50}$ and the four polyacenes with $10^{6}$ evaluations, 12.5 times the budget above (devices in \MethodsRef).
LUCJ improves at H$_{34}$ in STO-3G from \HthreefourStoLbase\% (\HthreefourPSto\% in the rerun on \texttt{ibm\_pittsburgh}) to \HthreefourStoLmil\% of the correlation energy and at H$_{42}$ from \Hfourtwoblo--\Hfourtwobhi\% to \Hfourtwomblo--\Hfourtwombhi\%, whereas dLUCJ, now on \texttt{ibm\_aachen}, recovers \HthreefourStoDmil\% against \HthreefourStoDbase\% at H$_{34}$ and \Hfourtwomdlo--\Hfourtwomdhi\% against \Hfourtwodlo--\Hfourtwodhi\% at H$_{42}$.
At H$_{50}$, neither method moves off HF (at most \Hfiftymbhi\% and \Hfiftymdhi\%; \SuppTable~\ref{tab:chain_energies}).
Both methods also changed device between the two budgets (LUCJ from \texttt{ibm\_quebec} to \texttt{ibm\_pittsburgh}, dLUCJ from \texttt{ibm\_pittsburgh} to \texttt{ibm\_aachen}, which had the higher two-qubit error; \SuppTable~\ref{tab:qpu_calibration}), so from H$_{34}$ to H$_{50}$ even the comparison of shot budgets within one method is made across devices, and only the dLUCJ runs for undecacene and dodecacene, which used \texttt{ibm\_pittsburgh} for both budgets, isolate the effect of the shot budget.
For the polyacenes, the recovered fractions stay at the few-percent level or below (undecacene: LUCJ \undecmb\%, dLUCJ \undecmd\%; dodecacene: LUCJ \dodecmb\%, dLUCJ \dodecmd\%), and random bitstrings again recover none of it.
A henicosacene run with $10^{6}$ evaluations and measurement twirling also returned the HF energy for 10, 15, and 20 batches.
In the next section, we distinguish the possible causes of an HF-quality SQD energy.

\subsection{Effect of hardware noise on the samples}
We examine two possible reasons for obtaining only HF-quality results from our SQD runs: 1) an undersampled subspace, which more shots would cure, or 2) samples that carry no information about the ground state. To distinguish these two causes, we first consider which sampled strings SQD needs.
SQD lowers the energy below Hartree--Fock most directly when the sampled strings include low excitations of the HF determinant.
In a closed-shell system, single excitations in both spin sectors seed opposite-spin double excitations.
Such excitations are not strictly required: configuration recovery reassigns the occupations of strings with the wrong electron number and can thereby generate low excitations that are absent from the valid samples.
This is the likely reason SQD still recovers part of the correlation energy of H$_{34}$ even though none of the valid measured samples are single excitations of the HF determinant.
Random bitstrings restricted to the correct electron numbers cannot test this pathway, and they recover at most \randHzsixMax\% of the correlation energy at H$_{26}$ and at most \randHthreefourMax\% at H$_{34}$ (\SuppTable~\ref{tab:random_chains}).
Uniformly random $2N_{\mathrm{MO}}$-bit strings, which, like the hardware samples, mostly carry the wrong electron numbers, recover \uniHthreefourLo--\uniHthreefourHi\% at H$_{34}$ in STO-3G when processed identically with the LUCJ shot count, against \uniHthreefourHwLo--\uniHthreefourHwHi\% from the \texttt{ibm\_quebec} LUCJ hardware samples at the same $n_{\mathrm{b}}=10$, 15 and 20 (\SuppTable~\ref{tab:uniform_chains}).
Most of the \texttt{ibm\_quebec} LUCJ recovery at H$_{34}$ with $8\times10^{4}$ evaluations can therefore be attributed to configuration recovery, whereas the \HthreefourPStolo--\HthreefourPStohi\% of the STO-3G LUCJ rerun on \texttt{ibm\_pittsburgh}, the \Hthreefourdlo--\Hthreefourdhi\% recovered by dLUCJ and the \Hthreefourmblo--\Hthreefourmbhi\% recovered by LUCJ with $10^{6}$ evaluations lie well above this baseline.
This agrees with \citet{vaquerosabater2026noise}, who found for N$_{2}$ that configuration recovery started from randomly generated configurations alone can build accurate configuration-interaction spaces.
To determine whether the HF-quality energies stem from undersampling or from noise, we analyzed the raw counts of the runs with $8\times10^{4}$ and $10^{6}$ evaluations (\SuppTable~\ref{tab:diag}).
At H$_{42}$ and beyond, the LUCJ samples are indistinguishable from uniformly random bitstrings: the fraction of shots with the correct electron number in both spin sectors equals that of random strings (\nvalidHfourtwoL\% against \nvalidRHfourtwo\% at H$_{42}$), and with $8\times10^{4}$ evaluations the mean excitation level equals that of random strings (\mexcHfourtwoL\ against \mexcHfourtwoR\ at H$_{42}$).
With $10^{6}$ evaluations, however, the LUCJ samples retain a small but significant shift toward the HF determinant (mean excitation levels of \mexcHfourtwoLmil\ against \mexcHfourtwoR\ at H$_{42}$ and \mexcHthreefourLmil\ against \mexcHthreefourR\ at H$_{34}$, more than \mexcShiftSE\ standard errors), a residual signal that singles and same-spin doubles do not show and that may contribute to the LUCJ gain at H$_{42}$ discussed below.
The dLUCJ samples retain a slight excess of valid strings (\nvalidHfourtwoD\%), but neither method samples any single excitation or same-spin double excitation of the HF determinant (\nsingHfourtwoL\ and \nsingHfourtwoD\ of \nsingNHfourtwo\ single excitations and \ndblHfourtwoL\ and \ndblHfourtwoD\ of \ndblNHfourtwo\ same-spin double excitations for LUCJ and dLUCJ at H$_{42}$), and this remains true with $10^{6}$ evaluations for H$_{42}$, H$_{50}$ and all four polyacenes, in every basis set analyzed (\SuppTable~\ref{tab:diag}).
At H$_{26}$, in contrast, dLUCJ contains \nsingHzsixD\ of \nsingNHzsix\ single excitations (\nsingPctHzsixD\%), and LUCJ \nsingHzsixL\ (\nsingPctHzsixL\%).
 Because SQD builds its subspace from these strings, the shortfall at large sizes comes from hardware noise removing the strings with occupation numbers close to the HF reference from the samples.
This loss follows the growth of the circuits: the two-qubit gate count of both ans\"{a}tze grows as $N_{\mathrm{MO}}^{2}$ (Table~\ref{tab:scaling}), and the single excitations of the HF determinant disappear from the samples between H$_{34}$, where the dLUCJ samples still contain \nsingHthreefourD\ of the \nsingNHthreefour\ at $8\times10^{4}$ evaluations (LUCJ: none), and H$_{42}$ and H$_{50}$, where neither method samples a single one in any basis set, even with $10^{6}$ evaluations (\SuppTable~\ref{tab:diag}).
These circuits ran at present-day error rates (\SuppTable~\ref{tab:qpu_calibration}).
In the backend calibration in effect when each job ran, the median controlled-Z (CZ) error over the couplers used by the circuit was \etwoqBaselo--\etwoqBasehi$\times10^{-3}$ for the runs with $8\times10^{4}$ evaluations on \texttt{ibm\_pittsburgh}, \etwoqQuebeclo--\etwoqQuebechi$\times10^{-3}$ for the LUCJ runs with $8\times10^{4}$ evaluations on \texttt{ibm\_quebec}, and \etwoqMillo--\etwoqMilhi$\times10^{-3}$ for those with $10^{6}$ evaluations (\texttt{ibm\_pittsburgh} and \texttt{ibm\_aachen}).
Over the same runs, the median readout error was \eroLo--\eroHi$\times10^{-3}$ and the median single-qubit ($\sqrt{X}$) error at most \eoneqHi$\times10^{-4}$.
The estimated success probability (ESP) of a circuit, the product of $1-\epsilon_{i}$ over its gates and measurements~\cite{nishio_extracting_2020,mckay_benchmarking_2023}, evaluated with the median error rates of the run, is \espHthreefourL\ for the monolithic LUCJ circuit and \espHthreefourD\ for one dLUCJ half-circuit at H$_{34}$ with $10^{6}$ evaluations, and \espHfourtwoL\ and \espHfourtwoD\ at H$_{42}$ (\SuppTable~\ref{tab:qpu_calibration}).
This estimate is approximate because it neglects crosstalk and idle errors~\cite{nishio_extracting_2020}.
At these rates, the circuits of these runs are deep: at H$_{34}$ a dLUCJ half-circuit contains \nczHthreefourD\ CZ gates at a two-qubit depth of \dczHthreefourD\ and the monolithic LUCJ circuit \nczHthreefourL\ at a depth of \dczHthreefourL.
At H$_{42}$, where the single excitations have vanished from the samples, these are \nczHfourtwoD\ (depth \dczHfourtwoD) and \nczHfourtwoL\ (depth \dczHfourtwoL).
The two shot budgets were therefore not run at equal noise.
For dLUCJ, the two-qubit error was higher during the $10^{6}$-evaluation campaign on \texttt{ibm\_aachen} than during the $8\times10^{4}$-evaluation baseline on \texttt{ibm\_pittsburgh}, whereas the LUCJ runs with $10^{6}$ evaluations on \texttt{ibm\_pittsburgh} (\etwoqMilLlo--\etwoqMilLhi$\times10^{-3}$) ran at a two-qubit error similar to or slightly below that of the LUCJ runs with $8\times10^{4}$ evaluations on \texttt{ibm\_quebec}.
The same picture accounts for the larger shot budget: if noise rather than the subspace size limits SQD recovery, more evaluations should help only where the samples still contain strings with occupation numbers close to the HF reference, and H$_{50}$ and the polyacenes indeed stay at or near the HF energy with $10^{6}$ evaluations.
In contrast, the LUCJ gain at H$_{42}$, which comes without any sampled single excitation, also depends on the classical post-processing (Section~\ref{section:postprocessing_budget}).

With $8\times10^{4}$ evaluations, the dLUCJ samples on \texttt{ibm\_pittsburgh} retain more signal than the monolithic ones on \texttt{ibm\_quebec}, and the LUCJ reruns on \texttt{ibm\_pittsburgh} show that this holds on the same device at H$_{34}$.
The singles content does not, however, predict the energy across shot budgets.
With $10^{6}$ evaluations, the H$_{34}$ dLUCJ samples contain \nsingHthreefourDmil\ single and \ndblHthreefourDmil\ same-spin double excitations, compared with \nsingHthreefourLmil\ and \ndblHthreefourLmil\ for LUCJ (\SuppTable~\ref{tab:diag}), yet LUCJ recovers \HthreefourStoLmil\% versus \HthreefourStoDmil\% for dLUCJ in STO-3G.
Each dLUCJ circuit is run $\kappa^{2}$ times more often ($\kappa^{2}=\kappaDiaLo$--\kappaDiaHi\ for the diatomics, \kappaChainLo--\kappaChainHi\ for the hydrogen chains and \kappaAceneLo--\kappaAceneHi\ for the polyacenes; \SuppTables~\ref{tab:diatomic_circuits} and \ref{tab:chain_circuits}), but for the hydrogen chains and polyacenes its spin-sector subcircuits also contain fewer two-qubit gates than the monolithic circuit (\SuppTable~\ref{tab:chain_circuits}).
Where this holds, each subcircuit passes through fewer noisy operations.
The dLUCJ subcircuits are also not necessarily shallower.
Up to H$_{42}$, their two-qubit depth exceeds that of the monolithic LUCJ circuit (\dczHthreefourD\ against \dczHthreefourL\ at H$_{34}$), and only at H$_{50}$ is it lower (\dczHfiftyD\ against \dczHfiftyL; \SuppTable~\ref{tab:qpu_calibration}).
The same holds for the diatomics, where the spin-sector circuits are deeper than the monolithic circuit in \ndiaDeeper\ of \ndiaCircuits\ cases, and in \ndiaMoreGates\ cases also contain more two-qubit gates (\SuppTable~\ref{tab:diatomic_circuits}).
This is not a device effect.
The dLUCJ circuits are decomposed into elementary gates before cutting, so their orbital rotations are not merged with each other and with the HF state preparation as in the monolithic circuits (\SuppSection~\ref{section:circuitsizes}).
The gate counts of the subcircuits therefore overstate what the cut itself requires.

The smaller gate count per subcircuit also does not explain the H$_{34}$ result with $8\times10^{4}$ evaluations.
SQD builds the candidate determinants of each batch as products of the distinct $\alpha$ and $\beta$ half-strings it contains, so a determinant combines half-strings from different shots, and what matters is the quality of the strings of each spin sector rather than the success of a whole shot.
For one dLUCJ half-circuit, the estimated probability that its string is error-free is the ESP of that half-circuit ($\espHalfHthreefourP$ at H$_{34}$ in STO-3G on \texttt{ibm\_pittsburgh}, again with the median error rates).
For the monolithic circuit, the gates that can corrupt the $\alpha$ string are those in the backward light cone of the $\alpha$ measurements, which at H$_{34}$ in STO-3G contains \czConeHthreefour\ of the \czTotHthreefourP\ CZ gates of the LUCJ rerun on \texttt{ibm\_pittsburgh}, because routing and the opposite-spin gates couple the two registers.
The resulting per-sector ESP of the LUCJ circuit, $\espSecHthreefourA$ for $\alpha$ and $\espSecHthreefourB$ for $\beta$, is the same as that of the dLUCJ half-circuit (\SuppTable~\ref{tab:qpu_calibration}), so the median error rates do not predict a difference between the two methods.
The medians, however, hide a few poorly performing couplers in the monolithic circuits, which at H$_{34}$ occupy 75--76 physical qubits against 34 for a half-circuit.
With the calibrated error of each individual gate and measurement, the per-sector ESP at H$_{34}$ is $1.0\times10^{-7}$--$1.3\times10^{-5}$ for LUCJ against $1.4\times10^{-3}$--$2.7\times10^{-3}$ for dLUCJ, even without the 72 CZ gates per LUCJ sector on two couplers with a reported error of 1 (\SuppTable~\ref{tab:esp_pergate}).
The sampled strings of the two methods do differ (\SuppTable~\ref{tab:sector_diag}).
On the same device, the valid $\alpha$ and $\beta$ strings of dLUCJ lie closer to the HF determinant than those of LUCJ in every basis set (mean excitation levels of \secExcDlo--\secExcDhi\ against \secExcLlo--\secExcLhi, with \secExcR\ for random strings), and slightly more of them carry the correct electron number (\secValidDlo--\secValidDhi\% against \secValidLlo--\secValidLhi\%).
The difference between dLUCJ and LUCJ at H$_{34}$ therefore lies in the half-string distributions that each circuit produces, and the poorly performing couplers of the monolithic circuits, which the half-circuits do not use, are a plausible cause.
We have not isolated their effect, and the ESP does not order the two methods at every size, because the LUCJ strings lie closer to the HF determinant at H$_{10}$ and in the $\beta$ sector of H$_{18}$, although the gate-by-gate ESP is higher for dLUCJ (\SuppTables~\ref{tab:sector_diag} and~\ref{tab:esp_pergate}).

\subsection{Agreement between dLUCJ and LUCJ}\label{section:where_distribution_helps}
The distributed circuits reproduce the monolithic ones only where the samples carry signal.
On the \ndiaMolecules\ diatomics, no LUCJ and dLUCJ energy pair differs by more than \ndiaMaxDiff\,m$E_{\mathrm{h}}$, a pipeline check that random bitstrings also pass, both methods recover \fracSmallMin--100\% of the correlation energy of the hydrogen chains up to H$_{18}$, where on the same device they differ by up to \dSmallSameDevMax\,m$E_{\mathrm{h}}$, and at H$_{26}$ dLUCJ recovers \Hzsixdlo--\Hzsixdhi\% against \Hzsixblo--\Hzsixbhi\% for LUCJ with the same budget.
Beyond H$_{42}$, no system recovers more than \fracBeyondHfourtwoMax\% of the correlation energy with the circuits used here, including the two polyacenes that exceed one device, and a 12.5-fold larger shot budget does not change this at H$_{50}$.
For undecacene and dodecacene, whose samples contain no strings with occupation numbers close to the HF reference in either method, the recovered fractions stay at or below \fracUndecDodecMax\%, and for both the order of LUCJ and dLUCJ reverses between the two shot budgets, with dLUCJ ahead at $8\times10^{4}$ evaluations and LUCJ ahead at $10^{6}$ (\SuppTable~\ref{tab:chain_energies}), so these systems neither establish nor exclude a benefit from the smaller subcircuits.
At H$_{34}$, the distributed circuits outperform the monolithic ones on the same device with $8\times10^{4}$ evaluations, but the runs with $10^{6}$ evaluations pair different processors and reverse the order, so the data do not establish a general advantage of dLUCJ over LUCJ at these sizes.
At these sizes, it is the noise accumulated in the circuit that limits the accuracy, and the per-sector success probabilities estimated from the median error rates are similar for both methods, so the main benefit of distribution today is that circuits larger than one processor can be executed at all.
A half-circuit also needs fewer qubits than the monolithic circuit, which makes it easier to avoid poorly performing couplers.

\subsection{Dependence on the post-processing budget}\label{section:postprocessing_budget}
The LUCJ improvement at H$_{42}$ with $10^{6}$ evaluations also depends on the classical post-processing.
For STO-3G, the lowest batch energy falls from \HfourtwoKsweepten\ to \HfourtwoKsweepfifteen, \HfourtwoKsweeptwenty, \HfourtwoKsweeptwentyfive\ and \HfourtwoKsweepthirty\,m$E_{\mathrm{h}}$ above DMRG at $n_{\mathrm{b}}=10$, 15, 20, 25 and 30 batches, while the number of determinants RAMPS selects for diagonalization in the best batch grows from $\HfourtwoDimLo$ to $\HfourtwoDimHi$.
Moreover, the energy was still decreasing by \HfourtwoLastStepLo--\HfourtwoLastStepHi\,m$E_{\mathrm{h}}$ per iteration after 10 iterations.
Within each run, this trend is not an artifact of reporting the minimum over more batches, because the mean over the batches lies at most \nbatchgapmax\,m$E_{\mathrm{h}}$ above the minimum, much less than the \HfourtwoKsweepGain\,m$E_{\mathrm{h}}$ gained between $n_{\mathrm{b}}=10$ and $n_{\mathrm{b}}=30$.
Across runs, however, larger $n_{\mathrm{b}}$ processes more samples and more determinants, and the runs are not seeded (\MethodsRef), so we compare with a matched control: uniformly random $2N_{\mathrm{MO}}$-bit strings, processed identically with the same shot count, recover only \uniHfourtwoten\%, \uniHfourtwofifteen\% and \uniHfourtwotwenty\% of the correlation energy at $n_{\mathrm{b}}=10$, 15 and 20, against \uniHfourtwoHwten\%, \uniHfourtwoHwfifteen\% and \uniHfourtwoHwtwenty\% from the hardware samples (\SuppTable~\ref{tab:uniform_chains}).
The hardware samples, however, also lead RAMPS to diagonalize \uniDimRatioLo--\uniDimRatioHi\ times more determinants than the uniform strings, so this control shows that the samples contribute to the gain but does not separate their content from the effect of the larger diagonalized subspace.
For dLUCJ on \texttt{ibm\_aachen}, by contrast, RAMPS selects at most \HfourtwoDimDmax\ determinants and the energy changes by at most \HfourtwoDspread\,m$E_{\mathrm{h}}$ with $n_{\mathrm{b}}$.
Because none of these runs approaches chemical accuracy, we read the $n_{\mathrm{b}}$ dependence as evidence that larger post-processing budgets continue to help where the samples still contain useful information, although reaching chemical accuracy at these sizes would require substantially more classical compute or a different configuration-recovery strategy.

Robledo-Moreno \textit{et al.}~\cite{robledo-moreno_chemistry_2025} reached their largest results with subspace dimensions up to about $10^{8}$, warm-starting configuration recovery for the largest subspaces from the occupations of smaller ones.
Our nominal subspace dimension, $d^{2}=4\times10^{8}$, is comparable, but the number of determinants actually diagonalized is set by RAMPS and by the signal in the samples and is orders of magnitude smaller from H$_{42}$ on (\MethodsRef).
A warm start from occupations would not help here, because the occupations of our large-system runs are those of HF.

\subsection{Scaling against other approaches}
Table~\ref{tab:scaling} compares the quantum resources that dLUCJ needs with those of other quantum approaches to the electronic structure problem.
All of them scale polynomially with system size, so they differ mainly in what limits them in practice.
Phase estimation reaches a chosen precision but requires error-corrected hardware, and for the FeMoCo active space, qubitized phase estimation needs 2,142 logical qubits and $5.3\times10^{9}$ Toffoli gates with tensor hypercontraction~\cite{lee2021even}, or 3,725 logical qubits and $1.0\times10^{10}$ Toffoli gates with double factorization~\cite{vonburg2021quantum}.
Variational algorithms run on current hardware but are limited by the number of measurements, because estimating one energy to precision $\delta$ takes $C/\delta^{2}$ measurements, where the prefactor $C$ depends on the Hamiltonian, the state and the measurement strategy and grows polynomially with the number of qubits.
Even for methane, one of the smallest molecules studied by \citet{gonthier2022measurements}, a single energy evaluation on 104 qubits needs $3.2\times10^{9}$ measurements, or an estimated 1.9 days, and a variational optimization repeats such evaluations many times.
SQD needs neither error correction nor a variational loop, and one dLUCJ run of H$_{34}$ with $8\times10^{4}$ evaluations used \numqpuhthirtyfour\,s of QPU time, with most of the remaining cost in the classical diagonalization.
Its limit is hardware noise instead, because as the circuits grow, the samples lose the strings with occupation numbers close to the HF reference (\SuppTable~\ref{tab:diag}), and with the shot and post-processing budgets used here, its useful range on current hardware ends between H$_{34}$ and H$_{42}$.
A low quantum cost is therefore an advantage only where SQD still improves on the HF energy.

Other unitary coupled-cluster ans\"{a}tze need far larger circuits at these sizes (\SuppTable~\ref{tab:ansatz}).
Compiling the circuits with Tequila~\cite{kottmann2021tequila} and the Jordan--Wigner (JW) mapping (STO-3G hydrogen chains with all orbitals active, Pauli rotations as controlled-X (CX) ladders, all-to-all connectivity, so that no routing gates are added, and no transpiler gate cancellation; \MethodsRef), a $(50e,50o)$ active space needs $\numuccfiftycx$ two-qubit gates for UCCSD ($\numuccfiftyamps$ amplitudes, an order-of-magnitude estimate extrapolated from $N_{\mathrm{MO}}\le18$), $\numupccgsdfiftycx$ for UpCCGSD, $\numspagsfiftycx$ for SPA+GS and $\numupccdfiftycx$ for UpCCD~\cite{lee2018generalized,kottmann2022optimized,anand_quantum_2022}, against $\numgfifty$ per spin sector for dLUCJ and 9,548 for the monolithic LUCJ circuit, whose orbital rotations are Givens networks with $O(N_{\mathrm{MO}}^{2})$ gates~\cite{motta_bridging_2023,kivlichan2018quantum,jiang2018quantum}.
UpCCD is the exception: it needs fewer gates than dLUCJ, but it is restricted to spin-paired configurations~\cite{stein2014seniority}, and because each of its $n_{o}n_{v}$ pair excitations moves an $\alpha$ and a $\beta$ electron together, any cut between the spin sectors must cut at least one two-qubit gate per pair excitation, that is, at least \upccdPairsFifty\ gates and $9^{\upccdPairsFifty}$ in shots at $N_{\mathrm{MO}}=50$.
Circuit cutting would, in addition, cost $9^{\upccdCutsFifty}$ in shots for UpCCD, $9^{\spagsCutsFifty}$ for SPA+GS and $9^{\upccgsdCutsFifty}$ for UpCCGSD at $N_{\mathrm{MO}}=50$, and already $9^{\uccsdCutsEighteen}$ for UCCSD at $N_{\mathrm{MO}}=18$, from the cut counts of the compiled circuits~\cite{jones_analyzing_2025}.
These counts come from a naive cut down the middle of the qubit register, the same partition as for dLUCJ, which for these ans\"{a}tze need not coincide with the boundary between the spin sectors.
With the interleaved spin-orbital ordering of Tequila at half filling, this cut separates the occupied from the virtual orbitals, so nearly every excitation crosses it (\upccdCutsFiftyc\ of the \upccdGatesFifty\ two-qubit gates of UpCCD at $N_{\mathrm{MO}}=50$).
Therefore, gate packing and a reordering of the qubits before cutting could lower them.

\begin{table}[H]
\centering
\caption{\textbf{Scaling of the quantum resources of the approaches compared in this section.}
Each row gives how the dominant quantum cost of the approach grows with system size.
The phase-estimation and variational rows are from the cited resource estimates, and the SQD rows are from the circuits run in this work, with $g_{\alpha}\approx\numgcoef N_{\mathrm{MO}}^{2}$ a least-squares fit through the origin to the STO-3G H$_{26}$--H$_{50}$ entries of \SuppTable~\ref{tab:chain_circuits} (largest residual \numgfitresid\%), and a fit to all three basis sets gives \gcoefAll\ with a largest residual of \gfitresidAll\%.
Symbols: $N_{\mathrm{MO}}$, number of spatial orbitals; $N_{\mathrm{q}}$, number of qubits; $\lambda$, one-norm of the Hamiltonian; $\delta$, target precision of the energy; $C$, measurement prefactor; $g$, two-qubit gates of the circuit; $g_{\alpha}$, two-qubit gates of one spin-sector subcircuit; $n_{\mathrm{cut}}$, number of cut two-qubit gates; $\kappa^{2}$, sampling overhead of the cuts.}
\label{tab:scaling}
\small
\setlength{\tabcolsep}{4pt}
\begin{tabular}{@{}>{\raggedright\arraybackslash}p{0.27\textwidth}>{\raggedright\arraybackslash}p{0.2\textwidth}>{\raggedright\arraybackslash}p{0.49\textwidth}@{}}
\toprule
Approach & Regime & Scaling \\
\midrule
Phase estimation, qubitized, tensor hypercontraction & fault tolerant & $\tilde{O}(N_{\mathrm{MO}})$ Toffoli gates per step, total $\propto\lambda/\delta$~\cite{lee2021even} \\
VQE, any ansatz & near term & $C/\delta^{2}$ measurements per energy, $C\propto N_{\mathrm{q}}^{b}$ with $b\approx2.3$--$3.6$ ($5$--$6$ with qubit-wise commuting grouping), $10^{2}$--$10^{3}$ iterations~\cite{gonthier2022measurements} \\
VQE with UCCSD, UpCCGSD, SPA+GS, UpCCD & near term & JW gates of one ansatz layer, cutting costs $9^{n_{\mathrm{cut}}}$ in shots \\
SQD with LUCJ (monolithic) & near term, one QPU & $g\propto N_{\mathrm{MO}}^{2}$ on $\geq2N_{\mathrm{MO}}$ qubits \\
SQD with dLUCJ (this work) & near term, two QPUs (here sequential) & $g_{\alpha}\approx\numgcoef N_{\mathrm{MO}}^{2}$ on $N_{\mathrm{MO}}$ qubits per QPU, shot overhead $\kappa^{2}$ with $n_{\mathrm{cut}}=N_{\mathrm{MO}}L$ for $L$ layers \\
\bottomrule
\end{tabular}
\end{table}

The low sampling overhead of dLUCJ is a consequence of the small angles produced by coupled-cluster initialization.
Because $\kappa^{2}$ grows exponentially with the number of cuts and with the angles, more layers, larger angles or more strongly correlated molecules will raise it.
Gate teleportation, which consumes one Bell pair and requires classically communicated corrections per cut gate~\cite{eisert2000optimal,peckham_asynchronous_2024,wu_entanglement-efficient_2023}, avoids this inflation.
In runtime, teleporting the same gates is faster than cutting them only if each attempt to generate a Bell pair succeeds with a probability above $\kappa^{-2/n_{\mathrm{cut}}}$, the break-even of Gupta et al.~\cite{gupta2025gate} generalized from CNOT to controlled-phase cuts, which is \ptelChainLo--\ptelChainHi\ for H$_{26}$--H$_{50}$ (\SuppSection~\ref{section:teleportation}).

\subsection{Comparison with classical methods}\label{section:toward_advantage}
Our results do not yet show a quantum advantage for SQD, since the hardware energies match the classical references only up to H$_{18}$, where the systems are classically tractable, and from H$_{34}$ on every one of our hardware runs with either shot budget lies outside chemical accuracy of both classical references, HCI and DMRG (\SuppTables~\ref{tab:chain_energies} and~\ref{tab:chain_refgaps}).
This agrees with the numerical analysis of Reinholdt \textit{et al.}~\cite{reinholdt2025critical}, who found that QSCI re-samples determinants it has already found and, where it does not, yields less compact expansions than classical selected configuration interaction heuristics.
\citet{kirby2026observation} reported the opposite outcome for sample-based Krylov quantum diagonalization of a synthetic 49-qubit Hamiltonian with a sparse ground state on a Heron r3 processor, where common selected configuration interaction heuristics missed the ground state that the quantum samples recovered, although other classical solvers, including DMRG, also found it.
Our data do suggest, however, that the distribution itself is not what limits the calculation, because the cut costs a sampling overhead of about \kappaHfiftyApprox\ for chains of 50 orbitals, halves the qubits per processor, and runs circuits that no single device can hold, which leaves the noise per two-qubit gate and the classical post-processing, both of which are improving independently of the distribution scheme, as the remaining obstacles on the path toward classically intractable SQD calculations.

\subsection{Limitations and outlook}\label{section:limitations}
Four limitations should be kept in mind, the first being that the two spin-sector circuits were executed sequentially on one processor, so we demonstrate accuracy and scaling rather than wall-clock speed-up (because the QPD subexperiments require no communication between processors, they could be distributed in the same way as the shot-parallel sampling recently demonstrated on three QPUs with a parallel efficiency of about 94\%~\cite{herrmann2026demonstration}, and processors joined by a real-time classical link have already executed cut circuits spanning two QPUs~\cite{carrera_vazquez_combining_2024}).
The second is that each point comes from a single hardware run that was post-processed once, apart from the repeated run sets described in \MethodsRef. The third is that the recovered fractions are relative to variational reference energies, which lie above the exact energies, so they are upper bounds on the fraction of the exact correlation energy.
The fourth is that all hydrogen-chain and polyacene circuits have a single layer ($L=1$), and \citet{belagali2026efficient} showed that the energy of a single-layer UCJ circuit can be computed classically in polynomial time, for hydrogen chains up to 160 qubits, so our experiments test the sampling and the SQD pipeline rather than a state preparation that is hard to simulate classically.

The next steps follow from the analysis, though none of the following options is evaluated in this work.
Shallower circuits and error suppression or mitigation would act directly on the noise that removes the strings with occupation numbers close to the HF reference from the samples.
Samplers that use the processor differently, such as Krylov-based diagonalization~\cite{yoshioka2025krylov} or the selection of single and double excitations of the HF determinant from the occupation statistics of a time-evolved state~\cite{weaving2026selected}, would instead change which circuits must be run.
Three options need no change to the method and were not tested here.
The first is dynamical decoupling and gate twirling, which are compatible with sampling.
The second is choosing the qubit chain of each spin sector from the device calibration, and the third is running the two spin-sector circuits concurrently on one processor, which at H$_{50}$ needs 100 of 156 qubits.
The measurement-twirled henicosacene run does not test any of these: at about $\gHenicApprox$ two-qubit gates per spin sector its circuits are larger than those of H$_{50}$, whose samples already contain no single excitations of the HF determinant, and twirling the measurements addresses readout errors only.
On the classical side, the open-shell diatomics show that the post-processing also limits SQD for open shells, because our \textsc{Fulqrum} driver uses a single list of half-strings for both spins and therefore supports only closed-shell ($N_{\alpha}=N_{\beta}$) subspaces, and none of the solvers works in a spin-adapted basis.
An open-shell \textsc{Fulqrum} driver, and a subspace built from configuration state functions, for example with the graphical unitary group approach~\cite{paldus1974group,shavitt1977graph,dobrautz2019efficient}, would remove the convergence to states of the wrong total spin observed here.
Cutting the chains spatially, in addition to the spin-sector cut used here, is a further route that we did not test.
In a localized orbital basis the hydrogen-chain Hamiltonian is dominated by short-range terms, and \citet{sugisaki2026impact} found that dropping its long-range terms makes the gate count of a Trotter step grow only polylogarithmically with chain length, which suggests that the coupling between spatial fragments, and hence the number of cuts, could stay small as the chains grow.
Teleported LUCJ would remove the shot inflation and the sequential execution once inter-processor links of sufficient fidelity are available~\cite{sundaresan2026meter}, and the measured cut counts and overheads provide the baseline against which it should be judged.

\section{Conclusions}\label{section:conclusions}
We have shown that the LUCJ ansatz can be distributed at the $\alpha$--$\beta$ boundary with a sampling overhead of about \kappaHfiftyApprox\ for hydrogen chains of 50 orbitals, that this halves the qubits per processor and reduces the two-qubit gates per circuit for the hydrogen chains and polyacenes, and that the distributed circuits reproduce the monolithic ones wherever the hardware samples still contain strings close to the HF reference.
A random-bitstring control showed that small active spaces cannot discriminate between samplers, so the informative tests are the larger systems.
There, correlation-energy recovery collapses beyond a few thousand two-qubit gates per circuit, so the accuracy is limited by the noise that accumulates in the circuit.
The smaller gate count of each subcircuit does not lower the estimated error of the strings of each spin sector, because each sector of the monolithic circuit depends on a similar number of gates, and distribution currently helps mainly by running circuits that exceed one processor.
With $8\times10^{4}$ evaluations the distributed circuits outperform the monolithic ones on the same device at H$_{34}$, but with $10^{6}$ evaluations on a different pair of processors the order reverses, so the data do not establish a general advantage of dLUCJ over LUCJ at these sizes.
Classical methods also still reach lower energies from H$_{34}$ on, so a quantum advantage for SQD is not yet demonstrated with our experiments, but the remaining gap is set by the noise per two-qubit gate and by the classical post-processing, both of which are improving independently of the distribution scheme, and teleportation over sufficiently good inter-processor links would remove the shot overhead and the sequential execution.
We therefore recommend comparing sample-based quantum chemistry results against a matched random-sample control at sizes where the classical solver does not saturate.

\section*{Data and Software Availability}
\begingroup\emergencystretch=1.5em %
The hardware counts, circuit metadata, SQD energies, reference energies and the tables underlying every figure are available on Zenodo at \url{https://doi.org/10.5281/zenodo.25500539}.
The molecular geometries and active spaces are in the repository at \url{https://github.com/MSRG/distributed_LUCJ}.

All code used in this work is available at \url{https://github.com/MSRG/distributed_LUCJ}, including the classical reference calculations (\path{classical_data/}) and the scripts and Jupyter notebooks that generate the data figures and tables, whose order of execution is given in \path{experiments/MANUSCRIPT_PIPELINE.md}.
The version of the code used for this work is archived on Zenodo as release v1.0.0 at \url{https://doi.org/10.5281/zenodo.25612162}.
The circuits and cut counts of the alternative ans\"{a}tze follow \citet{jones_analyzing_2025}, whose code is available at \url{https://github.com/MSRG/Distributed_Electronic_Structure}.
\par\endgroup

\begin{suppinfo}
The Supporting Information is available free of charge and contains electronic structure information for all systems, circuit metadata, sampling overheads, the diatomic control and solver ceiling, energies of the hydrogen chains and polyacenes, raw-count diagnostics, the random-bitstring control for the hydrogen chains and polyacenes, the runtime break-even of gate teleportation, device calibration of the hardware runs, and gate counts of alternative ans\"{a}tze (PDF).
\end{suppinfo}

\section*{Author Information}
\subsection*{Corresponding Authors}
Grier M. Jones (grier.jones@utoronto.ca) and Hans-Arno Jacobsen (jacobsen@eecg.toronto.edu).

\subsection*{Author Contributions}
G.M.J.: conceptualization, methodology, software, validation, formal analysis, investigation, data curation, visualization, writing (original draft, review and editing), supervision, project administration.
A.K.R.: conceptualization, methodology, software, validation, formal analysis, investigation, writing (original draft, review and editing).
J.R.M.: conceptualization, methodology, software, validation, formal analysis, investigation, writing (original draft).
I.S.: methodology, software, validation, investigation, writing (original draft, review and editing).
S.J.W.: methodology, software, validation, investigation, writing (original draft, review and editing).
H.-A.J.: conceptualization, methodology, resources, supervision, project administration, funding acquisition, writing (original draft, review and editing).

\subsection*{Notes}
I.S. and S.J.W. are employed by IBM, whose quantum processors were used.

\begin{acknowledgement}
We acknowledge funding from the Government of Canada's New Frontiers in Research Fund (NFRF, grant NFRFE-2022-00226), Mitacs Canada (grant IT46277) and the Canada Research Chairs Program.
J.R.M. thanks the Centre for Quantum Information and Quantum Control (CQIQC) at the University of Toronto for a CQIQC Undergraduate Summer Research Program award (2025).
This research has been funded in part through the Quantum Software Consortium (QSC), under grant \#ALLRP587590-23 from the Natural Sciences and Engineering Research Council of Canada (NSERC) Alliance Consortia Quantum Grants program.
This research was enabled in part by computational support from IBM Quantum~\cite{ibmquantum2025} through the QSC and the \textit{Plateforme d'Innovation Num\'erique et Quantique} (PINQ$^2$), and by classical resources of the Digital Research Alliance of Canada.
We acknowledge the use of IBM Quantum Credits for this work.
The views expressed are those of the authors and do not reflect the official policy or position of IBM or the IBM Quantum team.
Claude (Anthropic), used through Claude Code, assisted with manuscript preparation and data analysis.
The authors reviewed and verified all outputs and take full responsibility for the content of this work.
\end{acknowledgement}

\bibliography{zotero-references}

\end{document}


\setcounter{page}{1}
\renewcommand{\thepage}{S\arabic{page}}

\newpage

\section*{Contents}
\begin{tabular}{|c|l|c|}
\hline
\ref{section:electronicstructuredata} & Electronic Structure Information & \pageref{section:electronicstructuredata} \\ \hline
\ref{section:circuitsizes} & Circuit Metadata & \pageref{section:circuitsizes} \\ \hline
\ref{section:samplingoverhead} & Sampling Overhead & \pageref{section:samplingoverhead} \\ \hline
\ref{section:diatomiccontrol} & Diatomic Control and Solver Ceiling & \pageref{section:diatomiccontrol} \\ \hline
\ref{section:noiselesscheck} & Noiseless Check of the Signed Recombination & \pageref{section:noiselesscheck} \\ \hline
\ref{section:negativeweights} & Weighting of Negative Quasi-Probabilities & \pageref{section:negativeweights} \\ \hline
\ref{section:chainenergies} & Energies of the Hydrogen Chains and Polyacenes & \pageref{section:chainenergies} \\ \hline
\ref{section:rawcounts} & Raw-Count Diagnostics & \pageref{section:rawcounts} \\ \hline
\ref{section:randomchains} & Random-Bitstring Control for the Hydrogen Chains and Polyacenes & \pageref{section:randomchains} \\ \hline
\ref{section:teleportation} & Runtime Break-Even of Gate Teleportation & \pageref{section:teleportation} \\ \hline
\ref{section:qpucalibration} & Device Calibration of the Hardware Runs & \pageref{section:qpucalibration} \\ \hline
\ref{section:ansatzcounts} & Gate Counts of Alternative Ans\"{a}tze & \pageref{section:ansatzcounts} \\ \hline
\end{tabular}

\setcounter{table}{0}
\renewcommand{\tablename}{Table}
\renewcommand{\thetable}{S\arabic{table}}

\setcounter{figure}{0}
\renewcommand{\figurename}{Figure}
\renewcommand{\thefigure}{S\arabic{figure}}

\setcounter{section}{0}
\renewcommand{\thesection}{S\arabic{section}}
\newpage

\clearpage
\section{Electronic Structure Information}\label{section:electronicstructuredata}
\begin{table}[htbp]
  \centering
  \caption{\textbf{Diatomic molecules.}
  Point group used in the calculation (the common abelian subgroup $C_{2v}$ of $C_{\infty v}$ or $D_{\infty h}$), number of unpaired electrons $2S$, total charge, and the numbers of frozen-core orbitals ($N_{\mathrm{frozen}}$), active-space orbitals ($N_{\mathrm{orbitals}}$) and active-space electrons ($N_{\mathrm{electrons}}$).
  The spin state of each molecule is the multiplicity (singlet, doublet, or triplet) with the lowest ROHF/STO-3G energy at the optimized geometry.
  For Be$_2$, BeO, and C$_2$, this is the triplet, although their correlated ground states are singlets, and we keep these triplets as the target states for LUCJ, dLUCJ and every classical reference, so all methods are compared for the same state.
  }
  \label{tab:diatomicdata}
  \begin{tabular}{cccccccc}
    \toprule
    & Molecule & Point group & $2S$ & Charge & $N_{\mathrm{frozen}}$ & $N_{\mathrm{orbitals}}$ & $N_{\mathrm{electrons}}$ \\
    \midrule
    & B$_2$    & $C_{2v}$ & 2 & 0 & 2 & 8  & 6  \\
    & BBe      & $C_{2v}$ & 1 & 0 & 2 & 8  & 5  \\
    & BC       & $C_{2v}$ & 1 & 0 & 2 & 8  & 7  \\
    & Be$_2$   & $C_{2v}$ & 2 & 0 & 2 & 8  & 4  \\
    & BeC      & $C_{2v}$ & 2 & 0 & 2 & 8  & 6  \\
    & BeF      & $C_{2v}$ & 1 & 0 & 2 & 8  & 9  \\
    & BeH      & $C_{2v}$ & 1 & 0 & 1 & 5  & 3  \\
    & BeLi     & $C_{2v}$ & 1 & 0 & 2 & 8  & 3  \\
    & BeN      & $C_{2v}$ & 1 & 0 & 2 & 8  & 7  \\
    & BeO      & $C_{2v}$ & 2 & 0 & 2 & 8  & 8  \\
    & BF       & $C_{2v}$ & 0 & 0 & 2 & 8  & 10 \\
    & BH       & $C_{2v}$ & 0 & 0 & 1 & 5  & 4  \\
    & BLi      & $C_{2v}$ & 2 & 0 & 2 & 8  & 4  \\
    & BN       & $C_{2v}$ & 2 & 0 & 2 & 8  & 8  \\
    & BO       & $C_{2v}$ & 1 & 0 & 2 & 8  & 9  \\
    & C$_2$    & $C_{2v}$ & 2 & 0 & 2 & 8  & 8  \\
    & CF       & $C_{2v}$ & 1 & 0 & 2 & 8  & 11 \\
    & CH       & $C_{2v}$ & 1 & 0 & 1 & 5  & 5  \\
    & CLi      & $C_{2v}$ & 1 & 0 & 2 & 8  & 5  \\
    & CN       & $C_{2v}$ & 1 & 0 & 2 & 8  & 9  \\
    & CO       & $C_{2v}$ & 0 & 0 & 2 & 8  & 10 \\
    & F$_2$    & $C_{2v}$ & 0 & 0 & 2 & 8  & 14 \\
    & FH       & $C_{2v}$ & 0 & 0 & 1 & 5  & 8  \\
    & FLi      & $C_{2v}$ & 0 & 0 & 2 & 8  & 8  \\
    & FN       & $C_{2v}$ & 2 & 0 & 2 & 8  & 12 \\
    & FO       & $C_{2v}$ & 1 & 0 & 2 & 8  & 13 \\
    & LiH      & $C_{2v}$ & 0 & 0 & 1 & 5  & 2  \\
    & Li$_2$   & $C_{2v}$ & 0 & 0 & 2 & 8  & 2  \\
    & LiN      & $C_{2v}$ & 2 & 0 & 2 & 8  & 6  \\
    & LiO      & $C_{2v}$ & 1 & 0 & 2 & 8  & 7  \\
    & N$_2$    & $C_{2v}$ & 0 & 0 & 2 & 8  & 10 \\
    & NH       & $C_{2v}$ & 2 & 0 & 1 & 5  & 6  \\
    & NO       & $C_{2v}$ & 1 & 0 & 2 & 8  & 11 \\
    & O$_2$    & $C_{2v}$ & 2 & 0 & 2 & 8  & 12 \\
    & OH       & $C_{2v}$ & 1 & 0 & 1 & 5  & 7  \\
    \bottomrule
  \end{tabular}
\end{table}

\begin{table}[htbp]
  \centering
  \caption{\textbf{Hydrogen chains.}
  Point group, number of unpaired electrons $2S$, total charge, and the numbers of frozen-core orbitals ($N_{\mathrm{frozen}}$), active-space orbitals ($N_{\mathrm{orbitals}}$) and active-space electrons ($N_{\mathrm{electrons}}$) in the STO-3G basis, with all orbitals active.
  }
  \label{tab:h2ndata}
  \begin{tabular}{cccccccc}
    \toprule
    & Molecule & Point group & $2S$ & Charge & $N_{\mathrm{frozen}}$ & $N_{\mathrm{orbitals}}$ & $N_{\mathrm{electrons}}$ \\
    \midrule
    & H$_2$    & $D_{\infty h}$ & 0 & 0 & 0 & 2  & 2  \\
    & H$_{10}$ & $D_{\infty h}$ & 0 & 0 & 0 & 10 & 10 \\
    & H$_{18}$ & $D_{\infty h}$ & 0 & 0 & 0 & 18 & 18 \\
    & H$_{26}$ & $D_{\infty h}$ & 0 & 0 & 0 & 26 & 26 \\
    & H$_{34}$ & $D_{\infty h}$ & 0 & 0 & 0 & 34 & 34 \\
    & H$_{42}$ & $D_{\infty h}$ & 0 & 0 & 0 & 42 & 42 \\
    & H$_{50}$ & $D_{\infty h}$ & 0 & 0 & 0 & 50 & 50 \\
    \bottomrule
  \end{tabular}
\end{table}

\begin{table}[htbp]
  \centering
  \caption{\textbf{Polyacenes.}
  Point group, number of unpaired electrons $2S$, total charge, and the numbers of frozen-core orbitals ($N_{\mathrm{frozen}}$), active-space orbitals ($N_{\mathrm{orbitals}}$) and active-space electrons ($N_{\mathrm{electrons}}$) of the $\pi$ active spaces of \citet{fosso-tande_large-scale_2016} in the STO-3G basis.
  }
  \label{tab:nacenedata}
  \begin{tabular}{llcrrrrr}
    \toprule
    & Molecule & Point group & $2S$ & Charge & $N_{\mathrm{frozen}}$ & $N_{\mathrm{orbitals}}$ & $N_{\mathrm{electrons}}$ \\
    \midrule
    & Undecacene & $D_{2h}$ & 0 & 0 & 128 & 46 & 46 \\
    & Dodecacene & $D_{2h}$ & 0 & 0 & 139 & 50 & 50 \\
        & Icosacene & $D_{2h}$ & 0 & 0 & 227 & 82 & 82 \\
    & Henicosacene & $D_{2h}$ & 0 & 0 & 238 & 86 & 86 \\
    \bottomrule
  \end{tabular}
\end{table}

\newpage
\clearpage
\section{Circuit Metadata}\label{section:circuitsizes}
All circuits were transpiled at optimization level 3.
The dLUCJ columns give the two-qubit gates of the two spin-sector circuits ($g_{\alpha}/g_{\beta}$, which differ for open shells and for spin sectors of different size) and the two-qubit depth of the spin-sector circuit ($D_{\alpha}$), the sampling overhead $\kappa^{2}$ of the cuts, the number $Q$ of QPD subexperiments and the shots per subexperiment.

The spin-sector circuits are not always smaller than the monolithic circuit.
In 254 of the 280 rows of Table~\ref{tab:diatomic_circuits}, $D_{\alpha}$ exceeds the two-qubit depth of the monolithic circuit, by up to 71\% (Be$_2$ in STO-3G with $L=1$, 48 against 28, and 63\% for BC in cc-pVDZ with $L=3$, 153 against 94), and in 7 rows $g_{\alpha}$ or $g_{\beta}$ exceeds the monolithic two-qubit gate count (Be$_2$ in cc-pVDZ and cc-pVQZ with $L=3$, BeC in STO-3G with $L=1$ and 3, BLi in cc-pVQZ with $L=1$ and 3, and F$_2$ in cc-pVTZ with $L=1$), although the two spin-sector circuits together act on the same qubits as the monolithic one.
The different devices do not explain this, because the BC cc-pVDZ $L=3$ spin-sector circuits compiled for \texttt{ibm\_quebec}, the device of the monolithic runs, have nearly the same depth (152) as those compiled for \texttt{ibm\_aachen} (151--153 over the QPD subexperiments).
The main cause is the compilation of the dLUCJ circuits.
Before cutting, the dLUCJ circuit is decomposed into elementary gates, so the ffsim pre-initialization pass that merges the orbital rotations with each other and with the preparation of the HF state, which the monolithic LUCJ circuits receive, finds nothing to merge in the spin-sector circuits.
In addition, $g_{\alpha}$, $g_{\beta}$ and $D_{\alpha}$ are the maxima over the QPD subexperiments, whereas the monolithic values are those of a single circuit.
All entries were checked against the saved transpiled circuits.
The monolithic count of 266 for Be$_2$ in cc-pVDZ with $L=3$ is the count of the executed circuit, and the identical $L=1$ and $L=3$ entries of BeH in cc-pVQZ, whose spin sectors have five orbitals, come from runs with different cuts and sampling overheads whose spin-sector circuits the transpiler reduced to the same gate counts in every QPD subexperiment.

{\scriptsize\setlength{\tabcolsep}{2.5pt}
\begin{longtable}{llrrrrrrrrrr}
\caption{\textbf{Circuit metadata of the diatomic runs.}
LUCJ (\texttt{ibm\_quebec}): qubits, depth, two-qubit depth and two-qubit gate count of the transpiled circuit. dLUCJ (\texttt{ibm\_aachen}): two-qubit gates of the $\alpha$ and $\beta$ spin-sector circuits ($g_{\alpha}/g_{\beta}$, which differ for open shells and unequal sector sizes) and two-qubit depth of the spin-sector circuits ($D_{\alpha}$), each the maximum over the QPD subexperiments, because the subexperiment in which every cut gate is replaced by its identity term can compile to far fewer gates (for OH in STO-3G with $L=3$, 14 instead of up to 56), sampling overhead $\kappa^{2}$, number of QPD subexperiments $Q$ and shots per subexperiment for $10^{4}$ nominal evaluations.}
\label{tab:diatomic_circuits}\\
\toprule
Name & Basis & $L$ & $N_{\mathrm{q}}$ & Depth & 2Q depth & 2Q gates & $g_{\alpha}/g_{\beta}$ & $D_{\alpha}$ & $\kappa^{2}$ & $Q$ & Shots per subexp. \\
\midrule
\endfirsthead
\toprule
Name & Basis & $L$ & $N_{\mathrm{q}}$ & Depth & 2Q depth & 2Q gates & $g_{\alpha}/g_{\beta}$ & $D_{\alpha}$ & $\kappa^{2}$ & $Q$ & Shots per subexp. \\
\midrule
\endhead
\bottomrule
\endfoot
B$_2$ & STO-3G & 1 & 16 & 161 & 39 & 183 & 128/114 & 60 & 1.19 & 14 & 850 \\
B$_2$ & STO-3G & 3 & 16 & 337 & 89 & 440 & 338/206 & 148 & 1.69 & 55 & 306 \\
B$_2$ & cc-pVDZ & 1 & 16 & 167 & 39 & 181 & 130/108 & 60 & 1.16 & 13 & 895 \\
B$_2$ & cc-pVDZ & 3 & 16 & 351 & 94 & 443 & 338/296 & 148 & 1.58 & 50 & 315 \\
B$_2$ & cc-pVTZ & 1 & 16 & 162 & 39 & 181 & 128/114 & 60 & 1.16 & 13 & 893 \\
B$_2$ & cc-pVTZ & 3 & 16 & 352 & 94 & 443 & 330/300 & 140 & 1.57 & 49 & 319 \\
B$_2$ & cc-pVQZ & 1 & 16 & 164 & 39 & 177 & 128/104 & 60 & 1.16 & 12 & 966 \\
B$_2$ & cc-pVQZ & 3 & 16 & 356 & 94 & 435 & 338/246 & 148 & 1.56 & 47 & 331 \\
BBe & STO-3G & 1 & 16 & 130 & 33 & 173 & 146/132 & 51 & 1.21 & 13 & 928 \\
BBe & STO-3G & 3 & 16 & 272 & 78 & 415 & 331/335 & 120 & 1.76 & 56 & 313 \\
BBe & cc-pVDZ & 1 & 16 & 126 & 33 & 167 & 144/131 & 51 & 1.18 & 13 & 907 \\
BBe & cc-pVDZ & 3 & 16 & 264 & 84 & 405 & 331/320 & 120 & 1.64 & 49 & 334 \\
BBe & cc-pVTZ & 1 & 16 & 129 & 33 & 167 & 146/111 & 51 & 1.17 & 12 & 974 \\
BBe & cc-pVTZ & 3 & 16 & 274 & 80 & 399 & 331/303 & 120 & 1.60 & 43 & 372 \\
BBe & cc-pVQZ & 1 & 16 & 126 & 33 & 169 & 144/115 & 51 & 1.17 & 12 & 971 \\
BBe & cc-pVQZ & 3 & 16 & 267 & 81 & 416 & 330/310 & 119 & 1.58 & 47 & 336 \\
BC & STO-3G & 1 & 16 & 158 & 39 & 191 & 162/137 & 62 & 1.24 & 24 & 516 \\
BC & STO-3G & 3 & 16 & 344 & 94 & 457 & 405/331 & 153 & 1.90 & 91 & 209 \\
BC & cc-pVDZ & 1 & 16 & 157 & 39 & 191 & 162/137 & 62 & 1.21 & 22 & 550 \\
BC & cc-pVDZ & 3 & 16 & 343 & 94 & 455 & 405/287 & 153 & 1.78 & 82 & 217 \\
BC & cc-pVTZ & 1 & 16 & 161 & 39 & 191 & 162/137 & 62 & 1.20 & 21 & 572 \\
BC & cc-pVTZ & 3 & 16 & 346 & 94 & 455 & 404/331 & 152 & 1.74 & 80 & 217 \\
BC & cc-pVQZ & 1 & 16 & 146 & 39 & 187 & 147/127 & 55 & 1.20 & 21 & 570 \\
BC & cc-pVQZ & 3 & 16 & 337 & 94 & 451 & 355/327 & 139 & 1.72 & 68 & 252 \\
Be$_2$ & STO-3G & 1 & 16 & 130 & 28 & 142 & 128/98 & 48 & 1.09 & 10 & 1,086 \\
Be$_2$ & STO-3G & 3 & 16 & 244 & 72 & 352 & 300/210 & 112 & 1.28 & 32 & 400 \\
Be$_2$ & cc-pVDZ & 1 & 16 & 120 & 31 & 143 & 122/94 & 45 & 1.08 & 10 & 1,083 \\
Be$_2$ & cc-pVDZ & 3 & 16 & 238 & 75 & 266 & 308/206 & 113 & 1.27 & 31 & 410 \\
Be$_2$ & cc-pVTZ & 1 & 16 & 128 & 32 & 146 & 122/94 & 45 & 1.07 & 10 & 1,072 \\
Be$_2$ & cc-pVTZ & 3 & 16 & 257 & 75 & 312 & 308/230 & 113 & 1.23 & 30 & 411 \\
Be$_2$ & cc-pVQZ & 1 & 16 & 124 & 32 & 146 & 122/94 & 45 & 1.07 & 10 & 1,066 \\
Be$_2$ & cc-pVQZ & 3 & 16 & 241 & 75 & 305 & 318/222 & 117 & 1.21 & 29 & 418 \\
BeC & STO-3G & 1 & 16 & 159 & 39 & 177 & 178/131 & 62 & 1.13 & 15 & 756 \\
BeC & STO-3G & 3 & 16 & 344 & 94 & 427 & 428/315 & 152 & 1.46 & 50 & 291 \\
BeC & cc-pVDZ & 1 & 16 & 168 & 39 & 184 & 178/115 & 62 & 1.21 & 13 & 931 \\
BeC & cc-pVDZ & 3 & 16 & 361 & 94 & 439 & 429/301 & 153 & 1.77 & 57 & 311 \\
BeC & cc-pVTZ & 1 & 16 & 157 & 39 & 185 & 169/126 & 59 & 1.19 & 13 & 917 \\
BeC & cc-pVTZ & 3 & 16 & 346 & 94 & 437 & 402/351 & 144 & 1.70 & 54 & 314 \\
BeC & cc-pVQZ & 1 & 16 & 158 & 39 & 185 & 169/135 & 59 & 1.19 & 11 & 1,082 \\
BeC & cc-pVQZ & 3 & 16 & 337 & 94 & 443 & 401/337 & 143 & 1.69 & 52 & 324 \\
BeF & STO-3G & 1 & 16 & 166 & 38 & 186 & 137/156 & 60 & 1.08 & 26 & 413 \\
BeF & STO-3G & 3 & 16 & 380 & 94 & 452 & 336/384 & 148 & 1.24 & 79 & 157 \\
BeF & cc-pVDZ & 1 & 16 & 159 & 38 & 185 & 137/143 & 57 & 1.02 & 6 & 1,694 \\
BeF & cc-pVDZ & 3 & 16 & 372 & 94 & 451 & 337/349 & 139 & 1.05 & 21 & 500 \\
BeF & cc-pVTZ & 1 & 16 & 165 & 38 & 185 & 141/143 & 57 & 1.01 & 6 & 1,685 \\
BeF & cc-pVTZ & 3 & 16 & 374 & 94 & 451 & 333/349 & 139 & 1.04 & 18 & 575 \\
BeF & cc-pVQZ & 1 & 16 & 163 & 38 & 185 & 141/143 & 57 & 1.01 & 5 & 2,017 \\
BeF & cc-pVQZ & 3 & 16 & 374 & 94 & 451 & 337/349 & 139 & 1.03 & 11 & 933 \\
BeH & STO-3G & 1 & 10 & 79 & 24 & 70 & 40/36 & 28 & 1.05 & 10 & 1,054 \\
BeH & STO-3G & 3 & 10 & 180 & 55 & 148 & 36/70 & 52 & 1.17 & 28 & 419 \\
BeH & cc-pVDZ & 1 & 10 & 84 & 22 & 73 & 36/40 & 26 & 1.03 & 10 & 1,025 \\
BeH & cc-pVDZ & 3 & 10 & 180 & 53 & 148 & 36/80 & 58 & 1.08 & 26 & 414 \\
BeH & cc-pVTZ & 1 & 10 & 85 & 24 & 70 & 40/40 & 26 & 1.02 & 10 & 1,019 \\
BeH & cc-pVTZ & 3 & 10 & 178 & 53 & 154 & 40/80 & 58 & 1.06 & 26 & 407 \\
BeH & cc-pVQZ & 1 & 10 & 85 & 22 & 70 & 30/28 & 24 & 1.02 & 8 & 1,269 \\
BeH & cc-pVQZ & 3 & 10 & 178 & 52 & 142 & 30/28 & 24 & 1.05 & 16 & 654 \\
BeLi & STO-3G & 1 & 16 & 119 & 32 & 137 & 130/118 & 50 & 1.10 & 10 & 1,104 \\
BeLi & STO-3G & 3 & 16 & 263 & 81 & 347 & 336/234 & 116 & 1.35 & 34 & 395 \\
BeLi & cc-pVDZ & 1 & 16 & 131 & 31 & 151 & 122/114 & 46 & 1.06 & 10 & 1,062 \\
BeLi & cc-pVDZ & 3 & 16 & 261 & 78 & 375 & 322/282 & 113 & 1.20 & 29 & 413 \\
BeLi & cc-pVTZ & 1 & 16 & 124 & 31 & 147 & 127/118 & 46 & 1.05 & 10 & 1,053 \\
BeLi & cc-pVTZ & 3 & 16 & 282 & 84 & 375 & 323/294 & 112 & 1.17 & 28 & 417 \\
BeLi & cc-pVQZ & 1 & 16 & 131 & 31 & 149 & 123/114 & 46 & 1.05 & 10 & 1,047 \\
BeLi & cc-pVQZ & 3 & 16 & 253 & 73 & 367 & 323/314 & 112 & 1.15 & 27 & 425 \\
BeN & STO-3G & 1 & 16 & 157 & 39 & 191 & 170/133 & 62 & 1.22 & 23 & 531 \\
BeN & STO-3G & 3 & 16 & 343 & 92 & 448 & 405/331 & 153 & 1.83 & 89 & 205 \\
BeN & cc-pVDZ & 1 & 16 & 158 & 39 & 187 & 158/127 & 62 & 1.11 & 19 & 586 \\
BeN & cc-pVDZ & 3 & 16 & 335 & 92 & 451 & 385/281 & 153 & 1.38 & 63 & 219 \\
BeN & cc-pVTZ & 1 & 16 & 156 & 39 & 193 & 158/159 & 62 & 1.11 & 20 & 553 \\
BeN & cc-pVTZ & 3 & 16 & 338 & 92 & 459 & 384/361 & 152 & 1.36 & 63 & 215 \\
BeN & cc-pVQZ & 1 & 16 & 158 & 39 & 193 & 158/159 & 62 & 1.09 & 19 & 576 \\
BeN & cc-pVQZ & 3 & 16 & 332 & 92 & 459 & 384/361 & 152 & 1.31 & 60 & 218 \\
BeO & STO-3G & 1 & 16 & 137 & 39 & 173 & 140/131 & 49 & 1.07 & 19 & 561 \\
BeO & STO-3G & 3 & 16 & 283 & 85 & 417 & 336/319 & 115 & 1.21 & 56 & 216 \\
BeO & cc-pVDZ & 1 & 16 & 134 & 38 & 174 & 146/129 & 49 & 1.02 & 9 & 1,131 \\
BeO & cc-pVDZ & 3 & 16 & 270 & 84 & 420 & 346/311 & 120 & 1.06 & 23 & 459 \\
BeO & cc-pVTZ & 1 & 16 & 154 & 38 & 180 & 149/139 & 50 & 1.01 & 6 & 1,688 \\
BeO & cc-pVTZ & 3 & 16 & 299 & 84 & 417 & 362/345 & 116 & 1.04 & 13 & 799 \\
BeO & cc-pVQZ & 1 & 16 & 145 & 35 & 179 & 148/139 & 50 & 1.01 & 6 & 1,685 \\
BeO & cc-pVQZ & 3 & 16 & 291 & 84 & 417 & 362/345 & 116 & 1.03 & 13 & 795 \\
BF & STO-3G & 1 & 16 & 159 & 38 & 178 & 137/137 & 44 & 1.33 & 14 & 946 \\
BF & STO-3G & 3 & 16 & 328 & 84 & 426 & 350/350 & 114 & 2.33 & 81 & 287 \\
BF & cc-pVDZ & 1 & 16 & 159 & 38 & 174 & 147/147 & 46 & 1.25 & 14 & 893 \\
BF & cc-pVDZ & 3 & 16 & 333 & 87 & 430 & 350/350 & 110 & 1.96 & 62 & 315 \\
BF & cc-pVTZ & 1 & 16 & 156 & 38 & 182 & 139/139 & 48 & 1.21 & 13 & 930 \\
BF & cc-pVTZ & 3 & 16 & 336 & 87 & 434 & 347/350 & 110 & 1.77 & 54 & 327 \\
BF & cc-pVQZ & 1 & 16 & 157 & 38 & 182 & 146/146 & 48 & 1.17 & 12 & 977 \\
BF & cc-pVQZ & 3 & 16 & 332 & 87 & 426 & 348/351 & 117 & 1.62 & 48 & 336 \\
BH & STO-3G & 1 & 10 & 72 & 22 & 76 & 32/32 & 24 & 1.46 & 18 & 809 \\
BH & STO-3G & 3 & 10 & 169 & 54 & 168 & 60/56 & 50 & 3.09 & 111 & 278 \\
BH & cc-pVDZ & 1 & 10 & 70 & 22 & 76 & 40/36 & 24 & 1.28 & 13 & 987 \\
BH & cc-pVDZ & 3 & 10 & 174 & 55 & 156 & 50/48 & 40 & 2.11 & 70 & 301 \\
BH & cc-pVTZ & 1 & 10 & 72 & 22 & 72 & 32/36 & 24 & 1.24 & 13 & 950 \\
BH & cc-pVTZ & 3 & 10 & 173 & 55 & 160 & 72/72 & 56 & 1.89 & 58 & 325 \\
BH & cc-pVQZ & 1 & 10 & 89 & 22 & 72 & 36/36 & 24 & 1.21 & 12 & 1,004 \\
BH & cc-pVQZ & 3 & 10 & 194 & 58 & 164 & 50/52 & 42 & 1.75 & 54 & 324 \\
BLi & STO-3G & 1 & 16 & 127 & 33 & 147 & 144/94 & 51 & 1.07 & 10 & 1,072 \\
BLi & STO-3G & 3 & 16 & 265 & 79 & 351 & 332/206 & 119 & 1.23 & 30 & 410 \\
BLi & cc-pVDZ & 1 & 16 & 135 & 31 & 162 & 138/122 & 48 & 1.05 & 10 & 1,049 \\
BLi & cc-pVDZ & 3 & 16 & 253 & 76 & 364 & 350/278 & 112 & 1.16 & 28 & 413 \\
BLi & cc-pVTZ & 1 & 16 & 131 & 31 & 153 & 138/114 & 46 & 1.03 & 10 & 1,029 \\
BLi & cc-pVTZ & 3 & 16 & 269 & 80 & 368 & 350/278 & 112 & 1.09 & 26 & 419 \\
BLi & cc-pVQZ & 1 & 16 & 136 & 33 & 139 & 161/82 & 50 & 1.01 & 4 & 2,520 \\
BLi & cc-pVQZ & 3 & 16 & 267 & 75 & 307 & 365/194 & 116 & 1.02 & 13 & 788 \\
BN & STO-3G & 1 & 16 & 123 & 32 & 169 & 125/133 & 46 & 1.11 & 20 & 557 \\
BN & STO-3G & 3 & 16 & 266 & 77 & 417 & 267/319 & 112 & 1.38 & 67 & 206 \\
BN & cc-pVDZ & 1 & 16 & 126 & 36 & 169 & 125/131 & 46 & 1.07 & 19 & 563 \\
BN & cc-pVDZ & 3 & 16 & 269 & 82 & 416 & 267/319 & 112 & 1.23 & 56 & 218 \\
BN & cc-pVTZ & 1 & 16 & 130 & 35 & 170 & 125/127 & 45 & 1.05 & 15 & 702 \\
BN & cc-pVTZ & 3 & 16 & 271 & 82 & 374 & 267/287 & 107 & 1.17 & 44 & 266 \\
BN & cc-pVQZ & 1 & 16 & 131 & 36 & 172 & 125/127 & 45 & 1.04 & 14 & 744 \\
BN & cc-pVQZ & 3 & 16 & 278 & 87 & 416 & 267/321 & 111 & 1.13 & 41 & 276 \\
BO & STO-3G & 1 & 16 & 162 & 38 & 185 & 133/143 & 57 & 1.12 & 24 & 466 \\
BO & STO-3G & 3 & 16 & 371 & 94 & 451 & 330/349 & 139 & 1.40 & 75 & 186 \\
BO & cc-pVDZ & 1 & 16 & 159 & 38 & 185 & 133/143 & 57 & 1.07 & 19 & 560 \\
BO & cc-pVDZ & 3 & 16 & 368 & 94 & 447 & 330/349 & 139 & 1.21 & 57 & 212 \\
BO & cc-pVTZ & 1 & 16 & 161 & 38 & 185 & 133/143 & 57 & 1.05 & 19 & 552 \\
BO & cc-pVTZ & 3 & 16 & 367 & 94 & 451 & 329/349 & 139 & 1.16 & 56 & 206 \\
BO & cc-pVQZ & 1 & 16 & 160 & 38 & 185 & 133/143 & 57 & 1.04 & 18 & 576 \\
BO & cc-pVQZ & 3 & 16 & 366 & 94 & 451 & 329/349 & 139 & 1.12 & 53 & 211 \\
C$_2$ & STO-3G & 1 & 16 & 133 & 38 & 177 & 120/124 & 47 & 1.15 & 22 & 524 \\
C$_2$ & STO-3G & 3 & 16 & 276 & 84 & 425 & 314/304 & 113 & 1.53 & 72 & 212 \\
C$_2$ & cc-pVDZ & 1 & 16 & 135 & 38 & 175 & 120/119 & 47 & 1.13 & 19 & 593 \\
C$_2$ & cc-pVDZ & 3 & 16 & 277 & 90 & 427 & 315/279 & 113 & 1.44 & 64 & 224 \\
C$_2$ & cc-pVTZ & 1 & 16 & 136 & 38 & 177 & 120/120 & 47 & 1.12 & 19 & 588 \\
C$_2$ & cc-pVTZ & 3 & 16 & 291 & 87 & 424 & 315/293 & 113 & 1.40 & 62 & 226 \\
C$_2$ & cc-pVQZ & 1 & 16 & 139 & 38 & 177 & 120/117 & 47 & 1.11 & 19 & 584 \\
C$_2$ & cc-pVQZ & 3 & 16 & 283 & 87 & 421 & 314/287 & 113 & 1.37 & 60 & 228 \\
CF & STO-3G & 1 & 16 & 137 & 38 & 173 & 145/136 & 50 & 1.06 & 18 & 590 \\
CF & STO-3G & 3 & 16 & 297 & 88 & 406 & 312/328 & 114 & 1.20 & 53 & 226 \\
CF & cc-pVDZ & 1 & 16 & 157 & 40 & 169 & 131/136 & 48 & 1.06 & 10 & 1,059 \\
CF & cc-pVDZ & 3 & 16 & 322 & 89 & 399 & 291/326 & 112 & 1.19 & 29 & 409 \\
CF & cc-pVTZ & 1 & 16 & 160 & 40 & 173 & 127/138 & 46 & 1.05 & 10 & 1,054 \\
CF & cc-pVTZ & 3 & 16 & 310 & 87 & 407 & 291/326 & 112 & 1.17 & 29 & 404 \\
CF & cc-pVQZ & 1 & 16 & 157 & 40 & 175 & 137/136 & 46 & 1.05 & 10 & 1,049 \\
CF & cc-pVQZ & 3 & 16 & 315 & 90 & 401 & 290/326 & 110 & 1.16 & 28 & 413 \\
CH & STO-3G & 1 & 10 & 73 & 24 & 74 & 32/28 & 24 & 1.09 & 10 & 1,091 \\
CH & STO-3G & 3 & 10 & 157 & 53 & 144 & 60/38 & 50 & 1.30 & 32 & 406 \\
CH & cc-pVDZ & 1 & 10 & 74 & 24 & 74 & 40/28 & 26 & 1.06 & 10 & 1,063 \\
CH & cc-pVDZ & 3 & 10 & 170 & 58 & 150 & 36/38 & 34 & 1.20 & 29 & 414 \\
CH & cc-pVTZ & 1 & 10 & 72 & 24 & 72 & 36/28 & 24 & 1.05 & 10 & 1,054 \\
CH & cc-pVTZ & 3 & 10 & 172 & 58 & 142 & 80/38 & 58 & 1.17 & 28 & 418 \\
CH & cc-pVQZ & 1 & 10 & 73 & 22 & 75 & 36/28 & 24 & 1.05 & 10 & 1,049 \\
CH & cc-pVQZ & 3 & 10 & 161 & 51 & 137 & 80/30 & 58 & 1.15 & 28 & 412 \\
CLi & STO-3G & 1 & 16 & 139 & 34 & 173 & 138/119 & 48 & 1.37 & 15 & 913 \\
CLi & STO-3G & 3 & 16 & 284 & 80 & 405 & 310/295 & 112 & 2.57 & 91 & 282 \\
CLi & cc-pVDZ & 1 & 16 & 136 & 34 & 167 & 136/120 & 46 & 1.06 & 10 & 1,060 \\
CLi & cc-pVDZ & 3 & 16 & 289 & 83 & 401 & 328/319 & 113 & 1.19 & 29 & 410 \\
CLi & cc-pVTZ & 1 & 16 & 133 & 32 & 169 & 136/120 & 46 & 1.03 & 10 & 1,029 \\
CLi & cc-pVTZ & 3 & 16 & 287 & 84 & 401 & 331/318 & 112 & 1.09 & 26 & 419 \\
CLi & cc-pVQZ & 1 & 16 & 136 & 34 & 174 & 136/136 & 46 & 1.02 & 10 & 1,020 \\
CLi & cc-pVQZ & 3 & 16 & 270 & 81 & 401 & 330/342 & 112 & 1.06 & 26 & 408 \\
CN & STO-3G & 1 & 16 & 152 & 38 & 184 & 145/154 & 60 & 1.15 & 27 & 426 \\
CN & STO-3G & 3 & 16 & 359 & 94 & 450 & 329/359 & 139 & 1.53 & 92 & 165 \\
CN & cc-pVDZ & 1 & 16 & 160 & 38 & 181 & 133/143 & 57 & 1.10 & 20 & 551 \\
CN & cc-pVDZ & 3 & 16 & 377 & 94 & 447 & 330/349 & 139 & 1.34 & 65 & 206 \\
CN & cc-pVTZ & 1 & 16 & 162 & 38 & 185 & 133/143 & 57 & 1.09 & 20 & 543 \\
CN & cc-pVTZ & 3 & 16 & 372 & 94 & 451 & 329/349 & 139 & 1.29 & 64 & 200 \\
CN & cc-pVQZ & 1 & 16 & 166 & 38 & 189 & 133/156 & 60 & 1.07 & 19 & 565 \\
CN & cc-pVQZ & 3 & 16 & 376 & 94 & 451 & 329/384 & 148 & 1.24 & 60 & 206 \\
CO & STO-3G & 1 & 16 & 142 & 38 & 178 & 133/133 & 45 & 1.51 & 40 & 377 \\
CO & STO-3G & 3 & 16 & 334 & 84 & 430 & 333/333 & 114 & 2.65 & 139 & 190 \\
CO & cc-pVDZ & 1 & 16 & 145 & 38 & 178 & 137/137 & 49 & 1.34 & 25 & 535 \\
CO & cc-pVDZ & 3 & 16 & 342 & 87 & 430 & 340/339 & 114 & 2.08 & 95 & 218 \\
CO & cc-pVTZ & 1 & 16 & 144 & 38 & 178 & 137/137 & 49 & 1.30 & 27 & 481 \\
CO & cc-pVTZ & 3 & 16 & 350 & 87 & 434 & 344/343 & 112 & 1.93 & 86 & 224 \\
CO & cc-pVQZ & 1 & 16 & 142 & 38 & 178 & 137/137 & 49 & 1.27 & 25 & 506 \\
CO & cc-pVQZ & 3 & 16 & 331 & 87 & 434 & 339/340 & 114 & 1.81 & 79 & 228 \\
F$_2$ & STO-3G & 1 & 16 & 132 & 38 & 132 & 108/108 & 44 & 1.61 & 19 & 846 \\
F$_2$ & STO-3G & 3 & 16 & 242 & 79 & 348 & 252/256 & 108 & 2.75 & 84 & 327 \\
F$_2$ & cc-pVDZ & 1 & 16 & 132 & 38 & 128 & 98/98 & 36 & 1.57 & 18 & 870 \\
F$_2$ & cc-pVDZ & 3 & 16 & 250 & 77 & 300 & 258/258 & 100 & 2.61 & 86 & 304 \\
F$_2$ & cc-pVTZ & 1 & 16 & 134 & 38 & 124 & 126/126 & 44 & 1.53 & 19 & 805 \\
F$_2$ & cc-pVTZ & 3 & 16 & 247 & 79 & 328 & 280/280 & 100 & 2.49 & 79 & 314 \\
F$_2$ & cc-pVQZ & 1 & 16 & 127 & 38 & 136 & 106/106 & 44 & 1.50 & 19 & 789 \\
F$_2$ & cc-pVQZ & 3 & 16 & 232 & 76 & 336 & 252/252 & 104 & 2.38 & 74 & 321 \\
FH & STO-3G & 1 & 10 & 93 & 26 & 68 & 40/40 & 28 & 1.27 & 13 & 974 \\
FH & STO-3G & 3 & 10 & 200 & 59 & 172 & 60/64 & 50 & 1.66 & 48 & 345 \\
FH & cc-pVDZ & 1 & 10 & 89 & 26 & 68 & 36/36 & 28 & 1.07 & 10 & 1,065 \\
FH & cc-pVDZ & 3 & 10 & 201 & 59 & 172 & 58/48 & 46 & 1.15 & 24 & 478 \\
FH & cc-pVTZ & 1 & 10 & 94 & 26 & 68 & 36/36 & 28 & 1.05 & 10 & 1,045 \\
FH & cc-pVTZ & 3 & 10 & 208 & 62 & 172 & 48/54 & 42 & 1.10 & 23 & 479 \\
FH & cc-pVQZ & 1 & 10 & 89 & 26 & 64 & 40/36 & 28 & 1.03 & 10 & 1,034 \\
FH & cc-pVQZ & 3 & 10 & 204 & 59 & 164 & 60/60 & 44 & 1.08 & 20 & 539 \\
FLi & STO-3G & 1 & 16 & 178 & 44 & 202 & 145/145 & 57 & 1.44 & 38 & 378 \\
FLi & STO-3G & 3 & 16 & 374 & 98 & 484 & 359/359 & 132 & 2.17 & 112 & 193 \\
FLi & cc-pVDZ & 1 & 16 & 178 & 44 & 202 & 145/145 & 57 & 1.02 & 9 & 1,130 \\
FLi & cc-pVDZ & 3 & 16 & 386 & 101 & 484 & 356/356 & 132 & 1.04 & 17 & 610 \\
FLi & cc-pVTZ & 1 & 16 & 177 & 44 & 202 & 145/145 & 57 & 1.01 & 5 & 2,015 \\
FLi & cc-pVTZ & 3 & 16 & 389 & 101 & 484 & 356/356 & 131 & 1.02 & 9 & 1,130 \\
FLi & cc-pVQZ & 1 & 16 & 177 & 44 & 202 & 142/143 & 57 & 1.01 & 4 & 2,513 \\
FLi & cc-pVQZ & 3 & 16 & 382 & 98 & 484 & 354/354 & 132 & 1.01 & 7 & 1,445 \\
FN & STO-3G & 1 & 16 & 147 & 38 & 162 & 124/147 & 52 & 1.06 & 10 & 1,056 \\
FN & STO-3G & 3 & 16 & 301 & 87 & 394 & 296/361 & 124 & 1.18 & 28 & 420 \\
FN & cc-pVDZ & 1 & 16 & 140 & 38 & 162 & 122/147 & 52 & 1.04 & 10 & 1,038 \\
FN & cc-pVDZ & 3 & 16 & 303 & 84 & 394 & 336/365 & 122 & 1.12 & 27 & 414 \\
FN & cc-pVTZ & 1 & 16 & 131 & 38 & 160 & 134/147 & 52 & 1.03 & 10 & 1,025 \\
FN & cc-pVTZ & 3 & 16 & 276 & 83 & 392 & 302/359 & 122 & 1.08 & 26 & 414 \\
FN & cc-pVQZ & 1 & 16 & 142 & 38 & 158 & 124/139 & 47 & 1.01 & 6 & 1,691 \\
FN & cc-pVQZ & 3 & 16 & 285 & 82 & 388 & 302/323 & 115 & 1.04 & 15 & 696 \\
FO & STO-3G & 1 & 16 & 138 & 38 & 152 & 136/134 & 50 & 1.09 & 10 & 1,087 \\
FO & STO-3G & 3 & 16 & 274 & 84 & 374 & 340/291 & 115 & 1.29 & 32 & 401 \\
FO & cc-pVDZ & 1 & 16 & 138 & 38 & 152 & 128/132 & 50 & 1.08 & 10 & 1,075 \\
FO & cc-pVDZ & 3 & 16 & 282 & 84 & 372 & 340/340 & 116 & 1.24 & 30 & 414 \\
FO & cc-pVTZ & 1 & 16 & 142 & 38 & 150 & 136/140 & 48 & 1.07 & 10 & 1,065 \\
FO & cc-pVTZ & 3 & 16 & 287 & 87 & 370 & 336/358 & 116 & 1.21 & 29 & 417 \\
FO & cc-pVQZ & 1 & 16 & 136 & 38 & 146 & 132/132 & 50 & 1.05 & 10 & 1,053 \\
FO & cc-pVQZ & 3 & 16 & 282 & 86 & 372 & 342/336 & 114 & 1.17 & 28 & 417 \\
LiH & STO-3G & 1 & 10 & 77 & 24 & 68 & 36/40 & 28 & 1.33 & 15 & 884 \\
LiH & STO-3G & 3 & 10 & 172 & 56 & 164 & 84/84 & 58 & 1.86 & 56 & 332 \\
LiH & cc-pVDZ & 1 & 10 & 81 & 24 & 68 & 36/40 & 28 & 1.10 & 10 & 1,097 \\
LiH & cc-pVDZ & 3 & 10 & 213 & 60 & 160 & 82/82 & 58 & 1.22 & 26 & 469 \\
LiH & cc-pVTZ & 1 & 10 & 77 & 24 & 68 & 36/40 & 28 & 1.06 & 10 & 1,061 \\
LiH & cc-pVTZ & 3 & 10 & 215 & 60 & 160 & 64/64 & 48 & 1.14 & 21 & 541 \\
LiH & cc-pVQZ & 1 & 10 & 79 & 24 & 68 & 36/36 & 28 & 1.04 & 10 & 1,044 \\
LiH & cc-pVQZ & 3 & 10 & 209 & 57 & 160 & 78/78 & 56 & 1.10 & 19 & 577 \\
Li$_2$ & STO-3G & 1 & 16 & 90 & 28 & 124 & 98/98 & 48 & 1.41 & 16 & 881 \\
Li$_2$ & STO-3G & 3 & 16 & 228 & 69 & 340 & 266/266 & 106 & 2.71 & 92 & 294 \\
Li$_2$ & cc-pVDZ & 1 & 16 & 109 & 28 & 116 & 114/114 & 48 & 1.36 & 15 & 908 \\
Li$_2$ & cc-pVDZ & 3 & 16 & 228 & 72 & 332 & 300/300 & 108 & 2.26 & 74 & 305 \\
Li$_2$ & cc-pVTZ & 1 & 16 & 93 & 28 & 124 & 114/114 & 48 & 1.32 & 14 & 945 \\
Li$_2$ & cc-pVTZ & 3 & 16 & 223 & 69 & 340 & 266/266 & 106 & 2.04 & 66 & 309 \\
Li$_2$ & cc-pVQZ & 1 & 16 & 101 & 28 & 116 & 106/106 & 48 & 1.29 & 14 & 923 \\
Li$_2$ & cc-pVQZ & 3 & 16 & 233 & 72 & 340 & 226/226 & 106 & 1.89 & 59 & 321 \\
LiN & STO-3G & 1 & 16 & 156 & 39 & 175 & 161/115 & 59 & 1.12 & 16 & 700 \\
LiN & STO-3G & 3 & 16 & 342 & 94 & 433 & 377/297 & 143 & 1.41 & 50 & 281 \\
LiN & cc-pVDZ & 1 & 16 & 158 & 39 & 177 & 165/117 & 59 & 1.01 & 3 & 3,351 \\
LiN & cc-pVDZ & 3 & 16 & 358 & 92 & 432 & 389/303 & 143 & 1.02 & 9 & 1,128 \\
LiN & cc-pVTZ & 1 & 16 & 161 & 39 & 179 & 164/113 & 58 & 1.00 & 2 & 5,013 \\
LiN & cc-pVTZ & 3 & 16 & 349 & 92 & 437 & 389/299 & 143 & 1.01 & 5 & 2,016 \\
LiN & cc-pVQZ & 1 & 16 & 156 & 39 & 181 & 164/134 & 58 & 1.00 & 3 & 3,341 \\
LiN & cc-pVQZ & 3 & 16 & 335 & 92 & 437 & 388/337 & 142 & 1.01 & 5 & 2,013 \\
LiO & STO-3G & 1 & 16 & 155 & 38 & 186 & 162/103 & 60 & 1.11 & 20 & 554 \\
LiO & STO-3G & 3 & 16 & 337 & 91 & 450 & 390/319 & 148 & 1.36 & 62 & 219 \\
LiO & cc-pVDZ & 1 & 16 & 149 & 38 & 184 & 147/155 & 57 & 1.01 & 5 & 2,012 \\
LiO & cc-pVDZ & 3 & 16 & 338 & 93 & 450 & 365/357 & 139 & 1.02 & 10 & 1,019 \\
LiO & cc-pVTZ & 1 & 16 & 154 & 38 & 154 & 151/102 & 57 & 1.00 & 3 & 3,343 \\
LiO & cc-pVTZ & 3 & 16 & 328 & 91 & 434 & 341/310 & 139 & 1.01 & 6 & 1,681 \\
LiO & cc-pVQZ & 1 & 16 & 153 & 38 & 176 & 151/153 & 57 & 1.00 & 3 & 3,340 \\
LiO & cc-pVQZ & 3 & 16 & 323 & 91 & 440 & 365/353 & 139 & 1.01 & 5 & 2,013 \\
N$_2$ & STO-3G & 1 & 16 & 142 & 38 & 178 & 126/126 & 45 & 1.60 & 45 & 354 \\
N$_2$ & STO-3G & 3 & 16 & 329 & 83 & 434 & 322/322 & 114 & 2.83 & 146 & 193 \\
N$_2$ & cc-pVDZ & 1 & 16 & 143 & 38 & 178 & 119/119 & 47 & 1.48 & 32 & 463 \\
N$_2$ & cc-pVDZ & 3 & 16 & 327 & 83 & 440 & 312/312 & 112 & 2.42 & 112 & 216 \\
N$_2$ & cc-pVTZ & 1 & 16 & 142 & 38 & 178 & 119/119 & 47 & 1.45 & 28 & 516 \\
N$_2$ & cc-pVTZ & 3 & 16 & 329 & 83 & 434 & 320/320 & 112 & 2.29 & 101 & 226 \\
N$_2$ & cc-pVQZ & 1 & 16 & 139 & 38 & 178 & 119/119 & 47 & 1.42 & 28 & 505 \\
N$_2$ & cc-pVQZ & 3 & 16 & 312 & 86 & 440 & 316/315 & 112 & 2.19 & 97 & 225 \\
NH & STO-3G & 1 & 10 & 88 & 26 & 66 & 32/36 & 28 & 1.06 & 10 & 1,057 \\
NH & STO-3G & 3 & 10 & 178 & 56 & 142 & 40/42 & 34 & 1.18 & 28 & 422 \\
NH & cc-pVDZ & 1 & 10 & 89 & 23 & 68 & 36/36 & 28 & 1.02 & 10 & 1,020 \\
NH & cc-pVDZ & 3 & 10 & 183 & 55 & 154 & 44/48 & 28 & 1.06 & 26 & 408 \\
NH & cc-pVTZ & 1 & 10 & 88 & 23 & 64 & 44/36 & 28 & 1.01 & 7 & 1,447 \\
NH & cc-pVTZ & 3 & 10 & 174 & 55 & 142 & 40/44 & 28 & 1.04 & 15 & 693 \\
NH & cc-pVQZ & 1 & 10 & 90 & 23 & 68 & 36/36 & 28 & 1.01 & 6 & 1,682 \\
NH & cc-pVQZ & 3 & 10 & 171 & 53 & 130 & 36/44 & 28 & 1.03 & 8 & 1,285 \\
NO & STO-3G & 1 & 16 & 133 & 37 & 166 & 130/136 & 50 & 1.11 & 18 & 616 \\
NO & STO-3G & 3 & 16 & 265 & 84 & 406 & 292/324 & 122 & 1.36 & 59 & 231 \\
NO & cc-pVDZ & 1 & 16 & 132 & 38 & 166 & 136/136 & 50 & 1.09 & 13 & 836 \\
NO & cc-pVDZ & 3 & 16 & 290 & 90 & 356 & 336/324 & 122 & 1.28 & 41 & 313 \\
NO & cc-pVTZ & 1 & 16 & 131 & 38 & 162 & 136/136 & 50 & 1.08 & 14 & 770 \\
NO & cc-pVTZ & 3 & 16 & 263 & 84 & 400 & 316/344 & 122 & 1.26 & 39 & 321 \\
NO & cc-pVQZ & 1 & 16 & 135 & 37 & 166 & 136/136 & 50 & 1.07 & 12 & 895 \\
NO & cc-pVQZ & 3 & 16 & 266 & 85 & 397 & 320/324 & 122 & 1.24 & 38 & 326 \\
O$_2$ & STO-3G & 1 & 16 & 134 & 38 & 156 & 112/120 & 47 & 1.04 & 10 & 1,043 \\
O$_2$ & STO-3G & 3 & 16 & 261 & 82 & 388 & 326/316 & 113 & 1.14 & 27 & 421 \\
O$_2$ & cc-pVDZ & 1 & 16 & 132 & 38 & 148 & 126/117 & 47 & 1.04 & 10 & 1,035 \\
O$_2$ & cc-pVDZ & 3 & 16 & 267 & 79 & 372 & 268/316 & 122 & 1.11 & 27 & 411 \\
O$_2$ & cc-pVTZ & 1 & 16 & 135 & 38 & 150 & 114/113 & 47 & 1.03 & 10 & 1,027 \\
O$_2$ & cc-pVTZ & 3 & 16 & 264 & 82 & 382 & 306/316 & 113 & 1.08 & 26 & 417 \\
O$_2$ & cc-pVQZ & 1 & 16 & 144 & 38 & 160 & 120/117 & 47 & 1.02 & 10 & 1,017 \\
O$_2$ & cc-pVQZ & 3 & 16 & 286 & 87 & 390 & 266/307 & 113 & 1.05 & 26 & 404 \\
OH & STO-3G & 1 & 10 & 90 & 24 & 72 & 36/44 & 28 & 1.06 & 10 & 1,060 \\
OH & STO-3G & 3 & 10 & 176 & 56 & 148 & 38/56 & 38 & 1.19 & 29 & 410 \\
OH & cc-pVDZ & 1 & 10 & 85 & 24 & 74 & 32/40 & 28 & 1.02 & 10 & 1,018 \\
OH & cc-pVDZ & 3 & 10 & 189 & 60 & 146 & 32/44 & 28 & 1.06 & 26 & 405 \\
OH & cc-pVTZ & 1 & 10 & 87 & 24 & 76 & 28/36 & 28 & 1.01 & 5 & 2,024 \\
OH & cc-pVTZ & 3 & 10 & 176 & 56 & 138 & 36/44 & 28 & 1.04 & 14 & 740 \\
OH & cc-pVQZ & 1 & 10 & 92 & 26 & 72 & 44/44 & 28 & 1.01 & 4 & 2,522 \\
OH & cc-pVQZ & 3 & 10 & 176 & 56 & 140 & 44/36 & 28 & 1.03 & 10 & 1,027 \\
\end{longtable}
}

{\scriptsize\setlength{\tabcolsep}{3pt}
\begin{longtable}{llrrrrrrrr}
\caption{\textbf{Circuit metadata of the hydrogen-chain and polyacene runs} ($L=1$, $8\times10^{4}$ nominal evaluations).
LUCJ (\texttt{ibm\_quebec}; \texttt{ibm\_pittsburgh} for H$_{2}$, H$_{10}$, H$_{18}$ and undecacene) where a monolithic circuit exists; dLUCJ (\texttt{ibm\_pittsburgh}): two-qubit gates per spin-sector circuit, sampling overhead $\kappa^{2}$, number of cuts $n_{\mathrm{cut}}$, QPD subexperiments $Q$, shots per subexperiment, and the runtime break-even Bell-pair success probability $p^{\ast}_{\mathrm{tel}}=\kappa^{-2/n_{\mathrm{cut}}}$ of gate teleportation (Section~\ref{section:teleportation}).}
\label{tab:chain_circuits}\\
\toprule
Name & Basis & LUCJ $N_{\mathrm{q}}$ & LUCJ 2Q gates & dLUCJ $g_{\alpha}$ & $\kappa^{2}$ & Cuts $n_{\mathrm{cut}}$ & $Q$ & Shots per subexp. & $p^{\ast}_{\mathrm{tel}}$ \\
\midrule
\endfirsthead
\toprule
Name & Basis & LUCJ $N_{\mathrm{q}}$ & LUCJ 2Q gates & dLUCJ $g_{\alpha}$ & $\kappa^{2}$ & Cuts $n_{\mathrm{cut}}$ & $Q$ & Shots per subexp. & $p^{\ast}_{\mathrm{tel}}$ \\
\midrule
\endhead
\bottomrule
\endfoot
H$_{2}$ & STO-3G & 4 & 18 & 2 & 1.25 & 2 & 13 & 7,670 & 0.896 \\
H$_{2}$ & cc-pVDZ & 4 & 18 & 2 & 1.10 & 2 & 10 & 8,808 & 0.953 \\
H$_{2}$ & cc-pVTZ & 4 & 18 & 2 & 1.07 & 2 & 10 & 8,568 & 0.966 \\
H$_{10}$ & STO-3G & 20 & 340 & 247 & 1.38 & 10 & 26 & 4,233 & 0.969 \\
H$_{10}$ & cc-pVDZ & 20 & 340 & 258 & 1.27 & 10 & 17 & 5,953 & 0.977 \\
H$_{10}$ & cc-pVTZ & 20 & 340 & 254 & 1.25 & 10 & 15 & 6,661 & 0.978 \\
H$_{18}$ & STO-3G & 36 & 1044 & 847 & 1.42 & 18 & 35 & 3,243 & 0.981 \\
H$_{18}$ & cc-pVDZ & 36 & 1044 & 866 & 1.31 & 18 & 19 & 5,515 & 0.985 \\
H$_{18}$ & cc-pVTZ & 36 & 1018 & 881 & 1.28 & 18 & 19 & 5,406 & 0.986 \\
H$_{26}$ & STO-3G & 52 & 2132 & 1841 & 1.43 & 26 & 38 & 3,016 & 0.986 \\
H$_{26}$ & cc-pVDZ & 52 & 2106 & 1933 & 1.31 & 26 & 21 & 4,977 & 0.990 \\
H$_{26}$ & cc-pVTZ & 52 & 2132 & 1954 & 1.29 & 26 & 18 & 5,723 & 0.990 \\
H$_{34}$ & STO-3G & 68 & 3712 & 3161 & 1.44 & 34 & 41 & 2,800 & 0.989 \\
H$_{34}$ & cc-pVDZ & 68 & 3632 & 3166 & 1.31 & 34 & 30 & 3,486 & 0.992 \\
H$_{34}$ & cc-pVTZ & 68 & 3644 & 3343 & 1.30 & 34 & 27 & 3,838 & 0.992 \\
H$_{42}$ & STO-3G & 84 & 5702 & 4833 & 1.43 & 42 & 51 & 2,247 & 0.991 \\
H$_{42}$ & cc-pVDZ & 84 & 5612 & 5169 & 1.31 & 42 & 29 & 3,617 & 0.994 \\
H$_{42}$ & cc-pVTZ & 84 & 5651 & 5040 & 1.30 & 42 & 26 & 4,004 & 0.994 \\
H$_{50}$ & STO-3G & 100 & 9548 & 7098 & 1.43 & 50 & 54 & 2,116 & 0.993 \\
H$_{50}$ & cc-pVDZ & 100 & 9351 & 7346 & 1.32 & 50 & 31 & 3,393 & 0.995 \\
H$_{50}$ & cc-pVTZ & 100 & 9562 & 7342 & 1.30 & 50 & 28 & 3,721 & 0.995 \\
undecacene & STO-3G & 92 & 7387 & 5736 & 5.10 & 46 & 185 & 2,204 & 0.965 \\
dodecacene & STO-3G & 100 & 9003 & 6732 & 5.41 & 50 & 195 & 2,218 & 0.967 \\
icosacene & STO-3G & -- & -- & 18630 & 2.52 & 82 & 134 & 1,506 & 0.989 \\
henicosacene & STO-3G & -- & -- & 20452 & 8.85 & 86 & 265 & 2,672 & 0.975 \\
\end{longtable}
}

\section{Sampling Overhead}\label{section:samplingoverhead}
\begin{figure}[h]
\centering
\begin{subfigure}[b]{\textwidth}
\centering
\includegraphics[width=\textwidth]{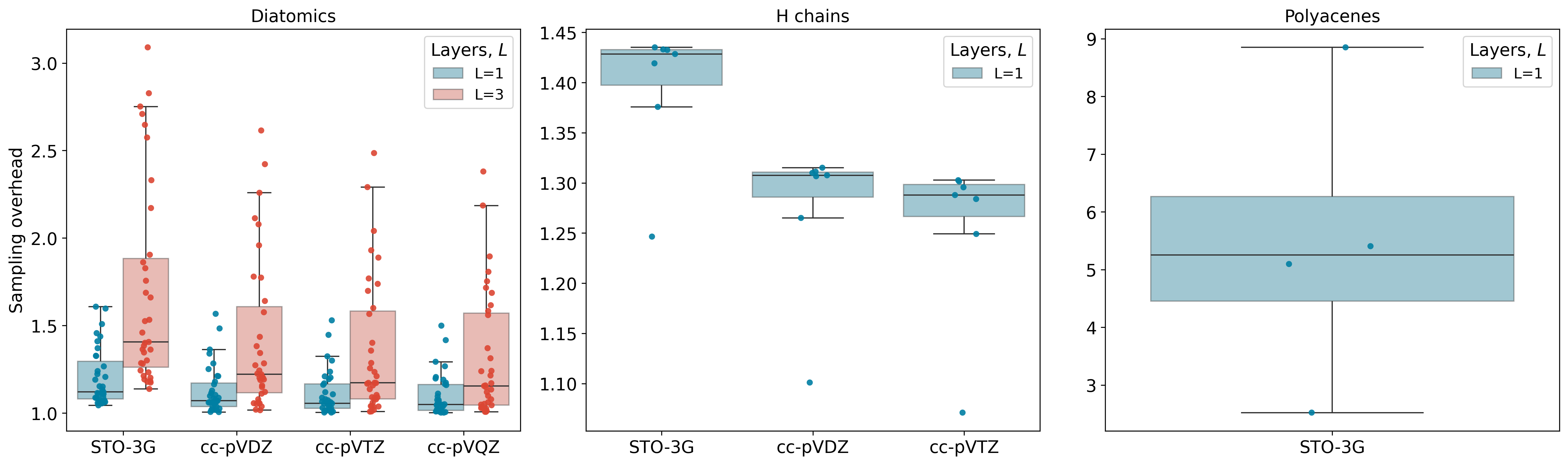}
\caption{}
\label{fig:overhead_dist_a}
\end{subfigure}
\begin{subfigure}[b]{\textwidth}
\centering
\includegraphics[width=\textwidth]{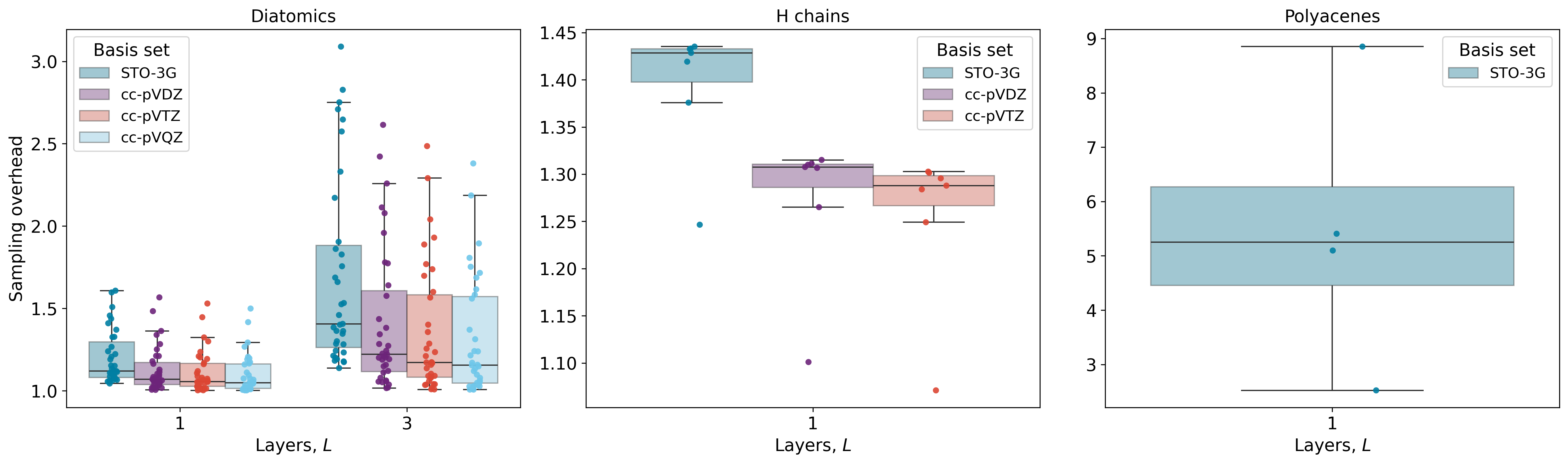}
\caption{}
\label{fig:overhead_dist_b}
\end{subfigure}
\caption{\textbf{Sampling Overhead Distributions.}
(a) Sampling overhead of the dLUCJ circuits for the diatomic (left), hydrogen-chain (middle), and polyacene (right) datasets, grouped by basis set.
The colors denote the number of LUCJ layers, $L$.
(b) The same sampling overheads grouped by $L$, with the colors denoting the basis set.
The boxes show the median and interquartile range, and the points denote individual molecules.
The diatomic overheads correspond to the dLUCJ circuits executed on \texttt{ibm\_aachen} with $10^{4}$ evaluations, and the hydrogen-chain and polyacene overheads correspond to the dLUCJ circuits executed on \texttt{ibm\_pittsburgh} with $8\times10^{4}$ evaluations.}
\label{fig:overhead_dist}
\end{figure}

\begin{figure}[h]
\centering
\begin{subfigure}[b]{\textwidth}
\centering
\includegraphics[width=\textwidth]{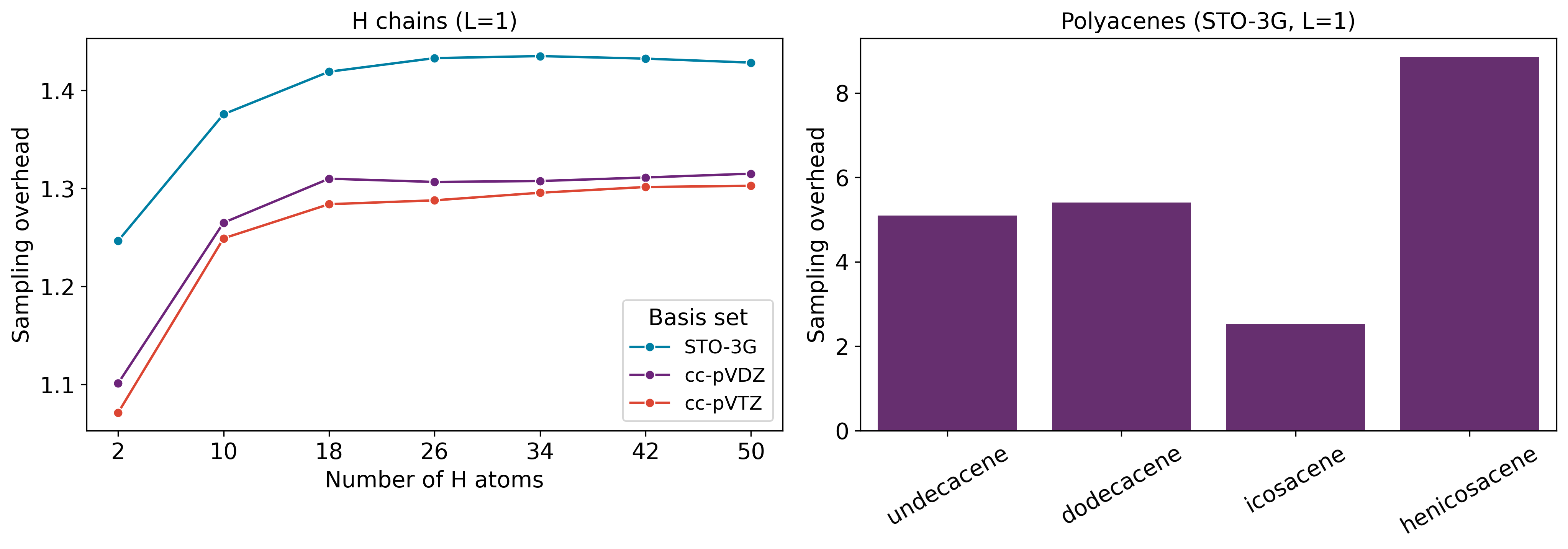}
\caption{}
\label{fig:overhead_size_a}
\end{subfigure}
\begin{subfigure}[b]{\textwidth}
\centering
\includegraphics[width=\textwidth]{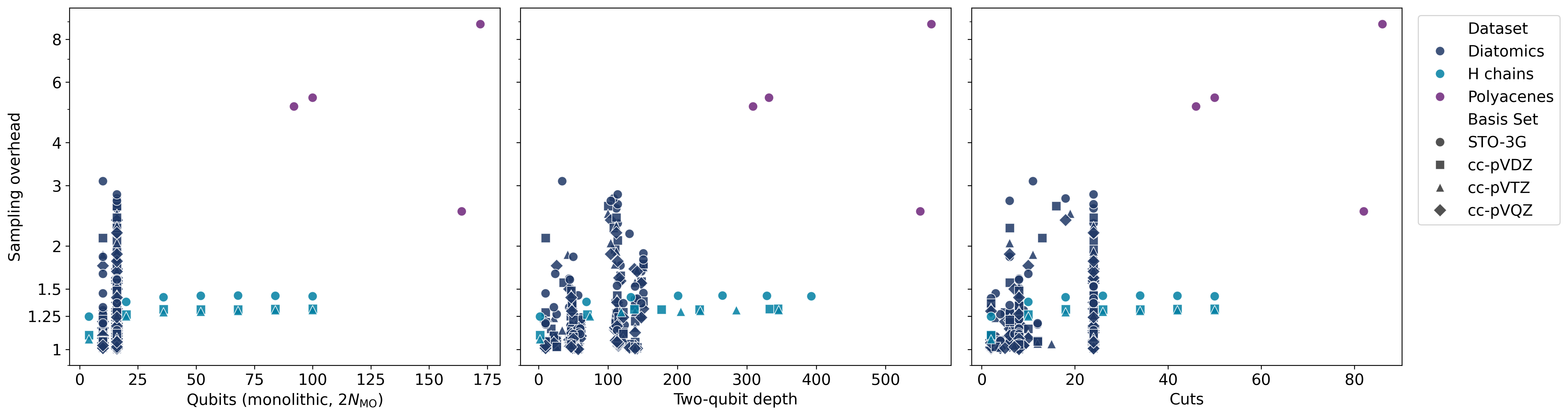}
\caption{}
\label{fig:overhead_size_b}
\end{subfigure}
\caption{\textbf{Sampling Overhead as a Function of System Size.}
(a) Sampling overhead of the hydrogen chains (H$_{2n}$ for $n=1,5,9,13,17,21,25$) as a function of the number of H atoms using the STO-3G, cc-pVDZ, and cc-pVTZ basis sets (left), and of undecacene, dodecacene, icosacene, and henicosacene using the STO-3G basis set (right), all with $L=1$.
(b) Sampling overhead of all dLUCJ circuits as a function of the number of qubits of the monolithic circuit, $2N_{\mathrm{MO}}$ (left), the two-qubit depth (middle), and the number of cut gates (right).
The colors denote the dataset and the markers denote the basis set.
In (b), the sampling overhead is shown on a logarithmic scale.}
\label{fig:overhead_size}
\end{figure}

The sampling overhead of the quasi-probability decomposition sets the number of circuit evaluations required by the dLUCJ method relative to the monolithic LUCJ circuit (see Methods in the main text).
\Fig~\ref{fig:overhead_dist} shows the distribution of the sampling overhead for the diatomic, hydrogen-chain, and polyacene datasets by basis set and number of layers $L$, and \Fig~\ref{fig:overhead_size} shows how it scales with system size.
For the diatomics, the median overhead decreases slightly with the size of the basis set, from 1.12 (STO-3G) to 1.05 (cc-pVQZ) for $L=1$, and increases with the number of layers, with medians of 1.15--1.41 and a maximum of 3.09 for $L=3$.
For the hydrogen chains, the overhead grows from H$_{2}$ to H$_{18}$ and then plateaus at \kappaPlateauSto\ (STO-3G), \kappaPlateauDz\ (cc-pVDZ) and \kappaPlateauTz\ (cc-pVTZ) from H$_{26}$ on.
The polyacenes, which require 46--86 cut gates, show the largest overheads, ranging from 2.52 (icosacene) to 8.85 (henicosacene).

\section{Diatomic Control and Solver Ceiling}\label{section:diatomiccontrol}
\begin{figure}[h]
\centering
\includegraphics[width=\textwidth]{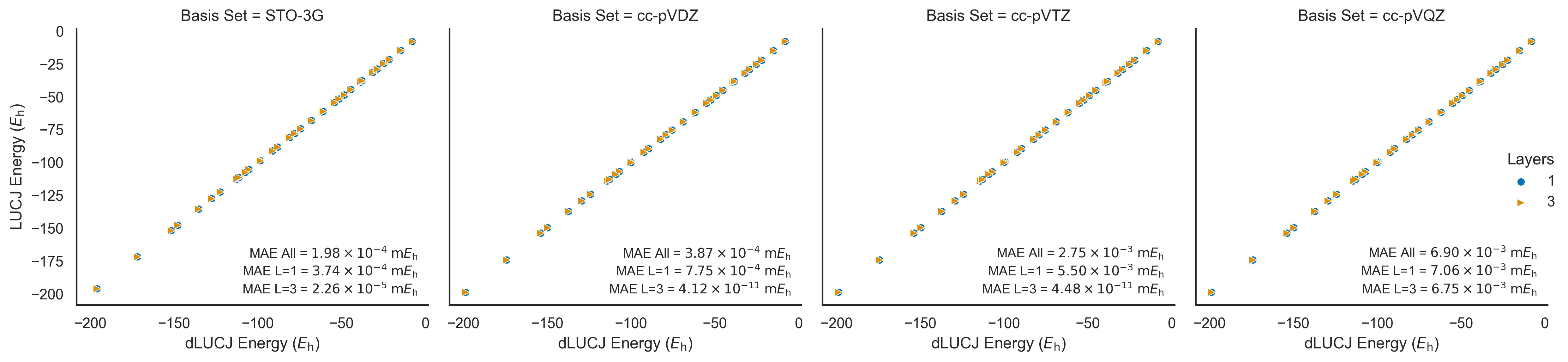}
\caption{\textbf{LUCJ versus dLUCJ Energies for the Diatomic Benchmark.}
Parity plot comparing the dLUCJ method (x-axis) against the monolithic LUCJ method (y-axis) across the diatomic benchmark, using the STO-3G, cc-pVDZ, cc-pVTZ, and cc-pVQZ basis sets; points on the diagonal indicate agreement between the two methods.
The mean absolute errors (MAEs) for $L=1$, $L=3$, and both $L=1$ and $L=3$ combined, for each basis set, are denoted inside the plots in m$E_{\mathrm{h}}$.}
\label{fig:diatomics_parity_si}
\end{figure}

\begin{figure}[h]
\centering
\includegraphics[width=\textwidth]{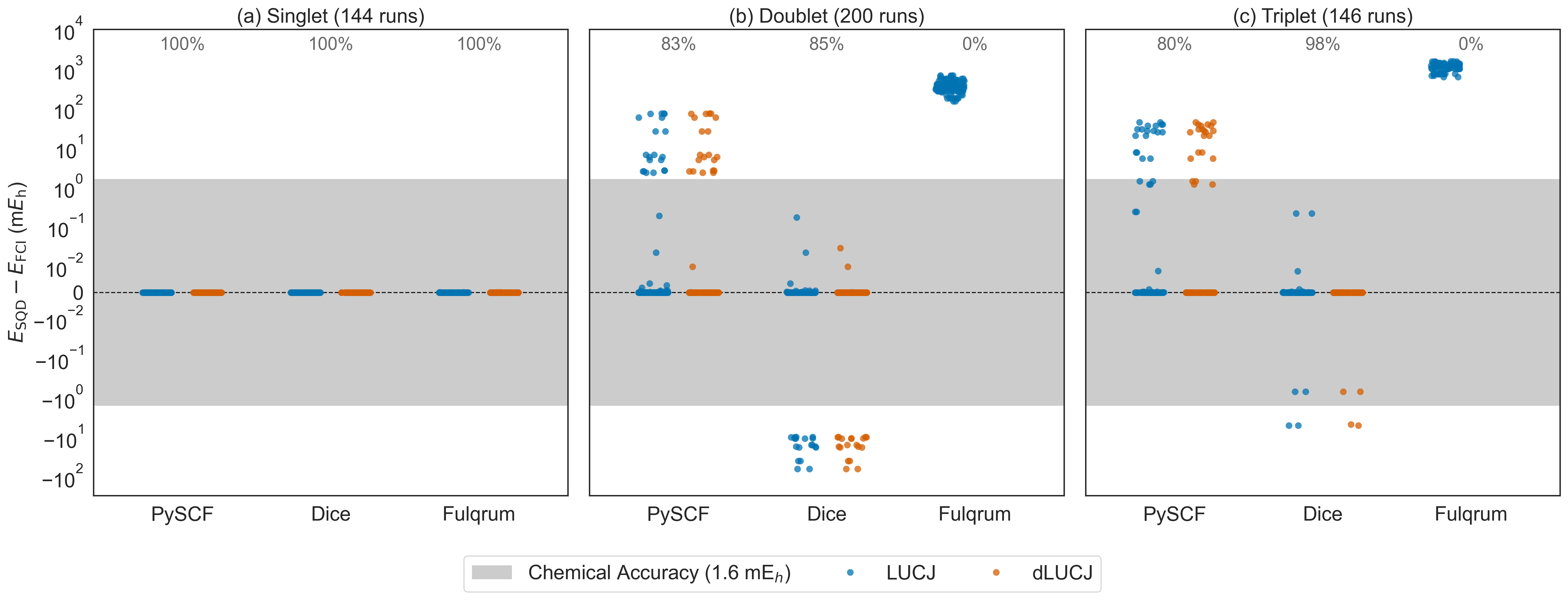}
\caption{\textbf{Diatomic Energies from Three SQD Solvers.}
Deviation of the SQD energy from the exact target-spin FCI energy of the same active-space Hamiltonian, $E_{\mathrm{SQD}}-E_{\mathrm{FCI}}$, for the LUCJ (\texttt{ibm\_quebec}, blue) and dLUCJ (\texttt{ibm\_aachen}, orange) counts of every diatomic combination post-processed with the PySCF, \textsc{Dice}, and \textsc{Fulqrum} solvers, for the (a) singlet, (b) doublet, and (c) triplet systems.
The gray band denotes chemical accuracy ($\pm1.6$\,m$E_{\mathrm{h}}$), the numbers above each group give the percentage of runs within it, and the vertical axis is logarithmic outside $\pm10^{-2}$\,m$E_{\mathrm{h}}$.}
\label{fig:diatomic_solvers}
\end{figure}

For each of the \ndiaN\ combinations (\ndiaMolecules\ molecules, four basis sets, $L=1,3$), the FCIDUMP written by the hardware run, which stores the active-space Hamiltonian used to build the circuits, was used to compute (i) the exact spin-adapted ground-state energy, (ii) the solver ceiling, i.e., the energy of the SQD PySCF solver with the complete $\alpha$ and $\beta$ string spaces, and (iii) the energy of the SQD pipeline for as many uniformly random $2N_{\mathrm{MO}}$-bit strings as the LUCJ run has unique strings (the definition used in the Methods of the main text), with the same settings as for the hardware counts ($10^{4}$ samples per batch, 10 iterations, 15 batches).
The active spaces have at most 4,900 determinants.
The solver ceiling equals the exact energy for all singlets and for most open-shell cases.
In the remaining open-shell cases the spin-targeted iteration converges to a higher-lying state, independently of the sampler (\Fig~\ref{fig:diatomic_solvers}).
That a solver without spin symmetry returns lower energies is explained by the $M_{S}$ sector: for B$_2$ (STO-3G, $M_{S}=1$) the lowest eigenvalues in that sector are $\BBquintetE$\,$E_{\mathrm{h}}$ ($\langle S^{2}\rangle=\BBquintetSsq$, a quintet), $\BBtripletE$\,$E_{\mathrm{h}}$ (triplet) and two triplets at $\BBtripletHighE$\,$E_{\mathrm{h}}$.
The spin-targeted PySCF solver returns the last of these even with the full space, whereas an exact spin-adapted calculation returns the second.
\begin{table}[ht]
\centering
\caption{\textbf{Diatomic benchmark by spin multiplicity} (percent of cases, out of 280 total).
Cases: number of molecule/basis-set/depth combinations in each spin-multiplicity group.
Ceiling: percent of cases for which the solver ceiling (the SQD PySCF solver given the complete $\alpha$/$\beta$ determinant space) equals the exact FCI energy to within 1\,\textmu$E_{\mathrm{h}}$.
For each sampler (LUCJ, dLUCJ, random bitstrings), the three columns give the percent of cases whose energy is within chemical accuracy (1.6\,m$E_{\mathrm{h}}$) of the ceiling, within 1\,\textmu$E_{\mathrm{h}}$ of the ceiling, and whose recovered SQD subspace spans at least 99.9\% of the full FCI space, respectively.}
\label{tab:diatomic_control}
\footnotesize
\setlength{\tabcolsep}{3pt}
\begin{tabular}{lrrrrrrrrrrr}
\toprule
 & Cases & Ceiling & \multicolumn{3}{c}{LUCJ} & \multicolumn{3}{c}{dLUCJ} & \multicolumn{3}{c}{Random} \\
\midrule
singlet & 72 & 100 & 100 & 100 & 100 & 100 & 100 & 100 & 100 & 100 & 100 \\
doublet & 120 & 83 & 100 & 96 & 87 & 100 & 99 & 95 & 100 & 100 & 100 \\
triplet & 88 & 75 & 100 & 94 & 83 & 100 & 100 & 94 & 99 & 99 & 99 \\
all & 280 & 85 & 100 & 96 & 89 & 100 & 100 & 96 & 100 & 100 & 100 \\
\bottomrule
\end{tabular}
\end{table}

\Fig~\ref{fig:diatomic_solvers} compares the energies obtained by post-processing the same LUCJ and dLUCJ counts with three configuration interaction solvers: the PySCF solver in \textsc{qiskit-addon-sqd}, \textsc{Dice}~\cite{holmes_heat-bath_2016,sharma_semistochastic_2017} through the \textsc{qiskit-addon-dice-solver}, and \textsc{Fulqrum}, each with $10^{4}$ samples per batch, 10 iterations, and 15 batches.
The dLUCJ energies come from the signed counts, and because \textsc{Fulqrum} was rerun on them only for the closed-shell molecules, the open-shell \textsc{Fulqrum} entries are LUCJ only.
For the singlets, all three solvers return the exact FCI energy for every run.
For the open-shell diatomics, the PySCF solver never falls below the exact target-spin energy and is within chemical accuracy of it for 83\% of the doublet and 80\% of the triplet runs, where the remaining runs correspond to the higher-lying states discussed above.
In contrast, \textsc{Dice} is within chemical accuracy for 85\% of the doublet and 98\% of the triplet runs, but returns energies up to 64\,m$E_{\mathrm{h}}$ below the exact target-spin energy for 15\% of the doublet and 5\% of the triplet runs, consistent with convergence to a state of a different spin, while \textsc{Fulqrum} returns energies 0.15--0.67\,$E_{\mathrm{h}}$ above it for the doublets and 0.61--1.53\,$E_{\mathrm{h}}$ above it for the triplets, because our \textsc{Fulqrum} driver uses a single list of half-strings for both spins, which is valid only for closed-shell systems, so this reflects our driver rather than the \textsc{Fulqrum} solver.
Therefore, because only the PySCF solver neither falls below the exact target-spin energy nor lies far above it, all diatomic results reported in this work use the PySCF solver.
Because this path passes the bitstrings to SQD without their weights, each distinct measured string of a diatomic run enters batch sampling with equal weight, for the open-shell as for the closed-shell molecules.

\clearpage
\section{Noiseless Check of the Signed Recombination}\label{section:noiselesscheck}
To check the recombination independently of hardware noise, we built the dLUCJ circuits of H$_{2}$--H$_{10}$ exactly as for the hardware runs (STO-3G, full active space, 0.74\,\AA\ spacing, one layer, an $\alpha\beta$ interaction on every orbital, $Q$ subexperiments from \texttt{generate\_cutting\_experiments}).
Every subexperiment was simulated exactly, with the mid-circuit QPD measurements deferred to ancilla qubits so that the joint distribution of the observable and QPD registers is exact.
The subexperiment distributions were then recombined with the same rule as the hardware counts, pairing the halves as $\beta|\alpha$ and weighting each joint string by its coefficient times $(-1)^{p}$ with $p$ the parity of the QPD register of both halves.
Table~\ref{tab:noiseless_check} compares the result with the exact distribution of the uncut circuit and with that of the circuit with the cut gates deleted, using the total variation distance $\mathrm{TV}(P,Q)=\tfrac{1}{2}\sum_{\mathbf{x}}|P(\mathbf{x})-Q(\mathbf{x})|$.
When all terms of the decomposition are kept (H$_{2}$--H$_{6}$), the signed recombination equals the uncut distribution to machine precision, and the unsigned recombination equals the cut-gates-deleted distribution, which is what the counts processed before the sign was restored represented.
For H$_{8}$ and H$_{10}$ the number of terms is too large to enumerate, and the remaining distance of the signed recombination, a few $10^{-6}$ from $10^{4}$ QPD samples on, comes from the terms that are sampled rather than enumerated.
At the setting used on hardware ($10^{3}$ QPD samples), this sampling error is $3\times10^{-4}$--$3\times10^{-3}$, the same order as the distance between the uncut and cut-gates-deleted circuits itself.
Sampling the same circuits with a noiseless simulator through \texttt{qiskit-addon-cutting}, with $10^{3}$ QPD samples and $10^{5}$ to $1.4\times10^{7}$ shots in total, gives distances of $7\times10^{-4}$ to $6\times10^{-3}$ between the signed recombination and the uncut distribution, which do not decrease with the number of shots, so at the hardware setting the shot budget adds nothing beyond this decomposition error.
\begin{table}[h]
\centering
\caption{\textbf{Noiseless check of the signed recombination.}
TV distances of the recombined dLUCJ distribution from the uncut circuit (signed recombination) and from the circuit with the cut gates deleted (unsigned recombination), for H$_{n}$ chains in STO-3G with all $\alpha\beta$ pairs cut.
``all'' keeps every term of the decomposition, otherwise the terms are generated with \texttt{num\_samples} QPD samples.
$\kappa^{2}$ is the sampling overhead and $Q$ the number of distinct subexperiments.
The last column is the distance between the two exact reference distributions.}
\label{tab:noiseless_check}
\setlength{\tabcolsep}{4.5pt}
\renewcommand{\arraystretch}{1.15}
\begin{tabular}{lcccrrccc}
\hline
& & & & & & signed & unsigned & uncut \\
System & Qubits & Cuts & $\kappa^{2}$ & \texttt{num\_samples} & $Q$ & vs.\ uncut & vs.\ deleted & vs.\ deleted \\
\hline
H$_{2}$ & 4 & 2 & 1.246 & all & 36 & $5.6\times10^{-17}$ & $1.1\times10^{-16}$ & $8.0\times10^{-4}$ \\
H$_{2}$ & 4 & 2 & 1.246 & $10^{3}$ & 13 & $1.0\times10^{-3}$ & $3.2\times10^{-3}$ & $8.0\times10^{-4}$ \\
H$_{4}$ & 8 & 4 & 1.294 & all & 1{,}189 & $5.2\times10^{-16}$ & $1.1\times10^{-16}$ & $1.0\times10^{-3}$ \\
H$_{4}$ & 8 & 4 & 1.294 & $10^{3}$ & 19 & $1.1\times10^{-3}$ & $3.0\times10^{-3}$ & $1.0\times10^{-3}$ \\
H$_{6}$ & 12 & 6 & 1.329 & all & 12{,}874 & $3.7\times10^{-15}$ & $6.2\times10^{-17}$ & $1.2\times10^{-3}$ \\
H$_{6}$ & 12 & 6 & 1.329 & $10^{3}$ & 20 & $1.8\times10^{-3}$ & $4.6\times10^{-3}$ & $1.2\times10^{-3}$ \\
H$_{8}$ & 16 & 8 & 1.356 & $10^{3}$ & 22 & $3.1\times10^{-3}$ & $6.0\times10^{-3}$ & $1.3\times10^{-3}$ \\
H$_{8}$ & 16 & 8 & 1.356 & $10^{4}$ & 67 & $4.3\times10^{-6}$ & $5.1\times10^{-4}$ & $1.3\times10^{-3}$ \\
H$_{8}$ & 16 & 8 & 1.356 & $10^{5}$ & 174 & $4.0\times10^{-6}$ & $1.1\times10^{-4}$ & $1.3\times10^{-3}$ \\
H$_{8}$ & 16 & 8 & 1.356 & $10^{6}$ & 358 & $3.7\times10^{-6}$ & $1.3\times10^{-5}$ & $1.3\times10^{-3}$ \\
H$_{10}$ & 20 & 10 & 1.376 & $10^{3}$ & 24 & $3.2\times10^{-4}$ & $2.0\times10^{-3}$ & $1.4\times10^{-3}$ \\
H$_{10}$ & 20 & 10 & 1.376 & $10^{4}$ & 78 & $5.6\times10^{-6}$ & $5.4\times10^{-4}$ & $1.4\times10^{-3}$ \\
H$_{10}$ & 20 & 10 & 1.376 & $10^{5}$ & 209 & $5.4\times10^{-6}$ & $7.5\times10^{-5}$ & $1.4\times10^{-3}$ \\
H$_{10}$ & 20 & 10 & 1.376 & $10^{6}$ & 471 & $2.7\times10^{-6}$ & $1.7\times10^{-5}$ & $1.4\times10^{-3}$ \\
\hline
\end{tabular}
\end{table}

\clearpage
\section{Weighting of Negative Quasi-Probabilities}\label{section:negativeweights}
With the per-shot QPD sign included, 21--49\% of the distinct strings of a diatomic dLUCJ run carry a negative recombined weight, so the weights have to be mapped onto a probability vector before SQD draws its batches.
We compared three such maps, namely setting the negative weights to zero and renormalizing (clip), taking the closest probability vector in the Euclidean norm (nearest), as described by \citet{smolin_efficient_2012}, and renormalizing the absolute values of the weights (abs).
As a reference we also gave every distinct measured string the same weight (uniform), which is what the PySCF and \textsc{Dice} paths do because they discard the weights.
Strings whose weight becomes zero are removed, so that clip keeps a median of 52\% of the distinct strings, nearest 14\%, abs 97\%, and uniform all of them.
The test set consists of the three diatomics with the largest determinant spaces in each spin state, namely the singlets BF, CO and FLi, the doublets BC, BO and CN, and the triplets BN, BeO and CC, in all four basis sets at $L=1$ and $L=3$, using the $10^{4}$-shot \texttt{ibm\_aachen} dLUCJ samples.
These active spaces are recovered completely at the production setting of $10^{4}$ samples per batch, where every map returns the same energy, so we used 10, 20 and 50 samples per batch to keep the SQD subspace smaller than the full space, with five batches, five iterations and three random seeds of the configuration-recovery loop of \textsc{qiskit-addon-sqd} and its PySCF solver.
Table~\ref{tab:negative_weight_modes} shows that clip and abs give nearly the same energies, with abs at or below clip in the median of every row and by at most 0.93\,m$E_{\mathrm{h}}$, whereas nearest is never below clip in the median.
At a fixed number of samples per batch the uniform weights give the lowest energies, but they also give larger subspaces, with median dimensions of 460, 1,102 and 2,256 determinants against 260, 729 and 1,764 for clip at 10, 20 and 50 samples per batch, because weighted sampling draws the strings with large weights repeatedly.
\begin{table}[ht]
\centering
\caption{\textbf{SQD energies of the diatomic dLUCJ samples for four weightings of the signed quasi-probabilities.}
Each row pools three molecules, four basis sets, $L=1,3$ and three seeds (72 runs per weighting).
The first four columns give the median of $E-E_{\mathrm{FCI}}$, where $E_{\mathrm{FCI}}$ is the exact target-spin energy of the same active space.
The last three columns give the median of the paired difference from clip for the same case, samples per batch and seed, which removes the open-shell cases where the spin-targeted solver converges to a higher-lying state whatever the samples (Table~\ref{tab:diatomic_control}).
All energies are in m$E_{\mathrm{h}}$.}
\label{tab:negative_weight_modes}
\footnotesize
\setlength{\tabcolsep}{4pt}
\begin{tabular}{lrrrrrrrr}
\toprule
 & Samples & \multicolumn{4}{c}{$E-E_{\mathrm{FCI}}$} & \multicolumn{3}{c}{$E-E_{\mathrm{clip}}$} \\
\cmidrule(lr){3-6}\cmidrule(lr){7-9}
 & per batch & uniform & clip & nearest & abs & uniform & nearest & abs \\
\midrule
singlet & 10 & 0.34 & 0.87 & 0.93 & 0.91 & $-0.37$ & 0.00 & 0.00 \\
 & 20 & 0.03 & 0.15 & 0.41 & 0.16 & $-0.06$ & 0.00 & 0.00 \\
 & 50 & 0.00 & 0.00 & 0.01 & 0.00 & 0.00 & 0.00 & 0.00 \\
\midrule
doublet & 10 & 22.43 & 38.93 & 42.06 & 37.66 & $-7.74$ & $+1.00$ & $-0.69$ \\
 & 20 & 8.72 & 17.62 & 18.92 & 14.49 & $-5.13$ & $+0.46$ & $-0.93$ \\
 & 50 & 1.69 & 5.40 & 6.53 & 4.54 & $-2.13$ & $+0.58$ & $-0.28$ \\
\midrule
triplet & 10 & 11.34 & 14.94 & 14.25 & 14.31 & $-1.98$ & $+0.28$ & 0.00 \\
 & 20 & 2.52 & 9.86 & 10.09 & 9.77 & $-1.04$ & $+0.08$ & $-0.03$ \\
 & 50 & 0.31 & 2.15 & 2.67 & 1.33 & $-0.54$ & $+0.24$ & $-0.02$ \\
\bottomrule
\end{tabular}
\end{table}

\section{Energies of the Hydrogen Chains and Polyacenes}\label{section:chainenergies}
\begin{figure}[h]
\centering
\includegraphics[width=\textwidth]{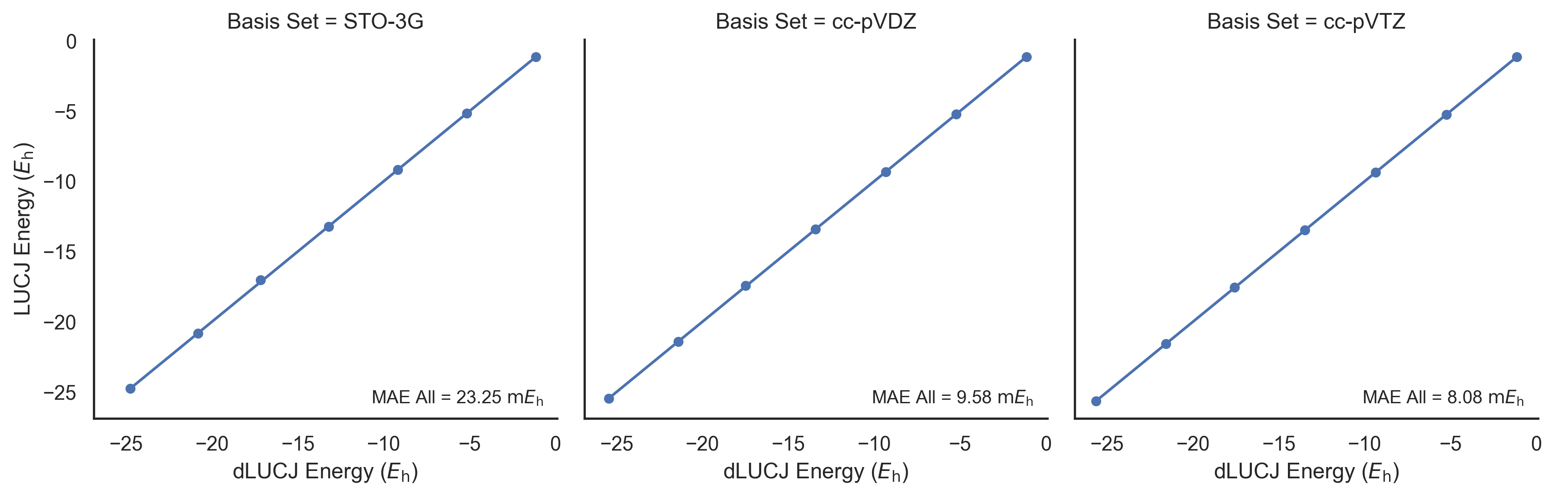}
\caption{\textbf{LUCJ versus dLUCJ Energies for the Hydrogen Chains.}
Parity plot comparing the dLUCJ method (x-axis) against the monolithic LUCJ method (y-axis) for H$_{2}$--H$_{50}$ ($L=1$, $8\times10^{4}$ evaluations) using the STO-3G, cc-pVDZ, and cc-pVTZ basis sets.
The mean absolute errors (MAEs) for each basis set are denoted inside the plots in m$E_{\mathrm{h}}$.}
\label{fig:chains_parity_si}
\end{figure}
{\tiny\setlength{\tabcolsep}{2pt}\setlength{\LTcapwidth}{\textwidth}
\begin{longtable}{llrrrrlll}
\caption{\textbf{Energies of the hydrogen chains and polyacenes.}
Classical energies in $E_{\mathrm{h}}$ (CASCI only where exact diagonalization of the active space is tractable); the asterisk marks the best classical energy $E_{\mathrm{ref}}$, the lowest of the CASCI, HCI and DMRG energies.
$E_{\mathrm{HCI}}$ is the lowest variational HCI energy over the selection thresholds that completed ($5\times10^{-4}$ unmarked, $^{\dagger}10^{-5}$, $^{\ddagger}10^{-6}$), and $E_{\mathrm{DMRG}}$ is the DMRG energy at bond dimension $M=1000$ ($^{\S}M=4000$, $^{\P}M=2000$).
For H$_{34}$, the energies at $M=2000$ lie 6.5, 0.67 and 0.39\,m$E_{\mathrm{h}}$ below those at $M=1000$ in STO-3G, cc-pVDZ and cc-pVTZ, and extrapolating the reverse sweep to zero discarded weight lowers them by a further 8.6, 0.02 and 0.23\,m$E_{\mathrm{h}}$ (Methods).
The deviations from $E_{\mathrm{HCI}}$ and $E_{\mathrm{DMRG}}$ are listed in Table~\ref{tab:chain_refgaps}.
Each LUCJ and dLUCJ entry is $E-E_{\mathrm{ref}}$ in m$E_{\mathrm{h}}$ for the lowest batch energy over all batch counts $n_{\mathrm{b}}$ of the run set, followed in parentheses by the mean $\pm$ standard deviation of the $n_{\mathrm{b}}$ batch energies in the final SQD iteration of that run (omitted where the job log of the run is not available).
All runs use 10 SQD iterations, and the run sets repeated with 20 iterations are listed separately in Table~\ref{tab:chain_energies_20iter}.
SQD is variational only within its own subspace, which need not contain the HF determinant, so an entry can lie at or marginally above HF (LUCJ for H$_{50}$ in cc-pVDZ with $8\times10^{4}$ evaluations, $10^{-6}$\,m$E_{\mathrm{h}}$).
-- marks systems without a monolithic LUCJ circuit.
With $8\times10^{4}$ shots, LUCJ ran on \texttt{ibm\_quebec} except for H$_{2}$, H$_{10}$, H$_{18}$ and undecacene (\texttt{ibm\_pittsburgh}), and dLUCJ on \texttt{ibm\_pittsburgh}.
With $10^{6}$ shots, LUCJ ran on \texttt{ibm\_pittsburgh}, and dLUCJ on \texttt{ibm\_aachen} for H$_{34}$, H$_{42}$, H$_{50}$ and icosacene and on \texttt{ibm\_pittsburgh} otherwise.}
\label{tab:chain_energies}\\
\toprule
System & Basis & $E_{\mathrm{HF}}$ & $E_{\mathrm{CASCI}}$ & $E_{\mathrm{HCI}}$ & $E_{\mathrm{DMRG}}$ & Shots & LUCJ & dLUCJ \\
\midrule
\endfirsthead
\toprule
System & Basis & $E_{\mathrm{HF}}$ & $E_{\mathrm{CASCI}}$ & $E_{\mathrm{HCI}}$ & $E_{\mathrm{DMRG}}$ & Shots & LUCJ & dLUCJ \\
\midrule
\endhead
\bottomrule
\endfoot
H$_{2}$ & STO-3G & $-1.1168$ & $-1.1373^{\ast}$ & $-1.1373$ & $-1.1373$ & $8\times10^{4}$ & 0.0 & 0.0 \\
H$_{2}$ & cc-pVDZ & $-1.1287$ & $-1.1314^{\ast}$ & $-1.1314$ & $-1.1314$ & $8\times10^{4}$ & 0.0 & 0.0 \\
H$_{2}$ & cc-pVTZ & $-1.1330$ & $-1.1344^{\ast}$ & $-1.1344$ & $-1.1344$ & $8\times10^{4}$ & 0.0 & 0.0 \\
H$_{10}$ & STO-3G & $-5.0476$ & $-5.1541^{\ast}$ & $-5.1541^{\ddagger}$ & $-5.1541$ & $8\times10^{4}$ & 0.0 & 0.0 \\
H$_{10}$ & cc-pVDZ & $-5.1872$ & $-5.2201^{\ast}$ & $-5.2201^{\ddagger}$ & $-5.2201$ & $8\times10^{4}$ & 0.0 & 0.0 \\
H$_{10}$ & cc-pVTZ & $-5.2233$ & $-5.2478^{\ast}$ & $-5.2478^{\ddagger}$ & $-5.2478$ & $8\times10^{4}$ & 0.0 & 0.0 \\
H$_{18}$ & STO-3G & $-8.9882$ & -- & $-9.1849^{\ddagger\ast}$ & $-9.1848$ & $8\times10^{4}$ & 0.3 (0.4$\pm$0.0) & 0.4 (0.4$\pm$0.0) \\
H$_{18}$ & cc-pVDZ & $-9.2438$ & -- & $-9.3316^{\ddagger}$ & $-9.3316^{\ast}$ & $8\times10^{4}$ & 0.1 (0.1$\pm$0.0) & 0.1 (0.1$\pm$0.0) \\
H$_{18}$ & cc-pVTZ & $-9.3112$ & -- & $-9.3646^{\ddagger}$ & $-9.3647^{\ast}$ & $8\times10^{4}$ & 0.0 (0.0$\pm$0.0) & 0.0 (0.0$\pm$0.0) \\
H$_{26}$ & STO-3G & $-12.9306$ & -- & $-13.2170^{\dagger\ast}$ & $-13.2159$ & $8\times10^{4}$ & 5.9 (6.0$\pm$0.0) & 5.8 (5.9$\pm$0.0) \\
H$_{26}$ & cc-pVDZ & $-13.2996$ & -- & $-13.4274^{\dagger}$ & $-13.4279^{\ast}$ & $8\times10^{4}$ & 2.5 (2.5$\pm$0.0) & 1.9 (2.0$\pm$0.0) \\
H$_{26}$ & cc-pVTZ & $-13.3983$ & -- & $-13.4827^{\ddagger\ast}$ & $-13.4826$ & $8\times10^{4}$ & 1.2 (1.2$\pm$0.0) & 0.8 (0.8$\pm$0.0) \\
H$_{34}$ & STO-3G & $-16.8734$ & -- & $-17.2015$ & $-17.2481^{\P\ast}$ & $8\times10^{4}$ & 233.2 (234.5$\pm$1.5) & 73.5 (74.8$\pm$1.4) \\
 & & & & & & $10^{6}$ & 53.8 (55.0$\pm$0.8) & 126.2 (129.7$\pm$1.8) \\
H$_{34}$ & cc-pVDZ & $-17.3550$ & -- & $-17.5215^{\dagger}$ & $-17.5238^{\P\ast}$ & $8\times10^{4}$ & 80.9 (83.8$\pm$2.1) & 21.8 (22.0$\pm$0.1) \\
 & & & & & & $10^{6}$ & 29.3 (31.2$\pm$1.6) & 43.0 (44.1$\pm$1.0) \\
H$_{34}$ & cc-pVTZ & $-17.4849$ & -- & $-17.6027^{\ddagger}$ & $-17.6027^{\P\ast}$ & $8\times10^{4}$ & 64.0 (64.3$\pm$0.4) & 16.9 (17.1$\pm$0.2) \\
 & & & & & & $10^{6}$ & 15.1 (15.9$\pm$0.4) & 27.2 (27.4$\pm$0.2) \\
H$_{42}$ & STO-3G & $-20.8163$ & -- & $-21.2037$ & $-21.2604^{\ast}$ & $8\times10^{4}$ & 433.3 (433.3$\pm$0.0) & 436.2 (436.5$\pm$0.5) \\
 & & & & & & $10^{6}$ & 375.9 (378.6$\pm$1.3) & 439.1 (439.1$\pm$0.0) \\
H$_{42}$ & cc-pVDZ & $-21.4102$ & -- & $-21.6135^{\dagger}$ & $-21.6166^{\ast}$ & $8\times10^{4}$ & 203.8 (203.8$\pm$0.0) & 197.5 (197.6$\pm$0.1) \\
 & & & & & & $10^{6}$ & 173.3 (174.0$\pm$0.5) & 197.6 (197.6$\pm$0.0) \\
H$_{42}$ & cc-pVTZ & $-21.5712$ & -- & $-21.7184^{\dagger}$ & $-21.7202^{\ast}$ & $8\times10^{4}$ & 147.9 (147.9$\pm$0.0) & 139.5 (139.7$\pm$0.0) \\
 & & & & & & $10^{6}$ & 135.0 (135.4$\pm$0.7) & 144.5 (144.5$\pm$0.1) \\
H$_{50}$ & STO-3G & $-24.7593$ & -- & $-25.2022$ & $-25.2729^{\ast}$ & $8\times10^{4}$ & 513.6 (513.6$\pm$0.0) & 513.6 (513.6$\pm$0.0) \\
 & & & & & & $10^{6}$ & 511.9 (511.9$\pm$0.0) & 513.5 (513.5$\pm$0.0) \\
H$_{50}$ & cc-pVDZ & $-25.4652$ & -- & $-25.7241^{\dagger}$ & $-25.7286^{\ast}$ & $8\times10^{4}$ & 263.5 (263.5$\pm$0.0) & 262.4 (262.4$\pm$0.0) \\
 & & & & & & $10^{6}$ & 263.1 (263.1$\pm$0.0) & 263.3 (263.3$\pm$0.0) \\
H$_{50}$ & cc-pVTZ & $-25.6574$ & -- & $-25.8058$ & $-25.8366^{\ast}$ & $8\times10^{4}$ & 179.1 (179.1$\pm$0.0) & 178.5 (178.5$\pm$0.0) \\
 & & & & & & $10^{6}$ & 178.1 (178.1$\pm$0.0) & 179.2 (179.2$\pm$0.0) \\
undecacene & STO-3G & $-1735.6400$ & -- & $-1736.1607^{\dagger}$ & $-1736.1677^{\S\ast}$ & $8\times10^{4}$ & 527.0 (527.0$\pm$0.0) & 519.5 (519.7$\pm$0.2) \\
 & & & & & & $10^{6}$ & 517.7 (518.0$\pm$0.3) & 525.1 (525.2$\pm$0.1) \\
dodecacene & STO-3G & $-1886.4144$ & -- & $-1886.9518^{\dagger}$ & $-1886.9634^{\S\ast}$ & $8\times10^{4}$ & 549.0 (549.0$\pm$0.0) & 546.6 (546.6$\pm$0.1) \\
 & & & & & & $10^{6}$ & 533.7 (533.7$\pm$0.0) & 548.2 (548.2$\pm$0.0) \\
icosacene & STO-3G & $-3092.5412$ & -- & $-3093.1377^{\ast}$ & $-3093.0964$ & $8\times10^{4}$ & -- & 596.5 (596.5$\pm$0.0) \\
 & & & & & & $10^{6}$ & -- & 596.5 (596.5$\pm$0.0) \\
henicosacene & STO-3G & $-3243.3133$ & -- & $-3243.9338$ & $-3243.9770^{\ast}$ & $8\times10^{4}$ & -- & 663.6 (663.6$\pm$0.0) \\
 & & & & & & $10^{6}$ & -- & 663.6 (663.6$\pm$0.0) \\
\end{longtable}
}

{\small\setlength{\tabcolsep}{4pt}
\begin{longtable}{lllrrrrrr}
\caption{\textbf{Hydrogen chains and polyacenes against each classical reference.}
$E-E_{\mathrm{X}}$ in m$E_{\mathrm{h}}$ for the run sets of Table~\ref{tab:chain_energies} (lowest batch energy over all $n_{\mathrm{b}}$, 10 SQD iterations), with $E_{\mathrm{X}}$ the best classical energy (the lowest of CASCI, HCI and DMRG), the lowest HCI energy over the selection thresholds, or the DMRG energy (all listed in Table~\ref{tab:chain_energies}).
Negative entries lie below that reference. -- marks systems without a monolithic LUCJ circuit or without that reference.}
\label{tab:chain_refgaps}\\
\toprule
& & & \multicolumn{3}{c}{LUCJ} & \multicolumn{3}{c}{dLUCJ} \\
\cmidrule(lr){4-6}\cmidrule(lr){7-9}
System & Basis & Shots & Best & HCI & DMRG & Best & HCI & DMRG \\
\midrule
\endfirsthead
\toprule
& & & \multicolumn{3}{c}{LUCJ} & \multicolumn{3}{c}{dLUCJ} \\
\cmidrule(lr){4-6}\cmidrule(lr){7-9}
System & Basis & Shots & Best & HCI & DMRG & Best & HCI & DMRG \\
\midrule
\endhead
\bottomrule
\endfoot
H$_{2}$ & STO-3G & $8\times10^{4}$ & 0.0 & 0.0 & 0.0 & 0.0 & 0.0 & 0.0 \\
H$_{2}$ & cc-pVDZ & $8\times10^{4}$ & 0.0 & 0.0 & 0.0 & 0.0 & 0.0 & 0.0 \\
H$_{2}$ & cc-pVTZ & $8\times10^{4}$ & 0.0 & 0.0 & 0.0 & 0.0 & 0.0 & 0.0 \\
H$_{10}$ & STO-3G & $8\times10^{4}$ & 0.0 & 0.0 & 0.0 & 0.0 & 0.0 & 0.0 \\
H$_{10}$ & cc-pVDZ & $8\times10^{4}$ & 0.0 & 0.0 & 0.0 & 0.0 & 0.0 & 0.0 \\
H$_{10}$ & cc-pVTZ & $8\times10^{4}$ & 0.0 & 0.0 & 0.0 & 0.0 & 0.0 & 0.0 \\
H$_{18}$ & STO-3G & $8\times10^{4}$ & 0.3 & 0.3 & 0.2 & 0.4 & 0.4 & 0.2 \\
H$_{18}$ & cc-pVDZ & $8\times10^{4}$ & 0.1 & 0.1 & 0.1 & 0.1 & 0.1 & 0.1 \\
H$_{18}$ & cc-pVTZ & $8\times10^{4}$ & 0.0 & 0.0 & 0.0 & 0.0 & 0.0 & 0.0 \\
H$_{26}$ & STO-3G & $8\times10^{4}$ & 5.9 & 5.9 & 4.8 & 5.8 & 5.8 & 4.7 \\
H$_{26}$ & cc-pVDZ & $8\times10^{4}$ & 2.5 & 2.0 & 2.5 & 1.9 & 1.4 & 1.9 \\
H$_{26}$ & cc-pVTZ & $8\times10^{4}$ & 1.2 & 1.2 & 1.1 & 0.8 & 0.8 & 0.8 \\
H$_{34}$ & STO-3G & $8\times10^{4}$ & 233.2 & 186.6 & 233.2 & 73.5 & 26.9 & 73.5 \\
H$_{34}$ & STO-3G & $10^{6}$ & 53.8 & 7.1 & 53.8 & 126.2 & 79.5 & 126.2 \\
H$_{34}$ & cc-pVDZ & $8\times10^{4}$ & 80.9 & 78.6 & 80.9 & 21.8 & 19.5 & 21.8 \\
H$_{34}$ & cc-pVDZ & $10^{6}$ & 29.3 & 27.0 & 29.3 & 43.0 & 40.7 & 43.0 \\
H$_{34}$ & cc-pVTZ & $8\times10^{4}$ & 64.0 & 64.0 & 64.0 & 16.9 & 16.8 & 16.9 \\
H$_{34}$ & cc-pVTZ & $10^{6}$ & 15.1 & 15.1 & 15.1 & 27.2 & 27.2 & 27.2 \\
H$_{42}$ & STO-3G & $8\times10^{4}$ & 433.3 & 376.6 & 433.3 & 436.2 & 379.5 & 436.2 \\
H$_{42}$ & STO-3G & $10^{6}$ & 375.9 & 319.2 & 375.9 & 439.1 & 382.4 & 439.1 \\
H$_{42}$ & cc-pVDZ & $8\times10^{4}$ & 203.8 & 200.7 & 203.8 & 197.5 & 194.4 & 197.5 \\
H$_{42}$ & cc-pVDZ & $10^{6}$ & 173.3 & 170.2 & 173.3 & 197.6 & 194.5 & 197.6 \\
H$_{42}$ & cc-pVTZ & $8\times10^{4}$ & 147.9 & 146.2 & 147.9 & 139.5 & 137.8 & 139.5 \\
H$_{42}$ & cc-pVTZ & $10^{6}$ & 135.0 & 133.3 & 135.0 & 144.5 & 142.7 & 144.5 \\
H$_{50}$ & STO-3G & $8\times10^{4}$ & 513.6 & 442.9 & 513.6 & 513.6 & 442.9 & 513.6 \\
H$_{50}$ & STO-3G & $10^{6}$ & 511.9 & 441.2 & 511.9 & 513.5 & 442.8 & 513.5 \\
H$_{50}$ & cc-pVDZ & $8\times10^{4}$ & 263.5 & 258.9 & 263.5 & 262.4 & 257.9 & 262.4 \\
H$_{50}$ & cc-pVDZ & $10^{6}$ & 263.1 & 258.6 & 263.1 & 263.3 & 258.8 & 263.3 \\
H$_{50}$ & cc-pVTZ & $8\times10^{4}$ & 179.1 & 148.3 & 179.1 & 178.5 & 147.7 & 178.5 \\
H$_{50}$ & cc-pVTZ & $10^{6}$ & 178.1 & 147.3 & 178.1 & 179.2 & 148.4 & 179.2 \\
undecacene & STO-3G & $8\times10^{4}$ & 527.0 & 520.0 & 527.0 & 519.5 & 512.5 & 519.5 \\
undecacene & STO-3G & $10^{6}$ & 517.7 & 510.7 & 517.7 & 525.1 & 518.1 & 525.1 \\
dodecacene & STO-3G & $8\times10^{4}$ & 549.0 & 537.4 & 549.0 & 546.6 & 535.0 & 546.6 \\
dodecacene & STO-3G & $10^{6}$ & 533.7 & 522.1 & 533.7 & 548.2 & 536.6 & 548.2 \\
icosacene & STO-3G & $8\times10^{4}$ & -- & -- & -- & 596.5 & 596.5 & 555.2 \\
icosacene & STO-3G & $10^{6}$ & -- & -- & -- & 596.5 & 596.5 & 555.2 \\
henicosacene & STO-3G & $8\times10^{4}$ & -- & -- & -- & 663.6 & 620.5 & 663.6 \\
henicosacene & STO-3G & $10^{6}$ & -- & -- & -- & 663.6 & 620.5 & 663.6 \\
\end{longtable}
}

\begin{table}[ht]
\centering
\caption{\textbf{Runs repeated with 20 SQD iterations.}
$E-E_{\mathrm{ref}}$ in m$E_{\mathrm{h}}$ of the lowest batch energy after 10 and after 20 iterations for the run sets that were still improving after 10 iterations, with the mean $\pm$ standard deviation over the $n_{\mathrm{b}}$ batches of the final iteration in parentheses.
These runs are not directly comparable with the 10-iteration runs of Table~\ref{tab:chain_energies}, which reports 10 iterations throughout.
dLUCJ entries marked $^{\mathrm{u}}$ come from the earlier recombination without the per-shot QPD sign.
The reruns from the signed counts for H$_{34}$ in cc-pVDZ with $n_{\mathrm{b}}=25$ and in cc-pVTZ with $n_{\mathrm{b}}=20$ and 25 could not be completed with the available computational resources, so these three entries keep the earlier values.}
\label{tab:chain_energies_20iter}
\scriptsize
\begin{tabular}{lllllrr}
\toprule
System & Basis & Shots & Method & $n_{\mathrm{b}}$ & 10 iterations & 20 iterations \\
\midrule
H$_{34}$ & STO-3G & $10^{6}$ & dLUCJ & 10 & 217.2 & 135.0 (136.0$\pm$1.1) \\
H$_{34}$ & STO-3G & $10^{6}$ & dLUCJ & 15 & 171.4 & 125.8 (126.4$\pm$0.8) \\
H$_{34}$ & STO-3G & $10^{6}$ & dLUCJ & 20 & 168.7 & 110.7 (113.4$\pm$2.6) \\
H$_{34}$ & cc-pVDZ & $10^{6}$ & dLUCJ & 10 & 67.7 & 51.9 (52.0$\pm$0.1) \\
H$_{34}$ & cc-pVDZ & $10^{6}$ & dLUCJ & 15 & 63.0 & 44.7 (44.8$\pm$0.2) \\
H$_{34}$ & cc-pVDZ & $10^{6}$ & dLUCJ & 20 & 59.4 & 38.7 (39.1$\pm$0.4) \\
H$_{34}$ & cc-pVDZ & $10^{6}$ & dLUCJ & 25 & 49.2 & 39.8 (40.1$\pm$0.4)$^{\mathrm{u}}$ \\
H$_{34}$ & cc-pVTZ & $10^{6}$ & dLUCJ & 10 & 36.6 & 28.5 (28.7$\pm$0.2) \\
H$_{34}$ & cc-pVTZ & $10^{6}$ & dLUCJ & 15 & 47.6 & 29.6 (29.9$\pm$0.2) \\
H$_{34}$ & cc-pVTZ & $10^{6}$ & dLUCJ & 20 & 31.1 & 28.4 (28.8$\pm$0.2)$^{\mathrm{u}}$ \\
H$_{34}$ & cc-pVTZ & $10^{6}$ & dLUCJ & 25 & 28.9 & 25.6 (25.9$\pm$0.2)$^{\mathrm{u}}$ \\
H$_{42}$ & STO-3G & $10^{6}$ & LUCJ & 10 & 418.5 & 385.7 (387.2$\pm$1.1) \\
H$_{42}$ & STO-3G & $10^{6}$ & LUCJ & 15 & 407.8 & 347.8 (349.7$\pm$1.4) \\
H$_{42}$ & STO-3G & $10^{6}$ & LUCJ & 20 & 394.5 & 333.9 (339.9$\pm$5.0) \\
H$_{42}$ & STO-3G & $10^{6}$ & LUCJ & 25 & 389.9 & 319.9 (325.3$\pm$2.4) \\
H$_{42}$ & cc-pVDZ & $10^{6}$ & LUCJ & 10 & 198.5 & 177.9 (178.2$\pm$0.4) \\
H$_{42}$ & cc-pVDZ & $10^{6}$ & LUCJ & 15 & 189.1 & 171.2 (171.7$\pm$0.4) \\
H$_{42}$ & cc-pVDZ & $10^{6}$ & LUCJ & 20 & 186.3 & 169.2 (169.4$\pm$0.1) \\
H$_{42}$ & cc-pVDZ & $10^{6}$ & LUCJ & 25 & 175.0 & 150.4 (151.1$\pm$0.5) \\
H$_{42}$ & cc-pVDZ & $10^{6}$ & LUCJ & 30 & 173.3 & 132.7 (132.9$\pm$0.2) \\
H$_{42}$ & cc-pVTZ & $10^{6}$ & LUCJ & 10 & 146.8 & 138.9 (139.0$\pm$0.1) \\
H$_{42}$ & cc-pVTZ & $10^{6}$ & LUCJ & 15 & 140.6 & 133.6 (133.8$\pm$0.2) \\
H$_{42}$ & cc-pVTZ & $10^{6}$ & LUCJ & 20 & 135.0 & 114.5 (115.3$\pm$0.7) \\
H$_{42}$ & cc-pVTZ & $10^{6}$ & LUCJ & 25 & 139.2 & 119.6 (120.1$\pm$0.3) \\
\bottomrule
\end{tabular}
\end{table}

\section{Raw-Count Diagnostics}\label{section:rawcounts}
We analyzed the raw hardware counts of the runs in all three basis sets with $8\times10^{4}$ circuit evaluations (LUCJ on \texttt{ibm\_quebec}, undecacene on \texttt{ibm\_pittsburgh}; dLUCJ on \texttt{ibm\_pittsburgh}) and with $10^{6}$ evaluations (LUCJ on \texttt{ibm\_pittsburgh}; dLUCJ on \texttt{ibm\_aachen} for H$_{34}$--H$_{50}$ and icosacene and on \texttt{ibm\_pittsburgh} for undecacene, dodecacene and henicosacene).
For $N_{\mathrm{MO}}$ spatial orbitals and $N_{\alpha}=N_{\beta}$ electrons per spin sector, a string is \emph{valid} if it has Hamming weight $N_{\alpha}$ in both spin halves; uniformly random strings are valid with probability $[\binom{N_{\mathrm{MO}}}{N_{\alpha}}/2^{N_{\mathrm{MO}}}]^{2}$, which is the \emph{Random} column.
As a diagnostic of the raw samples, we use the excitation level $\ell$ of each valid half-string, defined as the number of electrons in that spin sector that occupy orbitals outside the HF occupied set~\cite{helgaker2013molecular}, and we compare its mean with the value expected for uniformly random strings, $N_{\alpha}(N_{\mathrm{MO}}-N_{\alpha})/N_{\mathrm{MO}}$.
A half-string is a single (double) excitation of the HF determinant if it differs from the HF string by one (two) occupied positions.
There are $N_{\alpha}(N_{\mathrm{MO}}-N_{\alpha})$ single excitations and $\binom{N_{\alpha}}{2}\binom{N_{\mathrm{MO}}-N_{\alpha}}{2}$ same-spin double excitations per spin sector, and the table counts how many appear among the valid strings of both spin halves.
The dLUCJ weights are quasi-probabilities (about half of the weights are negative), so unweighted string coverage is reported.
The column $\ell_{\min}$ is the smallest total excitation level ($\alpha$ plus $\beta$) of a valid sampled determinant with a nonzero weight, i.e.\ the sampled determinant closest to the HF determinant that enters configuration recovery.
For dLUCJ this includes the strings with negative recombined weights, which enter configuration recovery with their absolute values (Section~\ref{section:negativeweights}).
The number in parentheses after $\langle \ell\rangle$ is the standard error of the mean in units of the last digit.
The dLUCJ counts were re-extracted after a correction to the recombination of the two spin-sector samples (the $\alpha$ and $\beta$ half-strings are now paired shot by shot), so the dLUCJ entries differ from those of earlier versions of this table, for example 87 instead of 78 single excitations for the H$_{26}$ STO-3G dLUCJ run on \texttt{ibm\_pittsburgh}.
\begin{table}[h!]
\centering
\caption{\textbf{Diagnostics of the raw hardware counts.}
Valid: fraction of shots with the correct electron number in both spin halves; Random: the same for uniformly random strings; $\langle \ell\rangle$: mean excitation level of the valid strings, against the random-string value, with the standard error of the mean in parentheses; $\ell_{\min}$: total excitation level of the valid determinant with nonzero weight closest to the HF determinant; Single and same-spin double excitations: how many of the single and same-spin double excitations of the HF determinant are present among the valid strings.}
\label{tab:diag}
\tiny
\setlength{\tabcolsep}{1.5pt}
\begin{tabular}{llllrrrrrrr}
\toprule
System & Basis & Shots & Method & Valid (\%) & Random (\%) & $\langle \ell\rangle$ & $\langle \ell\rangle_{\mathrm{rand}}$ & $\ell_{\min}$ & Single exc. & Same-spin double exc. \\
\midrule
H$_{26}$ & STO-3G & $8\times10^{4}$ & LUCJ & 2.54 & 2.40 & 5.884(24) & 6.50 & 5 & 8/169 & 47/6084 \\
H$_{26}$ & STO-3G & $8\times10^{4}$ & dLUCJ & 2.99 & 2.40 & 5.492(24) & 6.50 & 1 & 87/169 & 292/6084 \\
H$_{26}$ & cc-pVDZ & $8\times10^{4}$ & LUCJ & 2.52 & 2.40 & 6.186(22) & 6.50 & 5 & 2/169 & 10/6084 \\
H$_{26}$ & cc-pVDZ & $8\times10^{4}$ & dLUCJ & 2.80 & 2.40 & 5.579(29) & 6.50 & 1 & 111/169 & 296/6084 \\
H$_{26}$ & cc-pVTZ & $8\times10^{4}$ & LUCJ & 2.52 & 2.40 & 6.247(22) & 6.50 & 7 & 2/169 & 11/6084 \\
H$_{26}$ & cc-pVTZ & $8\times10^{4}$ & dLUCJ & 2.82 & 2.40 & 5.333(27) & 6.50 & 0 & 99/169 & 346/6084 \\
H$_{34}$ & STO-3G & $8\times10^{4}$ & LUCJ & 1.85 & 1.85 & 8.459(28) & 8.50 & 10 & 0/289 & 0/18496 \\
H$_{34}$ & STO-3G & $8\times10^{4}$ & dLUCJ & 1.54 & 1.85 & 8.057(28) & 8.50 & 5 & 6/289 & 16/18496 \\
H$_{34}$ & cc-pVDZ & $8\times10^{4}$ & LUCJ & 1.85 & 1.85 & 8.416(28) & 8.50 & 10 & 0/289 & 1/18496 \\
H$_{34}$ & cc-pVDZ & $8\times10^{4}$ & dLUCJ & 2.24 & 1.85 & 7.924(30) & 8.50 & 5 & 11/289 & 25/18496 \\
H$_{34}$ & cc-pVTZ & $8\times10^{4}$ & LUCJ & 1.78 & 1.85 & 8.441(28) & 8.50 & 11 & 0/289 & 0/18496 \\
H$_{34}$ & cc-pVTZ & $8\times10^{4}$ & dLUCJ & 1.90 & 1.85 & 7.900(29) & 8.50 & 6 & 6/289 & 29/18496 \\
H$_{42}$ & STO-3G & $8\times10^{4}$ & LUCJ & 1.47 & 1.50 & 10.480(33) & 10.50 & 14 & 0/441 & 0/44100 \\
H$_{42}$ & STO-3G & $8\times10^{4}$ & dLUCJ & 1.78 & 1.50 & 10.331(30) & 10.50 & 10 & 0/441 & 0/44100 \\
H$_{42}$ & cc-pVDZ & $8\times10^{4}$ & LUCJ & 1.44 & 1.50 & 10.457(34) & 10.50 & 14 & 0/441 & 0/44100 \\
H$_{42}$ & cc-pVDZ & $8\times10^{4}$ & dLUCJ & 1.52 & 1.50 & 10.146(31) & 10.50 & 12 & 0/441 & 0/44100 \\
H$_{42}$ & cc-pVTZ & $8\times10^{4}$ & LUCJ & 1.50 & 1.50 & 10.405(34) & 10.50 & 12 & 0/441 & 0/44100 \\
H$_{42}$ & cc-pVTZ & $8\times10^{4}$ & dLUCJ & 1.65 & 1.50 & 10.309(31) & 10.50 & 10 & 0/441 & 0/44100 \\
H$_{50}$ & STO-3G & $8\times10^{4}$ & LUCJ & 1.27 & 1.26 & 12.492(39) & 12.50 & 16 & 0/625 & 0/90000 \\
H$_{50}$ & STO-3G & $8\times10^{4}$ & dLUCJ & 1.56 & 1.26 & 12.401(34) & 12.50 & 17 & 0/625 & 0/90000 \\
H$_{50}$ & cc-pVDZ & $8\times10^{4}$ & LUCJ & 1.24 & 1.26 & 12.371(40) & 12.50 & 16 & 0/625 & 0/90000 \\
H$_{50}$ & cc-pVDZ & $8\times10^{4}$ & dLUCJ & 1.65 & 1.26 & 12.393(34) & 12.50 & 14 & 0/625 & 0/90000 \\
H$_{50}$ & cc-pVTZ & $8\times10^{4}$ & LUCJ & 1.17 & 1.26 & 12.435(41) & 12.50 & 17 & 0/625 & 0/90000 \\
H$_{50}$ & cc-pVTZ & $8\times10^{4}$ & dLUCJ & 1.46 & 1.26 & 12.336(36) & 12.50 & 16 & 0/625 & 0/90000 \\
undecacene & STO-3G & $8\times10^{4}$ & LUCJ & 1.33 & 1.37 & 11.269(37) & 11.50 & 16 & 0/529 & 0/64009 \\
undecacene & STO-3G & $8\times10^{4}$ & dLUCJ & 1.11 & 1.37 & 11.114(18) & 11.50 & 12 & 0/529 & 0/64009 \\
dodecacene & STO-3G & $8\times10^{4}$ & LUCJ & 1.22 & 1.26 & 12.403(40) & 12.50 & 16 & 0/625 & 0/90000 \\
dodecacene & STO-3G & $8\times10^{4}$ & dLUCJ & 1.24 & 1.26 & 12.106(18) & 12.50 & 15 & 0/625 & 0/90000 \\
icosacene & STO-3G & $8\times10^{4}$ & dLUCJ & 0.64 & 0.77 & 20.230(42) & 20.50 & 31 & 0/1681 & 0/672400 \\
henicosacene & STO-3G & $8\times10^{4}$ & dLUCJ & 0.89 & 0.74 & 21.398(24) & 21.50 & 32 & 0/1849 & 0/815409 \\
\addlinespace
H$_{34}$ & STO-3G & $10^{6}$ & LUCJ & 1.60 & 1.85 & 8.175(8) & 8.50 & 8 & 0/289 & 1/18496 \\
H$_{34}$ & STO-3G & $10^{6}$ & dLUCJ & 1.85 & 1.85 & 8.418(7) & 8.50 & 8 & 2/289 & 6/18496 \\
H$_{34}$ & cc-pVDZ & $10^{6}$ & LUCJ & 1.70 & 1.85 & 8.189(8) & 8.50 & 9 & 0/289 & 0/18496 \\
H$_{34}$ & cc-pVDZ & $10^{6}$ & dLUCJ & 1.72 & 1.85 & 8.389(7) & 8.50 & 8 & 3/289 & 15/18496 \\
H$_{34}$ & cc-pVTZ & $10^{6}$ & LUCJ & 1.69 & 1.85 & 8.141(8) & 8.50 & 8 & 0/289 & 1/18496 \\
H$_{34}$ & cc-pVTZ & $10^{6}$ & dLUCJ & 1.84 & 1.85 & 8.255(7) & 8.50 & 7 & 4/289 & 10/18496 \\
H$_{42}$ & STO-3G & $10^{6}$ & LUCJ & 1.46 & 1.50 & 10.135(10) & 10.50 & 11 & 0/441 & 0/44100 \\
H$_{42}$ & STO-3G & $10^{6}$ & dLUCJ & 1.34 & 1.50 & 10.329(8) & 10.50 & 12 & 0/441 & 0/44100 \\
H$_{42}$ & cc-pVDZ & $10^{6}$ & LUCJ & 1.46 & 1.50 & 10.203(10) & 10.50 & 12 & 0/441 & 0/44100 \\
H$_{42}$ & cc-pVDZ & $10^{6}$ & dLUCJ & 1.53 & 1.50 & 10.485(8) & 10.50 & 11 & 0/441 & 0/44100 \\
H$_{42}$ & cc-pVTZ & $10^{6}$ & LUCJ & 1.42 & 1.50 & 10.099(10) & 10.50 & 11 & 0/441 & 0/44100 \\
H$_{42}$ & cc-pVTZ & $10^{6}$ & dLUCJ & 1.55 & 1.50 & 10.325(8) & 10.50 & 11 & 0/441 & 0/44100 \\
H$_{50}$ & STO-3G & $10^{6}$ & LUCJ & 1.23 & 1.26 & 12.468(11) & 12.50 & 16 & 0/625 & 0/90000 \\
H$_{50}$ & STO-3G & $10^{6}$ & dLUCJ & 1.28 & 1.26 & 12.472(10) & 12.50 & 15 & 0/625 & 0/90000 \\
H$_{50}$ & cc-pVDZ & $10^{6}$ & LUCJ & 1.23 & 1.26 & 12.410(11) & 12.50 & 15 & 0/625 & 0/90000 \\
H$_{50}$ & cc-pVDZ & $10^{6}$ & dLUCJ & 1.31 & 1.26 & 12.469(10) & 12.50 & 13 & 0/625 & 0/90000 \\
H$_{50}$ & cc-pVTZ & $10^{6}$ & LUCJ & 1.22 & 1.26 & 12.457(12) & 12.50 & 13 & 0/625 & 0/90000 \\
H$_{50}$ & cc-pVTZ & $10^{6}$ & dLUCJ & 1.14 & 1.26 & 12.181(10) & 12.50 & 15 & 0/625 & 0/90000 \\
undecacene & STO-3G & $10^{6}$ & LUCJ & 1.33 & 1.37 & 11.351(11) & 11.50 & 14 & 0/529 & 0/64009 \\
undecacene & STO-3G & $10^{6}$ & dLUCJ & 1.33 & 1.37 & 11.482(5) & 11.50 & 12 & 0/529 & 0/64009 \\
dodecacene & STO-3G & $10^{6}$ & LUCJ & 1.22 & 1.26 & 12.437(12) & 12.50 & 14 & 0/625 & 0/90000 \\
dodecacene & STO-3G & $10^{6}$ & dLUCJ & 1.23 & 1.26 & 12.457(5) & 12.50 & 14 & 0/625 & 0/90000 \\
icosacene & STO-3G & $10^{6}$ & dLUCJ & 0.55 & 0.77 & 19.920(14) & 20.50 & 27 & 0/1681 & 0/672400 \\
henicosacene & STO-3G & $10^{6}$ & dLUCJ & 0.74 & 0.74 & 21.436(7) & 21.50 & 29 & 0/1849 & 0/815409 \\
\bottomrule
\end{tabular}
\end{table}

Table~\ref{tab:sector_diag} splits these diagnostics by spin sector for the systems in which both methods ran on \texttt{ibm\_pittsburgh} with $8\times10^{4}$ evaluations.
It counts every measured shot of each sector without weights, for dLUCJ directly from the raw registers of the two half-circuits, so it does not depend on the recombination of the two halves.
At H$_{34}$, the valid $\alpha$ and $\beta$ strings of dLUCJ both lie closer to the HF determinant than those of LUCJ in every basis set, although the per-sector ESPs evaluated with the median error rates are similar for the two methods (Table~\ref{tab:qpu_calibration}).
With the calibrated error of each individual gate, the ESPs differ (Table~\ref{tab:esp_pergate}).

\begin{table}[ht]
\centering
\caption{\textbf{Raw-count diagnostics by spin sector.}
Valid: fraction of the measured $\alpha$ ($\beta$) strings with the correct number of electrons in that sector, and Random: the same for uniformly random strings.
$\langle \ell\rangle$: mean excitation level of the valid $\alpha$ ($\beta$) strings, with the standard error in units of the last digit in parentheses, against the value for uniformly random strings.
All runs used $8\times10^{4}$ evaluations on \texttt{ibm\_pittsburgh}.
Both methods are counted per measured shot and without weights: for LUCJ, the $\alpha$ and $\beta$ halves of every shot of the monolithic circuit, and for dLUCJ, every shot of the $\alpha$ and of the $\beta$ half-circuit over all QPD subexperiments ($\kappa^{2}$ times as many shots), taken from the raw registers returned by the device, so the quasi-probability signs and coefficients, which weight the strings only after recombination, do not enter.
The low Valid$_{\alpha}$ of the three H$_{18}$ LUCJ runs reflects their qubit layout, which placed the $\alpha$ register on qubit 57 of \texttt{ibm\_pittsburgh}.
In the calibrations in effect during these runs, the CZ gates from qubit 57 to qubits 67 and 47 had errors of 1 and 0.148 (device median 0.0015) and carried 66 of the 1018--1044 two-qubit gates of each circuit, whereas the dLUCJ runs did not use qubit 57.}
\label{tab:sector_diag}
\small
\setlength{\tabcolsep}{3pt}
\begin{tabular}{lllrrrrrr}
\toprule
System & Basis & Method & Valid$_{\alpha}$ (\%) & Valid$_{\beta}$ (\%) & Random (\%) & $\langle \ell\rangle_{\alpha}$ & $\langle \ell\rangle_{\beta}$ & $\langle \ell\rangle_{\mathrm{rand}}$ \\
\midrule
H$_{10}$ & STO-3G & LUCJ & 65.15 & 59.56 & 24.61 & 0.311(3) & 0.382(4) & 2.50 \\
H$_{10}$ & STO-3G & dLUCJ & 59.44 & 60.48 & 24.61 & 0.819(3) & 0.820(3) & 2.50 \\
H$_{10}$ & cc-pVDZ & LUCJ & 63.43 & 61.50 & 24.61 & 0.384(3) & 0.335(3) & 2.50 \\
H$_{10}$ & cc-pVDZ & dLUCJ & 58.45 & 58.01 & 24.61 & 0.760(3) & 0.818(3) & 2.50 \\
H$_{10}$ & cc-pVTZ & LUCJ & 64.54 & 60.63 & 24.61 & 0.338(3) & 0.352(4) & 2.50 \\
H$_{10}$ & cc-pVTZ & dLUCJ & 58.04 & 58.48 & 24.61 & 0.800(3) & 0.764(3) & 2.50 \\
H$_{18}$ & STO-3G & LUCJ & 17.42 & 31.06 & 18.55 & 4.097(9) & 2.021(12) & 4.50 \\
H$_{18}$ & STO-3G & dLUCJ & 25.08 & 25.05 & 18.55 & 2.966(12) & 2.955(12) & 4.50 \\
H$_{18}$ & cc-pVDZ & LUCJ & 17.11 & 30.85 & 18.55 & 4.151(9) & 2.148(12) & 4.50 \\
H$_{18}$ & cc-pVDZ & dLUCJ & 24.11 & 24.31 & 18.55 & 3.091(12) & 3.088(12) & 4.50 \\
H$_{18}$ & cc-pVTZ & LUCJ & 17.32 & 31.91 & 18.55 & 4.163(9) & 1.914(12) & 4.50 \\
H$_{18}$ & cc-pVTZ & dLUCJ & 25.25 & 25.24 & 18.55 & 2.715(12) & 2.628(12) & 4.50 \\
H$_{34}$ & STO-3G & LUCJ & 13.71 & 12.77 & 13.58 & 8.301(14) & 8.360(15) & 8.50 \\
H$_{34}$ & STO-3G & dLUCJ & 13.82 & 13.91 & 13.58 & 8.034(15) & 8.049(14) & 8.50 \\
H$_{34}$ & cc-pVDZ & LUCJ & 13.75 & 12.94 & 13.58 & 8.319(14) & 8.303(15) & 8.50 \\
H$_{34}$ & cc-pVDZ & dLUCJ & 14.21 & 14.17 & 13.58 & 7.875(16) & 7.911(16) & 8.50 \\
H$_{34}$ & cc-pVTZ & LUCJ & 13.82 & 12.67 & 13.58 & 8.352(14) & 8.264(15) & 8.50 \\
H$_{34}$ & cc-pVTZ & dLUCJ & 14.29 & 14.04 & 13.58 & 7.903(15) & 7.841(16) & 8.50 \\
\bottomrule
\end{tabular}
\end{table}

At H$_{34}$, the valid LUCJ strings contain none of the 289 single excitations and at most one of the 18{,}496 same-spin double excitations of the HF determinant, yet LUCJ still recovers \Hthreefourblo--\Hthreefourbhi\% of the correlation energy across the three basis sets (Results), whereas the same number of random bitstrings restricted to the correct electron numbers recovers less than 0.01\% (Table~\ref{tab:random_chains}).
Information about the strings with occupation numbers close to the HF reference therefore likely reaches the subspace through the hardware strings with the wrong electron number, which configuration recovery corrects, rather than through the valid samples directly.
The control matched to this pathway, uniformly random $2N_{\mathrm{MO}}$-bit strings, which like the hardware samples mostly carry the wrong electron numbers, recovers 25--28\% of the correlation energy at H$_{34}$ in STO-3G against 31--38\% from the hardware at the same $n_{\mathrm{b}}$ (Table~\ref{tab:uniform_chains}), so most of the LUCJ recovery at H$_{34}$ with $8\times10^{4}$ evaluations comes from configuration recovery itself.
This analysis covers STO-3G, for which the uniform control has been run.

\section{Random-Bitstring Control for the Hydrogen Chains and Polyacenes}\label{section:randomchains}
We replaced the hardware bitstrings of each chain and polyacene run by as many random bitstrings as the run has shots, drawn uniformly from the strings with the correct numbers of $\alpha$ and $\beta$ electrons (unlike the diatomic control of Section~\ref{section:diatomiccontrol}, which draws uniformly from all $2N_{\mathrm{MO}}$-bit strings), and processed them with identical SQD settings, including the number of batches $n_{\mathrm{b}}$ and configuration recovery.
Unlike for the diatomics, the random samples return the HF energy to within 0.7\% of the correlation energy at H$_{26}$ and within 0.01\% at H$_{34}$ and for the polyacenes.
Because these strings never have the wrong electron number, this control does not test the configuration-recovery pathway that acts on the roughly 98\% of hardware shots with the wrong electron number.
We therefore also processed uniformly random $2N_{\mathrm{MO}}$-bit strings, as for the diatomics, with the same number of shots and identical settings for H$_{34}$ (LUCJ, $8\times10^{4}$ evaluations) and H$_{42}$ (LUCJ, $10^{6}$ evaluations) in STO-3G (Table~\ref{tab:uniform_chains}).
At H$_{34}$ this matched control recovers 25--28\% of the correlation energy, close to the 31--38\% of the hardware samples, whereas at H$_{42}$ it recovers 1.3--2.7\% against 5.8--11.2\%, so with $10^{6}$ evaluations at H$_{42}$ the hardware samples recover clearly more than the uniform strings, while at H$_{34}$ with $8\times10^{4}$ evaluations most of the LUCJ recovery comes from configuration recovery.
\citet{vanrossum2026improved} showed that uniformly random sampling can match SQD unless the number of diagonalized determinants is held fixed, so Table~\ref{tab:uniform_chains} also lists the number of determinants diagonalized in the lowest-energy batch of each run.
The hardware samples lead RAMPS to larger subspaces than the uniform strings, by a factor of 1.7--1.8 at H$_{34}$ and \uniDimRatioLo--\uniDimRatioHi\ at H$_{42}$, so these controls are not matched in diagonalized dimension, and part of the hardware gain may come from the larger subspace.
\begin{table}[ht]
\centering
\caption{\textbf{Hardware versus random bitstrings.}
Fraction of the correlation energy, $100\,(E_{\mathrm{HF}}-E)/(E_{\mathrm{HF}}-E_{\mathrm{ref}})$, recovered from the hardware samples and from the same number of random bitstrings with the correct electron numbers, processed identically (same $n_{\mathrm{b}}$).
For each run set the hardware run with the lowest energy among those with a paired random run is shown, using the same 10-iteration runs as Table~\ref{tab:chain_energies}.
The hardware fraction therefore equals the one of Table~\ref{tab:chain_energies} unless the lowest-energy run of that table has no random counterpart yet.}
\label{tab:random_chains}
\scriptsize
\begin{tabular}{llllrrr}
\toprule
System & Basis & Shots & Method & $n_{\mathrm{b}}$ & Hardware (\%) & Random (\%) \\
\midrule
H$_{26}$ & STO-3G & $8\times10^{4}$ & LUCJ & 20 & 97.9 & 0.13 \\
H$_{26}$ & STO-3G & $8\times10^{4}$ & dLUCJ & 20 & 98.0 & 0.13 \\
H$_{26}$ & cc-pVDZ & $8\times10^{4}$ & LUCJ & 20 & 98.1 & 0.24 \\
H$_{26}$ & cc-pVDZ & $8\times10^{4}$ & dLUCJ & 20 & 98.5 & 0.24 \\
H$_{26}$ & cc-pVTZ & $8\times10^{4}$ & LUCJ & 15 & 98.6 & 0.70 \\
H$_{26}$ & cc-pVTZ & $8\times10^{4}$ & dLUCJ & 20 & 99.0 & 0.70 \\
H$_{34}$ & STO-3G & $8\times10^{4}$ & LUCJ & 20 & 37.8 & 0.00 \\
H$_{34}$ & STO-3G & $8\times10^{4}$ & dLUCJ & 20 & 80.4 & 0.00 \\
H$_{34}$ & STO-3G & $10^{6}$ & LUCJ & 30 & 85.7 & 0.00 \\
H$_{34}$ & STO-3G & $10^{6}$ & dLUCJ & 30 & 66.3 & 0.00 \\
H$_{34}$ & cc-pVDZ & $8\times10^{4}$ & LUCJ & 15 & 52.0 & 0.00 \\
H$_{34}$ & cc-pVDZ & $8\times10^{4}$ & dLUCJ & 20 & 87.1 & 0.00 \\
H$_{34}$ & cc-pVDZ & $10^{6}$ & LUCJ & 30 & 82.6 & 0.00 \\
H$_{34}$ & cc-pVDZ & $10^{6}$ & dLUCJ & 30 & 74.5 & 0.00 \\
H$_{34}$ & cc-pVTZ & $8\times10^{4}$ & LUCJ & 10 & 45.7 & 0.00 \\
H$_{34}$ & cc-pVTZ & $8\times10^{4}$ & dLUCJ & 20 & 85.7 & 0.00 \\
H$_{34}$ & cc-pVTZ & $10^{6}$ & LUCJ & 30 & 87.2 & 0.01 \\
H$_{34}$ & cc-pVTZ & $10^{6}$ & dLUCJ & 30 & 76.9 & 0.01 \\
H$_{42}$ & STO-3G & $10^{6}$ & LUCJ & 20 & 11.2 & 0.00 \\
undecacene & STO-3G & $8\times10^{4}$ & LUCJ & 20 & 0.1 & 0.00 \\
undecacene & STO-3G & $8\times10^{4}$ & dLUCJ & 20 & 1.6 & 0.00 \\
undecacene & STO-3G & $10^{6}$ & LUCJ & 25 & 1.9 & 0.00 \\
undecacene & STO-3G & $10^{6}$ & dLUCJ & 15 & 0.5 & 0.00 \\
dodecacene & STO-3G & $8\times10^{4}$ & LUCJ & 20 & 0.0 & 0.00 \\
dodecacene & STO-3G & $8\times10^{4}$ & dLUCJ & 20 & 0.5 & 0.00 \\
dodecacene & STO-3G & $10^{6}$ & LUCJ & 10 & 2.8 & 0.00 \\
dodecacene & STO-3G & $10^{6}$ & dLUCJ & 10 & 0.2 & 0.00 \\
\bottomrule
\end{tabular}
\end{table}

\begin{table}[ht]
\centering
\caption{\textbf{Hardware versus uniformly random bitstrings.}
Fraction of the correlation energy, $100\,(E_{\mathrm{HF}}-E)/(E_{\mathrm{HF}}-E_{\mathrm{ref}})$, recovered by LUCJ in STO-3G from the hardware samples and from the same number of uniformly random $2N_{\mathrm{MO}}$-bit strings, which like the hardware samples mostly have the wrong electron numbers, processed identically (same $n_{\mathrm{b}}$, 10 iterations).
$d_{\mathrm{hw}}$, $d_{\mathrm{unif}}$: number of determinants that RAMPS selected for diagonalization in the lowest-energy batch of the final iteration, from the job logs.}
\label{tab:uniform_chains}
\footnotesize
\begin{tabular}{lllrrrrr}
\toprule
System & Shots & Device & $n_{\mathrm{b}}$ & Hardware (\%) & Uniform random (\%) & $d_{\mathrm{hw}}$ & $d_{\mathrm{unif}}$ \\
\midrule
H$_{34}$ & $8\times10^{4}$ & \texttt{ibm\_quebec} & 10 & 30.6 & 26.9 & 278{,}188 & 166{,}969 \\
H$_{34}$ & $8\times10^{4}$ & \texttt{ibm\_quebec} & 15 & 34.9 & 27.7 & 350{,}075 & 202{,}626 \\
H$_{34}$ & $8\times10^{4}$ & \texttt{ibm\_quebec} & 20 & 37.8 & 25.0 & 415{,}316 & 232{,}366 \\
H$_{42}$ & $10^{6}$ & \texttt{ibm\_pittsburgh} & 10 & 5.8 & 1.3 & 13{,}015 & 2{,}146 \\
H$_{42}$ & $10^{6}$ & \texttt{ibm\_pittsburgh} & 15 & 8.2 & 2.2 & 28{,}897 & 3{,}967 \\
H$_{42}$ & $10^{6}$ & \texttt{ibm\_pittsburgh} & 20 & 11.2 & 2.7 & 48{,}618 & 7{,}402 \\
\bottomrule
\end{tabular}
\end{table}

\begin{table}[ht]
\centering
\caption{\textbf{H$_{34}$ LUCJ on the dLUCJ device.}
Fraction of the correlation energy, $100\,(E_{\mathrm{HF}}-E)/(E_{\mathrm{HF}}-E_{\mathrm{ref}})$, recovered with $8\times10^{4}$ evaluations by LUCJ on \texttt{ibm\_quebec}, by the LUCJ rerun on \texttt{ibm\_pittsburgh}, and by dLUCJ on \texttt{ibm\_pittsburgh}, for each number of batches $n_{\mathrm{b}}$ (10 SQD iterations).
The LUCJ entries in Table~\ref{tab:chain_energies} are the \texttt{ibm\_quebec} runs.
The ranges quoted in the main text take the best value over $n_{\mathrm{b}}$ in each basis set (\HthreefourBestLSto, \HthreefourBestLDz\ and \HthreefourBestLTz\% for LUCJ on \texttt{ibm\_quebec}, \HthreefourBestPSto, \HthreefourBestPDz\ and \HthreefourBestPTz\% for the rerun and \HthreefourBestDSto, \HthreefourBestDDz\ and \HthreefourBestDTz\% for dLUCJ).
Repeating the post-processing changed the lowest energy by \repTenLo--\repTenHi\,m$E_{\mathrm{h}}$ (\repTenPpLo--\repTenPpHi\ percentage points) for the six run sets with $n_{\mathrm{b}}=10$ and by \repFifA\ and \repFifB\,m$E_{\mathrm{h}}$ (\repFifPpA\ and \repFifPpB\ points) for the \texttt{ibm\_quebec} LUCJ run sets with $n_{\mathrm{b}}=15$ in STO-3G and cc-pVDZ, so single entries are uncertain by up to this amount.}
\label{tab:h34_samedevice}
\small
\begin{tabular}{lrrrr}
\toprule
Basis & $n_{\mathrm{b}}$ & LUCJ, \texttt{ibm\_quebec} & LUCJ, \texttt{ibm\_pittsburgh} & dLUCJ, \texttt{ibm\_pittsburgh} \\
\midrule
STO-3G & 10 & 30.6 & 46.7 & 76.7 \\
 & 15 & 34.9 & 47.5 & 77.9 \\
 & 20 & 37.8 & 49.0 & 80.4 \\
cc-pVDZ & 10 & 44.5 & 45.6 & 84.8 \\
 & 15 & 52.0 & 49.9 & 86.1 \\
 & 20 & 47.4 & 49.9 & 87.1 \\
cc-pVTZ & 10 & 45.7 & 54.4 & 85.5 \\
 & 15 & 35.1 & 55.2 & 85.4 \\
 & 20 & 43.4 & 60.9 & 85.7 \\
\bottomrule
\end{tabular}
\end{table}

\section{Runtime Break-Even of Gate Teleportation}\label{section:teleportation}
Gupta et al.~\cite{gupta2025gate} compare gate teleportation with circuit cutting for $N$ CNOT gates between two processors.
Cutting the gates multiplies the number of shots by about $9^{N}$, whereas the time needed to generate the $N$ Bell pairs of the teleported gates scales as $1/\eta^{2N}$, where $\eta$ is the microwave-to-optical transducer efficiency of their link.
Setting the two equal gives their approximate runtime break-even, $\eta>0.33$~\cite{gupta2025gate}.
The same comparison applies to the $n_{\mathrm{cut}}$ controlled-phase gates cut in dLUCJ if $9^{N}$ is replaced by the sampling overhead $\kappa^{2}=\prod_{j}(1+2|\sin(\theta_{j}/2)|)^{2}$ (Methods of the main text)~\cite{mitarai_constructing_2021,piveteau_circuit_2024} and the factor $\eta^{-2}$ per Bell pair by $1/p_{\mathrm{tel}}$, where $p_{\mathrm{tel}}$ is the probability that one attempt to generate a Bell pair succeeds.
Teleportation then needs fewer Bell-pair attempts than cutting needs additional shots when $p_{\mathrm{tel}}^{-n_{\mathrm{cut}}}<\kappa^{2}$, that is, when
\begin{equation}
    p_{\mathrm{tel}}>p^{\ast}_{\mathrm{tel}}=\kappa^{-2/n_{\mathrm{cut}}}.
    \label{eq:ptel}
\end{equation}
For CZ or CNOT gates ($\theta=\pi$), each cut contributes a factor $\gamma_{\mathrm{LO}}(\mathrm{CZ})^{2}=\gamma_{\mathrm{LO}}(\mathrm{CNOT})^{2}=9$ to $\kappa^{2}$~\cite{piveteau_circuit_2024} and Eq.~\ref{eq:ptel} reduces to the condition of \citet{gupta2025gate}.
Table~\ref{tab:chain_circuits} lists $p^{\ast}_{\mathrm{tel}}$ for every chain and polyacene run.
Because the coupled-cluster angles are small, each cut contributes little to $\kappa^{2}$, and $p^{\ast}_{\mathrm{tel}}$ lies between \ptelChainLo\ and \ptelChainHi\ for H$_{26}$--H$_{50}$ and between \ptelAceneLo\ and \ptelAceneHi\ for the polyacenes.
For these circuits, teleportation is therefore faster than cutting only if nearly every Bell-pair attempt succeeds.
This comparison concerns runtime only and does not include the infidelity of the Bell pairs, which \citet{gupta2025gate} treats by simulation, nor the latency of the classical corrections of the teleported gates and the classical post-processing of the cut circuits.

\section{Device Calibration of the Hardware Runs}\label{section:qpucalibration}
Table~\ref{tab:qpu_calibration} lists, for every hardware run of the hydrogen chains and polyacenes, the size of the executed circuit next to the error rates of the device at the time of execution.
The calibration is the backend calibration in effect when the job ran, retrieved from the IBM Quantum platform with the job identifiers, and the error rates and coherence times are restricted to the physical qubits and CZ couplers that the transpiled circuit actually used.
The last column of Table~\ref{tab:qpu_calibration} is the estimated success probability, ESP$=\prod_{i}(1-\epsilon_{i})$, of Nishio et al.~\cite{nishio_extracting_2020}, the probability that none of the gates and measurements of a circuit fails if each fails independently with its calibrated error rate $\epsilon_{i}$.
We evaluate it with the median CZ, $\sqrt{X}$ and readout errors of the row and the gate counts of the transpiled circuit, and assign the $\sqrt{X}$ error to the $X$ gates.
Layer fidelity~\cite{mckay_benchmarking_2023} is built in the same way, as a product of the process fidelities of the individual gates of a layer, which is exact only in the absence of crosstalk.
ESP is an approximation that does not account for crosstalk, idle errors or calibration drift, and in \citet{nishio_extracting_2020} it identified the better of two circuits on hardware only about two-thirds of the time.
For dLUCJ, the ESP refers to one spin-sector half-circuit.
SQD builds its candidate determinants from the distinct $\alpha$ and $\beta$ half-strings of a batch, so a determinant combines half-strings from different shots, and the relevant probability is that the string of one spin sector is error-free.
The last two columns therefore give, for each sector, the ESP of the gates and measurements that can corrupt its string, which for LUCJ are those in the backward light cone of the measurements of that sector.
At H$_{34}$ in STO-3G on \texttt{ibm\_pittsburgh}, this light cone contains 2{,}567 ($\alpha$) and 2{,}599 ($\beta$) of the 3{,}728 CZ gates of the LUCJ circuit, and the per-sector ESP of LUCJ from the median error rates ($4.7\times10^{-3}$ and $4.4\times10^{-3}$) equals that of a dLUCJ half-circuit ($4.5\times10^{-3}$).

The median error rates hide single couplers and qubits that perform much worse than the rest.
Table~\ref{tab:esp_pergate} therefore compares the ESP from the medians with the ESP evaluated gate by gate, with the calibrated error of the coupler or qubit that each gate or measurement acts on, for the systems in which both methods ran on \texttt{ibm\_pittsburgh} with $8\times10^{4}$ evaluations.
At H$_{34}$, the monolithic circuits use the couplers 56--63 and 135--139, whose reported CZ error is 1, and the couplers 57--67 and 47--57, with errors of 0.050 and 0.035, whereas no coupler of the half-circuits has an error above 0.003.
A single gate with an error of 1 makes the product zero, so these gates are counted separately and left out of the product.
The gate-by-gate ESP is higher for dLUCJ in every row, in line with the strings of dLUCJ lying closer to the HF determinant at H$_{34}$ and in the $\alpha$ sector of H$_{18}$ (Table~\ref{tab:sector_diag}).
At H$_{10}$ and in the $\beta$ sector of H$_{18}$, however, the LUCJ strings lie closer to the HF determinant, so the ESP alone does not determine the quality of the strings.

{\tiny\setlength{\tabcolsep}{3pt}\setlength{\LTcapwidth}{\textwidth}
\begin{longtable}{llllllrrrrrrrrrr}
\caption{\textbf{Circuit size and device calibration of every hardware run.}
$N_{\mathrm{2q}}$ and $D_{\mathrm{2q}}$: two-qubit (CZ) gate count and depth of the transpiled circuit; for dLUCJ, of one half-circuit, i.e.\ of each executed subexperiment.
Error rates and coherence times are the medians over the physical qubits (readout, $\epsilon_{\mathrm{1q}}$ of $\sqrt{X}$, $T_1$, $T_2$) and the CZ couplers ($\epsilon_{\mathrm{2q}}$) used by the circuit, from the backend calibration in effect when the job ran (taken 6\,min to 3\,h before execution).
ESP: estimated success probability $\prod_i(1-\epsilon_i)$ over the CZ gates, single-qubit gates ($\sqrt{X}$ and $X$, both with $\epsilon_{\mathrm{1q}}$) and measurements of the circuit, evaluated with the median error rates of the row; for dLUCJ, of one half-circuit.
ESP$_{\alpha}$, ESP$_{\beta}$: ESP of the gates and measurements that can corrupt the $\alpha$ ($\beta$) string, that is, for dLUCJ of the $\alpha$ ($\beta$) half-circuit and for LUCJ of the gates in the backward light cone of the $\alpha$ ($\beta$) measurements of the transpiled circuit, evaluated with the same median error rates.
Where the gate counts of the $\beta$ half-circuit were not saved, the $\alpha$ value is used for both, because for closed shells the two halves are the same circuit up to layout.
The calibration of the H$_{26}$ STO-3G LUCJ run on \texttt{ibm\_quebec} is not available, because its job identifier is not returned by any of the IBM Quantum accounts used in this work, so the date of the run is unknown.}
\label{tab:qpu_calibration}\\
\toprule
System & Basis & Shots & Method & Backend & Date & $N_{\mathrm{2q}}$ & $D_{\mathrm{2q}}$ & $\epsilon_{\mathrm{2q}}$ & $\epsilon_{\mathrm{1q}}$ & $\epsilon_{\mathrm{ro}}$ & $T_1$ & $T_2$ & ESP & ESP$_{\alpha}$ & ESP$_{\beta}$ \\
 & & & & & & & & ($10^{-3}$) & ($10^{-4}$) & ($10^{-3}$) & ($\mu$s) & ($\mu$s) & & & \\
\midrule
\endfirsthead
\toprule
System & Basis & Shots & Method & Backend & Date & $N_{\mathrm{2q}}$ & $D_{\mathrm{2q}}$ & $\epsilon_{\mathrm{2q}}$ & $\epsilon_{\mathrm{1q}}$ & $\epsilon_{\mathrm{ro}}$ & $T_1$ & $T_2$ & ESP & ESP$_{\alpha}$ & ESP$_{\beta}$ \\
 & & & & & & & & ($10^{-3}$) & ($10^{-4}$) & ($10^{-3}$) & ($\mu$s) & ($\mu$s) & & & \\
\midrule
\endhead
\bottomrule
\endfoot
H$_{2}$ & STO-3G & $8\times10^{4}$ & LUCJ & \texttt{pittsburgh} & 2026-08-27 & 18 & 11 & 1.10 & 2.3 & 2.4 & 274 & 338 & 0.96 & 0.97 & 0.97 \\
H$_{2}$ & STO-3G & $8\times10^{4}$ & dLUCJ & \texttt{pittsburgh} & 2026-08-26 & 2 & 2 & 1.05 & 1.8 & 2.6 & 296 & 287 & 0.99 & 0.99 & 0.99 \\
H$_{2}$ & cc-pVDZ & $8\times10^{4}$ & LUCJ & \texttt{pittsburgh} & 2026-08-27 & 18 & 13 & 1.20 & 2.5 & 2.2 & 309 & 264 & 0.96 & 0.97 & 0.97 \\
H$_{2}$ & cc-pVDZ & $8\times10^{4}$ & dLUCJ & \texttt{pittsburgh} & 2026-08-26 & 2 & 2 & 1.05 & 1.8 & 2.6 & 296 & 287 & 0.99 & 0.99 & 0.99 \\
H$_{2}$ & cc-pVTZ & $8\times10^{4}$ & LUCJ & \texttt{pittsburgh} & 2026-08-27 & 18 & 11 & 1.20 & 2.5 & 2.2 & 309 & 264 & 0.96 & 0.97 & 0.97 \\
H$_{2}$ & cc-pVTZ & $8\times10^{4}$ & dLUCJ & \texttt{pittsburgh} & 2026-08-26 & 2 & 2 & 1.05 & 1.8 & 2.6 & 296 & 287 & 0.99 & 0.99 & 0.99 \\
H$_{10}$ & STO-3G & $8\times10^{4}$ & LUCJ & \texttt{pittsburgh} & 2026-08-27 & 340 & 58 & 1.40 & 2.1 & 3.5 & 309 & 292 & 0.47 & 0.59 & 0.60 \\
H$_{10}$ & STO-3G & $8\times10^{4}$ & dLUCJ & \texttt{pittsburgh} & 2026-08-26 & 247 & 69 & 0.95 & 1.7 & 4.3 & 324 & 345 & 0.69 & 0.69 & 0.69 \\
H$_{10}$ & cc-pVDZ & $8\times10^{4}$ & LUCJ & \texttt{pittsburgh} & 2026-08-27 & 340 & 58 & 1.40 & 2.1 & 3.5 & 309 & 292 & 0.47 & 0.59 & 0.60 \\
H$_{10}$ & cc-pVDZ & $8\times10^{4}$ & dLUCJ & \texttt{pittsburgh} & 2026-08-26 & 258 & 70 & 0.95 & 1.7 & 4.3 & 324 & 345 & 0.67 & 0.67 & 0.67 \\
H$_{10}$ & cc-pVTZ & $8\times10^{4}$ & LUCJ & \texttt{pittsburgh} & 2026-08-27 & 340 & 58 & 1.40 & 2.1 & 3.5 & 309 & 292 & 0.47 & 0.59 & 0.60 \\
H$_{10}$ & cc-pVTZ & $8\times10^{4}$ & dLUCJ & \texttt{pittsburgh} & 2026-08-26 & 254 & 74 & 0.95 & 1.7 & 4.3 & 324 & 345 & 0.67 & 0.67 & 0.67 \\
H$_{18}$ & STO-3G & $8\times10^{4}$ & LUCJ & \texttt{pittsburgh} & 2026-08-27 & 1044 & 98 & 1.40 & 2.2 & 4.4 & 317 & 285 & $9.7\times10^{-2}$ & 0.21 & 0.21 \\
H$_{18}$ & STO-3G & $8\times10^{4}$ & dLUCJ & \texttt{pittsburgh} & 2026-08-26 & 847 & 133 & 1.19 & 1.8 & 4.3 & 313 & 321 & 0.22 & 0.22 & 0.22 \\
H$_{18}$ & cc-pVDZ & $8\times10^{4}$ & LUCJ & \texttt{pittsburgh} & 2026-08-27 & 1044 & 98 & 1.40 & 2.2 & 4.4 & 317 & 285 & $9.6\times10^{-2}$ & 0.21 & 0.21 \\
H$_{18}$ & cc-pVDZ & $8\times10^{4}$ & dLUCJ & \texttt{pittsburgh} & 2026-08-26 & 866 & 138 & 1.19 & 1.8 & 4.3 & 313 & 321 & 0.22 & 0.22 & 0.22 \\
H$_{18}$ & cc-pVTZ & $8\times10^{4}$ & LUCJ & \texttt{pittsburgh} & 2026-08-27 & 1018 & 90 & 1.38 & 2.2 & 4.4 & 319 & 289 & 0.10 & 0.23 & 0.23 \\
H$_{18}$ & cc-pVTZ & $8\times10^{4}$ & dLUCJ & \texttt{pittsburgh} & 2026-08-26 & 881 & 119 & 1.19 & 1.8 & 4.3 & 313 & 321 & 0.21 & 0.21 & 0.21 \\
H$_{26}$ & STO-3G & $8\times10^{4}$ & LUCJ & \texttt{quebec} & -- & 2132 & 138 & -- & -- & -- & -- & -- & -- & -- & -- \\
H$_{26}$ & STO-3G & $8\times10^{4}$ & dLUCJ & \texttt{pittsburgh} & 2026-08-31 & 1841 & 201 & 1.07 & 1.7 & 3.9 & 346 & 365 & $6.2\times10^{-2}$ & $6.2\times10^{-2}$ & $6.2\times10^{-2}$ \\
H$_{26}$ & cc-pVDZ & $8\times10^{4}$ & LUCJ & \texttt{quebec} & 2026-06-25 & 2106 & 130 & 1.81 & 1.9 & 4.2 & 237 & 295 & $5.1\times10^{-3}$ & $3.1\times10^{-2}$ & $3.1\times10^{-2}$ \\
H$_{26}$ & cc-pVDZ & $8\times10^{4}$ & dLUCJ & \texttt{pittsburgh} & 2026-08-31 & 1933 & 177 & 1.07 & 1.7 & 3.9 & 346 & 365 & $4.7\times10^{-2}$ & $4.7\times10^{-2}$ & $4.7\times10^{-2}$ \\
H$_{26}$ & cc-pVTZ & $8\times10^{4}$ & LUCJ & \texttt{quebec} & 2026-06-25 & 2132 & 138 & 1.81 & 1.8 & 4.0 & 241 & 294 & $4.9\times10^{-3}$ & $2.9\times10^{-2}$ & $2.9\times10^{-2}$ \\
H$_{26}$ & cc-pVTZ & $8\times10^{4}$ & dLUCJ & \texttt{pittsburgh} & 2026-08-31 & 1954 & 205 & 1.07 & 1.7 & 3.9 & 346 & 365 & $4.3\times10^{-2}$ & $4.3\times10^{-2}$ & $4.3\times10^{-2}$ \\
H$_{34}$ & STO-3G & $8\times10^{4}$ & LUCJ & \texttt{quebec} & 2026-06-16 & 3712 & 222 & 1.74 & 2.0 & 4.4 & 246 & 289 & $1.1\times10^{-4}$ & $2.3\times10^{-3}$ & $2.3\times10^{-3}$ \\
H$_{34}$ & STO-3G & $8\times10^{4}$ & LUCJ & \texttt{pittsburgh} & 2026-11-10 & 3728 & 232 & 1.44 & 2.1 & 5.6 & 281 & 285 & $2.8\times10^{-4}$ & $4.7\times10^{-3}$ & $4.4\times10^{-3}$ \\
H$_{34}$ & STO-3G & $8\times10^{4}$ & dLUCJ & \texttt{pittsburgh} & 2026-08-31 & 3161 & 265 & 1.18 & 1.9 & 4.1 & 315 & 343 & $4.5\times10^{-3}$ & $4.5\times10^{-3}$ & $4.5\times10^{-3}$ \\
H$_{34}$ & STO-3G & $10^{6}$ & LUCJ & \texttt{pittsburgh} & 2026-10-09 & 3714 & 222 & 1.70 & 2.0 & 4.6 & 272 & 276 & $1.3\times10^{-4}$ & $2.4\times10^{-3}$ & $2.6\times10^{-3}$ \\
H$_{34}$ & STO-3G & $10^{6}$ & dLUCJ & \texttt{aachen} & 2026-10-15 & 3207 & 265 & 1.72 & 2.0 & 4.0 & 217 & 235 & $5.9\times10^{-4}$ & $5.9\times10^{-4}$ & $5.9\times10^{-4}$ \\
H$_{34}$ & cc-pVDZ & $8\times10^{4}$ & LUCJ & \texttt{quebec} & 2026-06-16 & 3632 & 210 & 1.72 & 2.0 & 4.4 & 243 & 288 & $1.7\times10^{-4}$ & $2.8\times10^{-3}$ & $3.1\times10^{-3}$ \\
H$_{34}$ & cc-pVDZ & $8\times10^{4}$ & LUCJ & \texttt{pittsburgh} & 2026-11-10 & 3622 & 219 & 1.45 & 2.0 & 5.7 & 278 & 285 & $4.5\times10^{-4}$ & $6.1\times10^{-3}$ & $5.9\times10^{-3}$ \\
H$_{34}$ & cc-pVDZ & $8\times10^{4}$ & dLUCJ & \texttt{pittsburgh} & 2026-08-31 & 3166 & 232 & 1.18 & 1.9 & 4.1 & 315 & 343 & $3.6\times10^{-3}$ & $3.6\times10^{-3}$ & $3.6\times10^{-3}$ \\
H$_{34}$ & cc-pVDZ & $10^{6}$ & LUCJ & \texttt{pittsburgh} & 2026-10-09 & 3622 & 210 & 1.70 & 2.0 & 4.6 & 273 & 276 & $2.0\times10^{-4}$ & $3.2\times10^{-3}$ & $3.4\times10^{-3}$ \\
H$_{34}$ & cc-pVDZ & $10^{6}$ & dLUCJ & \texttt{aachen} & 2026-10-15 & 3166 & 232 & 1.72 & 2.3 & 3.8 & 211 & 215 & $4.5\times10^{-4}$ & $4.5\times10^{-4}$ & $4.5\times10^{-4}$ \\
H$_{34}$ & cc-pVTZ & $8\times10^{4}$ & LUCJ & \texttt{quebec} & 2026-06-16 & 3644 & 236 & 1.76 & 2.1 & 4.4 & 241 & 268 & $1.4\times10^{-4}$ & $2.5\times10^{-3}$ & $2.8\times10^{-3}$ \\
H$_{34}$ & cc-pVTZ & $8\times10^{4}$ & LUCJ & \texttt{pittsburgh} & 2026-11-10 & 3640 & 232 & 1.45 & 2.0 & 5.7 & 278 & 285 & $4.4\times10^{-4}$ & $6.0\times10^{-3}$ & $5.7\times10^{-3}$ \\
H$_{34}$ & cc-pVTZ & $8\times10^{4}$ & dLUCJ & \texttt{pittsburgh} & 2026-08-31 & 3343 & 233 & 1.18 & 1.9 & 4.1 & 315 & 343 & $2.7\times10^{-3}$ & $2.7\times10^{-3}$ & $2.7\times10^{-3}$ \\
H$_{34}$ & cc-pVTZ & $10^{6}$ & LUCJ & \texttt{pittsburgh} & 2026-10-09 & 3640 & 212 & 1.70 & 2.0 & 4.6 & 273 & 276 & $1.9\times10^{-4}$ & $3.1\times10^{-3}$ & $3.3\times10^{-3}$ \\
H$_{34}$ & cc-pVTZ & $10^{6}$ & dLUCJ & \texttt{aachen} & 2026-10-14 & 3343 & 233 & 1.65 & 1.8 & 4.5 & 199 & 215 & $6.0\times10^{-4}$ & $6.0\times10^{-4}$ & $6.0\times10^{-4}$ \\
H$_{42}$ & STO-3G & $8\times10^{4}$ & LUCJ & \texttt{quebec} & 2026-06-16 & 5702 & 278 & 2.01 & 1.8 & 4.6 & 241 & 278 & $2.6\times10^{-7}$ & $3.9\times10^{-5}$ & $3.7\times10^{-5}$ \\
H$_{42}$ & STO-3G & $8\times10^{4}$ & dLUCJ & \texttt{pittsburgh} & 2026-08-31 & 4833 & 329 & 1.18 & 1.9 & 4.4 & 305 & 298 & $2.9\times10^{-4}$ & $2.9\times10^{-4}$ & $2.9\times10^{-4}$ \\
H$_{42}$ & STO-3G & $10^{6}$ & LUCJ & \texttt{pittsburgh} & 2026-10-09 & 5640 & 250 & 1.76 & 2.0 & 4.6 & 272 & 273 & $9.2\times10^{-7}$ & $9.0\times10^{-5}$ & $1.0\times10^{-4}$ \\
H$_{42}$ & STO-3G & $10^{6}$ & dLUCJ & \texttt{aachen} & 2026-10-15 & 4957 & 329 & 1.73 & 2.2 & 5.6 & 207 & 199 & $6.9\times10^{-6}$ & $6.9\times10^{-6}$ & $6.9\times10^{-6}$ \\
H$_{42}$ & cc-pVDZ & $8\times10^{4}$ & LUCJ & \texttt{quebec} & 2026-06-16 & 5612 & 288 & 2.01 & 1.8 & 4.6 & 241 & 274 & $4.6\times10^{-7}$ & $5.0\times10^{-5}$ & $4.8\times10^{-5}$ \\
H$_{42}$ & cc-pVDZ & $8\times10^{4}$ & dLUCJ & \texttt{pittsburgh} & 2026-08-31 & 5169 & 333 & 1.17 & 1.9 & 4.4 & 306 & 302 & $1.3\times10^{-4}$ & $1.3\times10^{-4}$ & $1.3\times10^{-4}$ \\
H$_{42}$ & cc-pVDZ & $10^{6}$ & LUCJ & \texttt{pittsburgh} & 2026-10-09 & 5622 & 277 & 1.76 & 2.0 & 4.6 & 272 & 273 & $1.4\times10^{-6}$ & $1.0\times10^{-4}$ & $1.3\times10^{-4}$ \\
H$_{42}$ & cc-pVDZ & $10^{6}$ & dLUCJ & \texttt{aachen} & 2026-10-15 & 5166 & 332 & 1.67 & 2.2 & 3.7 & 211 & 221 & $6.8\times10^{-6}$ & $6.8\times10^{-6}$ & $6.8\times10^{-6}$ \\
H$_{42}$ & cc-pVTZ & $8\times10^{4}$ & LUCJ & \texttt{quebec} & 2026-06-16 & 5651 & 384 & 2.04 & 1.8 & 4.6 & 240 & 275 & $3.5\times10^{-7}$ & $4.2\times10^{-5}$ & $4.1\times10^{-5}$ \\
H$_{42}$ & cc-pVTZ & $8\times10^{4}$ & dLUCJ & \texttt{pittsburgh} & 2026-08-31 & 5040 & 285 & 1.17 & 1.9 & 4.2 & 305 & 298 & $1.5\times10^{-4}$ & $1.5\times10^{-4}$ & $1.5\times10^{-4}$ \\
H$_{42}$ & cc-pVTZ & $10^{6}$ & LUCJ & \texttt{pittsburgh} & 2026-10-09 & 5530 & 239 & 1.76 & 2.0 & 4.5 & 272 & 272 & $1.6\times10^{-6}$ & $1.4\times10^{-4}$ & $1.4\times10^{-4}$ \\
H$_{42}$ & cc-pVTZ & $10^{6}$ & dLUCJ & \texttt{aachen} & 2026-10-14 & 5027 & 285 & 1.67 & 2.0 & 4.6 & 199 & 223 & $9.2\times10^{-6}$ & $9.2\times10^{-6}$ & $9.2\times10^{-6}$ \\
H$_{50}$ & STO-3G & $8\times10^{4}$ & LUCJ & \texttt{quebec} & 2026-06-16 & 9548 & 819 & 1.97 & 1.7 & 4.6 & 241 & 282 & $3.7\times10^{-11}$ & $1.0\times10^{-8}$ & $3.1\times10^{-8}$ \\
H$_{50}$ & STO-3G & $8\times10^{4}$ & dLUCJ & \texttt{pittsburgh} & 2026-08-31 & 7098 & 393 & 1.13 & 1.8 & 4.3 & 305 & 294 & $4.7\times10^{-6}$ & $4.7\times10^{-6}$ & $4.7\times10^{-6}$ \\
H$_{50}$ & STO-3G & $10^{6}$ & LUCJ & \texttt{pittsburgh} & 2026-10-09 & 9610 & 877 & 1.75 & 2.0 & 4.4 & 273 & 276 & $1.3\times10^{-10}$ & $4.2\times10^{-8}$ & $8.4\times10^{-8}$ \\
H$_{50}$ & STO-3G & $10^{6}$ & dLUCJ & \texttt{aachen} & 2026-10-15 & 7132 & 393 & 1.72 & 2.5 & 3.9 & 205 & 217 & $1.4\times10^{-8}$ & $1.4\times10^{-8}$ & $1.4\times10^{-8}$ \\
H$_{50}$ & cc-pVDZ & $8\times10^{4}$ & LUCJ & \texttt{quebec} & 2026-06-16 & 9351 & 723 & 2.02 & 1.8 & 5.0 & 241 & 283 & $3.9\times10^{-11}$ & $3.4\times10^{-8}$ & $4.9\times10^{-8}$ \\
H$_{50}$ & cc-pVDZ & $8\times10^{4}$ & dLUCJ & \texttt{pittsburgh} & 2026-08-31 & 7346 & 345 & 1.13 & 1.8 & 4.3 & 305 & 294 & $4.6\times10^{-6}$ & $4.6\times10^{-6}$ & $4.6\times10^{-6}$ \\
H$_{50}$ & cc-pVDZ & $10^{6}$ & LUCJ & \texttt{pittsburgh} & 2026-10-09 & 8921 & 748 & 1.74 & 2.0 & 4.4 & 273 & 276 & $9.5\times10^{-10}$ & $2.6\times10^{-7}$ & $3.0\times10^{-7}$ \\
H$_{50}$ & cc-pVDZ & $10^{6}$ & dLUCJ & \texttt{aachen} & 2026-10-15 & 7346 & 345 & 1.72 & 2.5 & 3.9 & 205 & 217 & $1.6\times10^{-8}$ & $1.6\times10^{-8}$ & $1.6\times10^{-8}$ \\
H$_{50}$ & cc-pVTZ & $8\times10^{4}$ & LUCJ & \texttt{quebec} & 2026-06-25 & 9562 & 698 & 1.69 & 1.9 & 4.5 & 234 & 280 & $4.9\times10^{-10}$ & $2.1\times10^{-7}$ & $4.2\times10^{-7}$ \\
H$_{50}$ & cc-pVTZ & $8\times10^{4}$ & dLUCJ & \texttt{pittsburgh} & 2026-08-31 & 7342 & 346 & 1.14 & 1.8 & 4.3 & 306 & 296 & $4.0\times10^{-6}$ & $4.0\times10^{-6}$ & $4.0\times10^{-6}$ \\
H$_{50}$ & cc-pVTZ & $10^{6}$ & LUCJ & \texttt{pittsburgh} & 2026-10-09 & 9347 & 640 & 1.76 & 2.0 & 4.4 & 273 & 276 & $3.1\times10^{-10}$ & $1.1\times10^{-7}$ & $1.2\times10^{-7}$ \\
H$_{50}$ & cc-pVTZ & $10^{6}$ & dLUCJ & \texttt{aachen} & 2026-10-14 & 7337 & 345 & 1.72 & 2.0 & 5.4 & 197 & 218 & $3.5\times10^{-8}$ & $3.5\times10^{-8}$ & $3.5\times10^{-8}$ \\
undecacene & STO-3G & $8\times10^{4}$ & LUCJ & \texttt{pittsburgh} & 2026-08-28 & 7387 & 533 & 1.45 & 1.9 & 4.5 & 295 & 319 & $4.3\times10^{-7}$ & $2.8\times10^{-5}$ & $1.5\times10^{-5}$ \\
undecacene & STO-3G & $8\times10^{4}$ & dLUCJ & \texttt{pittsburgh} & 2026-08-31 & 5736 & 309 & 1.25 & 1.8 & 4.2 & 306 & 295 & $7.5\times10^{-5}$ & $7.5\times10^{-5}$ & $7.5\times10^{-5}$ \\
undecacene & STO-3G & $10^{6}$ & LUCJ & \texttt{pittsburgh} & 2026-10-12 & 7311 & 467 & 1.62 & 2.0 & 4.4 & 281 & 293 & $1.1\times10^{-7}$ & $8.0\times10^{-6}$ & $6.8\times10^{-6}$ \\
undecacene & STO-3G & $10^{6}$ & dLUCJ & \texttt{pittsburgh} & 2026-10-14 & 5740 & 309 & 1.53 & 1.5 & 3.9 & 306 & 336 & $2.2\times10^{-5}$ & $2.2\times10^{-5}$ & $2.2\times10^{-5}$ \\
dodecacene & STO-3G & $8\times10^{4}$ & LUCJ & \texttt{quebec} & 2026-06-25 & 9003 & 559 & 1.76 & 1.9 & 4.6 & 234 & 281 & $9.2\times10^{-10}$ & $1.5\times10^{-7}$ & $2.2\times10^{-7}$ \\
dodecacene & STO-3G & $8\times10^{4}$ & dLUCJ & \texttt{pittsburgh} & 2026-08-31 & 6732 & 332 & 1.22 & 1.8 & 4.2 & 305 & 295 & $1.7\times10^{-5}$ & $1.7\times10^{-5}$ & $1.7\times10^{-5}$ \\
dodecacene & STO-3G & $10^{6}$ & LUCJ & \texttt{pittsburgh} & 2026-10-11 & 9187 & 827 & 1.62 & 2.2 & 4.3 & 285 & 294 & $1.0\times10^{-9}$ & $2.9\times10^{-7}$ & $1.0\times10^{-7}$ \\
dodecacene & STO-3G & $10^{6}$ & dLUCJ & \texttt{pittsburgh} & 2026-10-13 & 6727 & 333 & 1.43 & 1.7 & 4.1 & 316 & 353 & $4.9\times10^{-6}$ & $4.9\times10^{-6}$ & $4.9\times10^{-6}$ \\
icosacene & STO-3G & $8\times10^{4}$ & dLUCJ & \texttt{pittsburgh} & 2026-09-02 & 18630 & 550 & 1.45 & 1.9 & 3.4 & 288 & 305 & $6.4\times10^{-16}$ & $6.4\times10^{-16}$ & $6.4\times10^{-16}$ \\
icosacene & STO-3G & $10^{6}$ & dLUCJ & \texttt{aachen} & 2026-10-15 & 18659 & 553 & 1.65 & 2.1 & 5.2 & 217 & 231 & $4.1\times10^{-18}$ & $4.1\times10^{-18}$ & $4.1\times10^{-18}$ \\
henicosacene & STO-3G & $8\times10^{4}$ & dLUCJ & \texttt{pittsburgh} & 2026-09-02 & 20452 & 566 & 1.45 & 1.9 & 3.3 & 288 & 303 & $7.6\times10^{-18}$ & $7.6\times10^{-18}$ & $7.6\times10^{-18}$ \\
henicosacene & STO-3G & $10^{6}$ & dLUCJ & \texttt{pittsburgh} & 2026-09-23 & 20487 & 563 & 1.60 & 1.8 & 3.9 & 247 & 287 & $8.2\times10^{-19}$ & $8.2\times10^{-19}$ & $8.2\times10^{-19}$ \\
\end{longtable}
}

\begin{table}[ht]
\centering
\caption{\textbf{Per-sector ESP from median and from gate-by-gate error rates.}
$8\times10^{4}$ evaluations on \texttt{ibm\_pittsburgh}.
$N_{\mathrm{phys}}$: physical qubits used by the circuit (for dLUCJ, by one half-circuit).
CZ: CZ gates that can corrupt the string of the sector, and CZ$_{\epsilon=1}$: those of them on couplers with a reported error of 1.
Median: ESP with the median error rates of the run, as in Table~\ref{tab:qpu_calibration}.
Gate by gate: ESP with the calibrated error of each coupler and qubit, without the CZ$_{\epsilon=1}$ gates, which would make it zero.}
\label{tab:esp_pergate}
\small
\setlength{\tabcolsep}{3pt}
\begin{tabular}{lllrrrrrrrrr}
\toprule
 & & & & \multicolumn{2}{c}{CZ} & \multicolumn{2}{c}{CZ$_{\epsilon=1}$} & \multicolumn{2}{c}{ESP, median} & \multicolumn{2}{c}{ESP, gate by gate} \\
System & Basis & Method & $N_{\mathrm{phys}}$ & $\alpha$ & $\beta$ & $\alpha$ & $\beta$ & $\alpha$ & $\beta$ & $\alpha$ & $\beta$ \\
\midrule
H$_{10}$ & STO-3G & LUCJ & 23 & 247 & 244 & 0 & 0 & 0.59 & 0.60 & 0.56 & 0.56 \\
H$_{10}$ & STO-3G & dLUCJ & 10 & 247 & 247 & 0 & 0 & 0.69 & 0.69 & 0.64 & 0.64 \\
H$_{10}$ & cc-pVDZ & LUCJ & 23 & 250 & 241 & 0 & 0 & 0.59 & 0.60 & 0.56 & 0.56 \\
H$_{10}$ & cc-pVDZ & dLUCJ & 10 & 258 & 258 & 0 & 0 & 0.67 & 0.67 & 0.62 & 0.62 \\
H$_{10}$ & cc-pVTZ & LUCJ & 23 & 247 & 244 & 0 & 0 & 0.59 & 0.60 & 0.57 & 0.56 \\
H$_{10}$ & cc-pVTZ & dLUCJ & 10 & 254 & 254 & 0 & 0 & 0.67 & 0.67 & 0.62 & 0.62 \\
H$_{18}$ & STO-3G & LUCJ & 41 & 726 & 735 & 34 & 16 & 0.21 & 0.21 & $3.9\times10^{-6}$ & $4.9\times10^{-3}$ \\
H$_{18}$ & STO-3G & dLUCJ & 18 & 847 & 847 & 0 & 0 & 0.22 & 0.22 & 0.20 & 0.20 \\
H$_{18}$ & cc-pVDZ & LUCJ & 41 & 726 & 735 & 34 & 16 & 0.21 & 0.21 & $3.7\times10^{-6}$ & $4.9\times10^{-3}$ \\
H$_{18}$ & cc-pVDZ & dLUCJ & 18 & 866 & 866 & 0 & 0 & 0.22 & 0.22 & 0.20 & 0.20 \\
H$_{18}$ & cc-pVTZ & LUCJ & 40 & 702 & 696 & 34 & 16 & 0.23 & 0.23 & $3.8\times10^{-6}$ & $5.3\times10^{-3}$ \\
H$_{18}$ & cc-pVTZ & dLUCJ & 18 & 881 & 881 & 0 & 0 & 0.21 & 0.21 & 0.19 & 0.19 \\
H$_{34}$ & STO-3G & LUCJ & 76 & 2{,}567 & 2{,}599 & 72 & 72 & $4.7\times10^{-3}$ & $4.4\times10^{-3}$ & $1.0\times10^{-7}$ & $5.5\times10^{-6}$ \\
H$_{34}$ & STO-3G & dLUCJ & 34 & 3{,}161 & 3{,}161 & 0 & 0 & $4.5\times10^{-3}$ & $4.5\times10^{-3}$ & $2.7\times10^{-3}$ & $2.7\times10^{-3}$ \\
H$_{34}$ & cc-pVDZ & LUCJ & 75 & 2{,}503 & 2{,}512 & 72 & 72 & $6.1\times10^{-3}$ & $5.9\times10^{-3}$ & $3.8\times10^{-7}$ & $1.3\times10^{-5}$ \\
H$_{34}$ & cc-pVDZ & dLUCJ & 34 & 3{,}166 & 3{,}166 & 0 & 0 & $3.6\times10^{-3}$ & $3.6\times10^{-3}$ & $2.0\times10^{-3}$ & $2.0\times10^{-3}$ \\
H$_{34}$ & cc-pVTZ & LUCJ & 75 & 2{,}511 & 2{,}535 & 72 & 72 & $6.0\times10^{-3}$ & $5.7\times10^{-3}$ & $2.6\times10^{-7}$ & $1.3\times10^{-5}$ \\
H$_{34}$ & cc-pVTZ & dLUCJ & 34 & 3{,}343 & 3{,}343 & 0 & 0 & $2.7\times10^{-3}$ & $2.7\times10^{-3}$ & $1.4\times10^{-3}$ & $1.4\times10^{-3}$ \\
\bottomrule
\end{tabular}
\end{table}

\section{Gate Counts of Alternative Ans\"{a}tze}\label{section:ansatzcounts}
The circuits follow \citet{jones_analyzing_2025}: for the STO-3G hydrogen chains with $N_{\mathrm{MO}}$ orbitals, all active, and $n_o=n_v=N_{\mathrm{MO}}/2$ at half filling, Tequila~\cite{kottmann2021tequila} builds UCCSD, UpCCGSD, UpCCD and SPA+GS (with the pair edges $(2i,2i+1)$) and compiles them to Qiskit with the Jordan--Wigner mapping and all-to-all connectivity.
The numbers of parameters are those of the Tequila circuits: $n_on_v+(n_on_v)^{2}$ for UCCSD, $2\binom{N_{\mathrm{MO}}}{2}$ for UpCCGSD with one layer, $N_{\mathrm{MO}}^{2}/2$ for SPA+GS and $n_on_v$ for UpCCD.
The two-qubit gates are counted on the compiled circuit, and the cuts are the two-qubit gates that cross the middle of the qubit register in circuits with the same construction, taken from \citet{jones_analyzing_2025}, that is, of a naive cut into two halves that need not separate the spin sectors.
With the interleaved spin-orbital ordering of Tequila at half filling, this cut separates the occupied from the virtual orbitals, so nearly every excitation crosses it (2,500 of the 2,550 two-qubit gates of UpCCD at $N_{\mathrm{MO}}=50$).
A bound that does not depend on the partition follows from UpCCD itself: each of its $n_on_v$ pair excitations moves an $\alpha$ and a $\beta$ electron together, so any cut between the spin sectors must cut at least one two-qubit gate per pair excitation, that is, at least 625 gates and $9^{625}$ in shots at $N_{\mathrm{MO}}=50$.
UCCSD was compiled up to $N_{\mathrm{MO}}=18$ only, and beyond that its gate count (starred) is extrapolated as the number of parameters times $c_{0}+c_{1}N_{\mathrm{MO}}$, a Pauli-string length that grows linearly with $N_{\mathrm{MO}}$, fitted to $N_{\mathrm{MO}}=10$ and $18$, and no cut count is available.
Because two points determine the two coefficients exactly, this fit has no validation point, and the starred UCCSD counts are order-of-magnitude estimates.
UCCSD is built as a single product of excitation gates, one per parameter.
The counts include neither routing to the device connectivity, which would add gates, nor transpiler gate cancellation, which would remove some.
\begin{table}[ht]
\centering
\caption{\textbf{Gate counts of UCCSD, UpCCGSD, SPA+GS and UpCCD} (Tequila, Jordan--Wigner, all-to-all connectivity) compared with the measured dLUCJ circuits; cuts are the two-qubit gates crossing the middle of the qubit register (a naive half/half cut).
Asterisks mark gate counts extrapolated from $N\le18$.}
\label{tab:ansatz}
\scriptsize
\setlength{\tabcolsep}{2.5pt}
\begin{tabular}{llrrr}
\toprule
Ansatz & $N_{\mathrm{MO}}$ & Parameters & Two-qubit gates & Cuts \\
\midrule
UCCSD & 10 & $650$ & $4.5\times10^{4}$ & $1.4\times10^{4}$ \\
UCCSD & 18 & $6{,}642$ & $7.1\times10^{5}$ & $1.7\times10^{5}$ \\
UCCSD & 26 & $28{,}730$ & $4.2\times10^{6}$$^{\ast}$ & -- \\
UCCSD & 50 & $391{,}250$ & $1.0\times10^{8}$$^{\ast}$ & -- \\
\addlinespace
UpCCGSD & 10 & $90$ & $1.7\times10^{3}$ & $390$ \\
UpCCGSD & 18 & $306$ & $9.0\times10^{3}$ & $1.3\times10^{3}$ \\
UpCCGSD & 26 & $650$ & $2.6\times10^{4}$ & $2.7\times10^{3}$ \\
UpCCGSD & 50 & $2{,}450$ & $1.8\times10^{5}$ & $1.0\times10^{4}$ \\
\addlinespace
SPA+GS & 10 & $50$ & $1.5\times10^{3}$ & $290$ \\
SPA+GS & 18 & $162$ & $8.4\times10^{3}$ & $960$ \\
SPA+GS & 26 & $338$ & $2.5\times10^{4}$ & $2.0\times10^{3}$ \\
SPA+GS & 50 & $1{,}250$ & $1.7\times10^{5}$ & $7.5\times10^{3}$ \\
\addlinespace
UpCCD & 10 & $25$ & $1.1\times10^{2}$ & $100$ \\
UpCCD & 18 & $81$ & $3.4\times10^{2}$ & $320$ \\
UpCCD & 26 & $169$ & $7.0\times10^{2}$ & $680$ \\
UpCCD & 50 & $625$ & $2.6\times10^{3}$ & $2.5\times10^{3}$ \\
\addlinespace
dLUCJ (measured, per spin sector) & 18 & -- & $850$ & 18 \\
dLUCJ (measured, per spin sector) & 26 & -- & $1.8\times10^{3}$ & 26 \\
dLUCJ (measured, per spin sector) & 50 & -- & $7.1\times10^{3}$ & 50 \\
\bottomrule
\end{tabular}
\end{table}

\bibliography{zotero-references}